\documentclass[%
 reprint,
 superscriptaddress,
 amsmath,amssymb,
 aps,
 pre,
 twocolumn,
]{revtex4-1}

\usepackage{graphicx}
\usepackage{dcolumn}
\usepackage{bm}
\usepackage{dsfont}
\usepackage{xcolor}
\usepackage{url}
\usepackage[caption=false]{subfig}
\newcommand{\E}{\mathbb{E}}
\newcommand{\Deff}{D_{\text{eff}}}
\newcommand{\Dten}{\mathsf{D}_{\text{eff}}}

\begin{document}
\raggedbottom

\title{Persistence-controlled giant diffusion of active particles}

\author{J\'er\'emy Vachier}
\homepage{https://orcid.org/0000-0002-9043-4034}
\affiliation{Independent researcher}

\date{\today}

\begin{abstract}
We study the long-time drift and diffusion of an active Ornstein-Uhlenbeck particle in a tilted periodic potential, in one, two and three dimensions. Using multiple scale analysis and homogenization, we obtain the drift velocity and the effective diffusion tensor. Three scenarios arise, set by the persistence time $\tau_a$ of the active force relative to the relaxation time $\tau_\lambda$ in a potential well. For $\tau_a\ll\tau_\lambda$, the active force acts as an additional white noise. For $\tau_a\sim\tau_\lambda$, the drift velocity and the effective diffusion tensor follow from two linear cell problems in position and active noise, which we solve numerically. For $\tau_a\gg\tau_\lambda$, the active force acts as a slowly switching tilt, and the effective diffusion coefficient gains a contribution that grows linearly with $\tau_a$. At fixed active velocity, the persistence thus controls the giant enhancement of diffusion near the critical tilt. A short persistence leaves it almost unchanged, whereas a long persistence raises its maximum by one to two orders of magnitude, the more so the weaker the thermal noise. Most of this rise reflects the active diffusion coefficient, which grows linearly with $\tau_a$. In two and three dimensions at weak thermal noise, the diffusion perpendicular to the tilt is caused by the active force alone. Langevin simulations in one, two and three dimensions agree with the theory.
\end{abstract}

\maketitle

\section{\label{sec:intro}Introduction}
\begin{figure*}[t]
  \subfloat[Tilted potential $U(x)=V(x)-Fx$ in one dimension, for four values of the tilting force $F$. $V$ is the periodic potential, Eq.~\eqref{eq:pot}.]{%
  \includegraphics[width=0.32\textwidth]{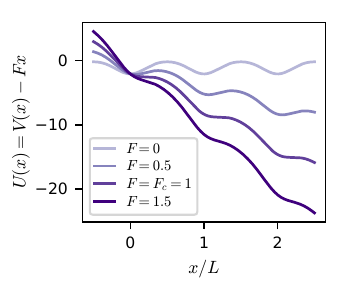}%
  \label{fig:tilta}}\hfill
  \subfloat[Periodic potential $V(x,y)$ in two dimensions and the two directions of the tilt.]{%
  \includegraphics[width=0.32\textwidth]{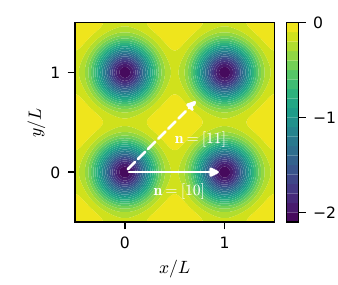}%
  \label{fig:tiltb}}\hfill
  \subfloat[Periodic potential in three dimensions and the two directions of the tilt.]{%
  \includegraphics[width=0.32\textwidth]{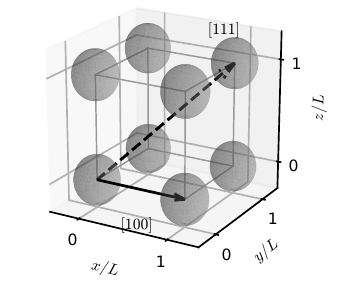}%
  \label{fig:tiltc}}
  \caption{Effect of the tilting force. (a) For $F=0$, the particle is trapped in a minimum of the potential. For $0<F<F_c$, where $F_c$ is the critical tilt, the barriers are lower, so that the particle can move from one minimum to the next and diffusion is enhanced. At $F=F_c$ ($=1$ in one dimension), the minima disappear. For $F\gg F_c$, the potential is a small perturbation, and the particle slides down the tilt. (b) Square lattice of Gaussian potential wells, Eq.~\eqref{eq:pot}. The unit vector $\mathbf{n}$ gives the direction of the tilt, written by its components up to normalization. The tilt is along a lattice axis, $\mathbf{n}=[10]$, or along the diagonal, $\mathbf{n}=[11]=(1,1)/\sqrt{2}$. (c) Simple cubic lattice of Gaussian potential wells, shown by the surfaces $V=-A/2$, where $A$ is the depth of a potential well. These surfaces are spheres of radius $\sigma\sqrt{2\ln2}$, where $\sigma$ is the width of a potential well. The tilt is along a lattice axis, $\mathbf{n}=[100]$, or along the diagonal, $\mathbf{n}=[111]$.}
  \label{fig:tilt}
\end{figure*}


A Brownian particle in a tilted periodic potential is a classic problem of statistical physics \cite{fulde-prl-1975,lindner-fnl-2001,risken-book-1996}, with applications in physics \citep[e.g.][]{barone-book-1982} and biology \citep[e.g.][]{reimann-pr-2002,reimann-bj-2012}. At equilibrium, a periodic potential reduces diffusion \cite{lifson-jcp-1962,reimann-pr-2002}. A tilting force drives the particle out of equilibrium, and close to a critical tilt the effective diffusion coefficient then increases by orders of magnitude \cite{reimann-prl-2001,reimann-prl-2008,dagdug-jcp-2009,evstigneev-pre-2009}. This giant enhancement of diffusion has been observed for colloids in optical potentials \cite{evstigneev-pre-2008,blickle-pre-2007}. It also plays a role in the transport of dimers \cite{evstigneev-pre-2009,heinsalu-pre-2008} and in the translocation of biopolymers \cite{reimann-bj-2012}, and related out-of-equilibrium effects have been reported in recent experiments on colloids \cite{cao-np-2019,ma-sm-2015,volpe-sm-2011}.

\indent Active particles convert energy into persistent motion \cite{elgeti-rpp-2015,romanczuk-epjst-2012}. Examples range from bacteria and algae \citep[e.g.][]{lee-bio-2020,fragkopoulos-jrsi-2021,bechinger-rmp-2016} to Janus colloids and nanorobots \citep[e.g.][]{palacci-prl-2010,elgeti-rpp-2015,ghosh-nl-2009,kim-am-2013}. They often move through structured environments under a bias, a situation that can be described by a tilted periodic potential \cite{dietrich-prl-2018}. The periodic part describes the environment, while the tilt describes gravity, a flow, a gradient of nutrients or light \cite{madigan-book-2008,adler-science-1966,hazelbauer-arm-2012,fragkopoulos-arxiv-2020}, or an applied field. Examples include the sorting of swimmers in patterned microchannels and arrays of obstacles \cite{galajda-jb-2007,volpe-sm-2011,mijalkov-sm-2013,reichhardt-arcmp-2017,dileonardo-pnas-2010} and the migration of bacteria in porous media \cite{bhattacharjee-nc-2019}. Further examples are microrobots guided by an external field \cite{nelson-arbe-2010} and the adhesion of bacteria on structured surfaces \cite{lee-bio-2020,cheng-fm-2019,zheng-fbb-2021,helbig-bioscien-2016,yuan-rsc-2017,ma-acs-2020}. In all of them, the drift velocity sets how fast the particles are transported, and the effective diffusion coefficient sets how much they spread. Both depend on the persistence of the self-propulsion.

\indent The interplay between self-propulsion and periodic potentials has attracted considerable attention \cite{lindner-prl-2008,su-epje-2023,gao-jacs-2013,choudhury-cc-2015,choudhury-njp-2017}. The escape of an active particle from a potential well has been studied theoretically \cite{caprini-jcp-2019,woillez-jsm-2020} and experimentally, with a trapped nanoparticle driven by a force of tunable correlation time \cite{militaru-nc-2021}. For a run-and-tumble particle in a biased periodic force field in one dimension, without thermal noise, exact results are known \cite{ledoussal-epl-2020}. Nonequilibrium fluctuations can also strongly enhance diffusion and transport in a periodic potential \cite{bialas-pre-2020,bialas-pre-2023a,bialas-pre-2023b}. Recently, Straube and H\"ofling studied an active Brownian particle in a one-dimensional tilted cosine potential without thermal noise \cite{straube-pre-2024}. For a slow reorientation, the active force acts as a random tilt and strongly enhances diffusion. For a particle in a periodic potential driven by thermal and Ornstein-Uhlenbeck noise, homogenization gives the drift velocity and the effective diffusion tensor from cell problems in position and noise, which have been solved for short correlation times without tilt \cite{pavliotis-pla-2005}; with a tilt, only thermal noise was considered, which recovers the result of Ref.~\cite{reimann-prl-2001}. How the persistence changes the giant enhancement of diffusion in the presence of thermal noise, however, is not known. This question is open in particular in two and three dimensions, which are relevant for colloids and for bacteria near surfaces \cite{choudhury-njp-2017,perez-fp-2021,lee-bio-2020}.

\indent We use the active Ornstein-Uhlenbeck particle (AOUP) model \cite{bonilla-pre-2019,fodor-prl-2016,caprini-sm-2018,martin-pre-2021,lennart-fp-2021,caprini-sr-2019,dabelow-prx-2019,vachier-pre-2022}, in which the self-propulsion is a colored noise \cite{martin-pre-2021,sevilla-pre-2019}. This noise is characterized by an active diffusion coefficient and a persistence time, both of which can be measured in experiments \cite{maggi-prl-2014,maggi-sp-2017}. The AOUP describes passive tracers in active baths \cite{bechinger-rmp-2016,maggi-prl-2014,maggi-sp-2017} as well as a range of complex phenomena \cite{caprini-sm-2018,caprini-sr-2019,marconi-sofmatter-2016,lennart-fp-2021}, and its Gaussian structure makes it analytically tractable \cite{martin-pre-2021}.

\indent We derive the drift velocity and the effective diffusion tensor by multiple scale analysis and homogenization \cite{bensoussan-book-2011,pavliotis-book-2008}. This method has been applied to passive Brownian particles \cite{aurell-epl-2016,aurell-pre-2017,bo-jsm-2019}, to swimmers in a channel \cite{chen-arxiv-2020}, to active thermal regelation \cite{vachier-pre-2022}, and to Brownian motors driven by colored noise \cite{pavliotis-pla-2005}. Here, three scenarios arise, set by the ratio of the persistence time to the relaxation time in a potential well. In one dimension, we obtain the drift velocity and the effective diffusion coefficient in closed form for short and long persistence, together with the first correction at long persistence. For any persistence, and in two and three dimensions, they follow from two cell problems in position and active noise \cite{pavliotis-pla-2005}, which we solve numerically and compare with simulations. We find that, at fixed active velocity, the persistence controls the giant enhancement of diffusion, and that at weak thermal noise the diffusion perpendicular to the tilt is caused by the active force alone.

\indent The paper is organized as follows. Section~\ref{sec:model} introduces the model, its Fokker-Planck equation and the three scenarios. Section~\ref{sec:theory} gives the drift velocity and the effective diffusion tensor for each scenario, with the derivations for the one-dimensional case in the Supplemental Material below. Section~\ref{sec:numerics} describes the numerical methods and the simulations, Sec.~\ref{sec:results} compares the theory with the simulations, and Sec.~\ref{sec:conclusion} concludes.

\section{\label{sec:model}Model}
\begin{figure}[t]
  \includegraphics[width=0.95\columnwidth]{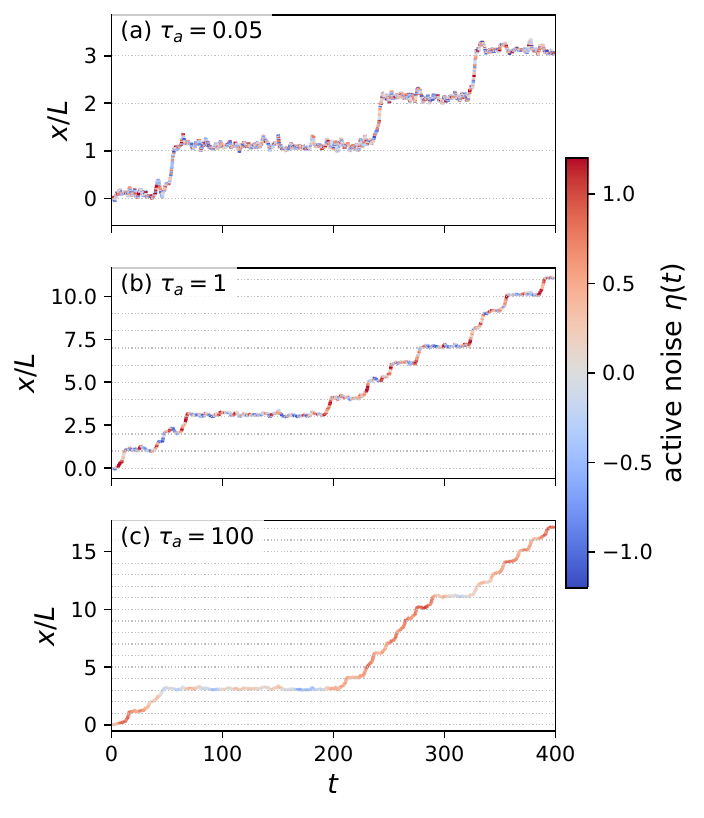}
  \caption{Trajectories of an active particle in the one-dimensional tilted potential of Fig.~\ref{fig:tilt}(a), obtained from Eqs.~\eqref{eq:LG_x}-\eqref{eq:LG_eta} at a tilt below the critical tilt, $F=0.75$. The thermal diffusion coefficient is $D=0.1$ and the active velocity is $v_a=0.45$. The color gives the active noise $\eta(t)$, and dotted lines mark the minima of the potential. The panels differ in the persistence time $\tau_a$ relative to the relaxation time $\tau_\lambda$ in a potential well. (a) Scenario 1, $\tau_a=0.05\ll\tau_\lambda$: the active force changes many times while the particle relaxes in a potential well, so that it acts as an additional white noise. (b) Scenario 2, $\tau_a=1\sim\tau_\lambda$: the active force persists for about the duration of one jump, and jumps occur preferentially when $\eta>0$. (c) Scenario 3, $\tau_a=100\gg\tau_\lambda$: the active force is a slowly varying tilt. The particle is mostly trapped when $F+v_a\eta$ is well below $F_c$, and mostly runs over many periods when $F+v_a\eta$ exceeds $F_c$.}
  \label{fig:regimes}
\end{figure}


\subsection{Langevin equations}
We describe one active Ornstein-Uhlenbeck particle in a periodic medium in $d=1$, $2$ or $3$ dimensions. The medium exerts a force $\tilde{\mathbf{f}}=-\tilde{\nabla}\tilde{U}(\tilde{\mathbf{r}})$, with the tilted periodic potential
\begin{equation}
\tilde{U}(\tilde{\mathbf{r}}) = \tilde{V}(\tilde{\mathbf{r}})-\tilde{\mathbf{r}}\cdot\tilde{\mathbf{F}}\,.
\label{eq:U}
\end{equation}
The periodic potential $\tilde{V}$ has period $L$ in each direction, $\tilde{V}(\tilde{\mathbf{r}}+L\mathbf{e}_i)=\tilde{V}(\tilde{\mathbf{r}})$, where $\mathbf{e}_i$ is the unit vector along axis $i$. The static tilting force $\tilde{\mathbf{F}}=\tilde{F}\mathbf{n}$ has magnitude $\tilde{F}$ and points along the unit vector $\mathbf{n}$. The potential sets two scales, the relaxation time $\tau_\lambda$ and the period $L$. The particle position $\tilde{\mathbf{r}}$ and the active noise $\tilde{\boldsymbol{\eta}}$ obey two overdamped Langevin equations,
\begin{align}
\frac{d\tilde{\mathbf{r}}}{d\tilde{t}} &= \tilde{\mathbf{v}}+\sqrt{2\tilde{D}_a}\,\tilde{\boldsymbol{\eta}}+\sqrt{2\tilde{D}}\,\tilde{\boldsymbol{\xi}}\,,\label{eq:langevin_pos}\\
\frac{d\tilde{\boldsymbol{\eta}}}{d\tilde{t}} &= -\frac{1}{\tilde{\tau}_a}\tilde{\boldsymbol{\eta}}+\frac{1}{\tilde{\tau}_a}\tilde{\boldsymbol{\xi}}_a\,.\label{eq:langevin_eta}
\end{align}
Here $\tilde{\mathbf{v}}=\gamma\tilde{\mathbf{f}}$, with $\gamma$ the mobility, and $\tilde{D}$ is the thermal diffusion coefficient. The random terms $\tilde{\boldsymbol{\xi}}$ and $\tilde{\boldsymbol{\xi}}_a$ are zero-mean Gaussian white noises with correlations $\langle\tilde{\xi}_i(\tilde{t})\tilde{\xi}_j(\tilde{t}')\rangle=\delta_{ij}\delta(\tilde{t}-\tilde{t}')$ and $\langle\tilde{\xi}_{a,i}(\tilde{t})\tilde{\xi}_{a,j}(\tilde{t}')\rangle=\delta_{ij}\delta(\tilde{t}-\tilde{t}')$. The self-propulsion is the term $\sqrt{2\tilde{D}_a}\tilde{\boldsymbol{\eta}}$ in Eq.~\eqref{eq:langevin_pos}. Throughout, we call $\tilde{\boldsymbol{\eta}}$ the active noise and $\sqrt{2\tilde{D}_a}\tilde{\boldsymbol{\eta}}$ the active force. The active diffusion coefficient $\tilde{D}_a$ measures the active fluctuations, such as those of Refs.~\cite{vandebroek-sm-2017,romanczuk-prl-2011,peruani-prl-2007}. Each component of $\tilde{\boldsymbol{\eta}}$ is an independent Ornstein-Uhlenbeck process, with correlation
\begin{equation}
\langle \tilde{\eta}_i(\tilde{t})\tilde{\eta}_j(\tilde{t}') \rangle = \frac{\delta_{ij}}{2\tilde{\tau}_a}e^{-\frac{|\tilde{t}-\tilde{t}'|}{\tilde{\tau}_a}}\,,
\end{equation}
where $\tilde{\tau}_a$ is the persistence time. For small $\tilde{\tau}_a$, $\tilde{\boldsymbol{\eta}}$ reduces to a Gaussian white noise, $\langle \tilde{\eta}_i(\tilde{t})\tilde{\eta}_j(\tilde{t}') \rangle = \delta_{ij}\delta(\tilde{t}-\tilde{t}')$, and the particle behaves as a passive one with diffusion coefficient $\tilde{D}+\tilde{D}_a$. For finite $\tilde{\tau}_a$, $\tilde{\boldsymbol{\eta}}$ is colored and the dynamics does not reach equilibrium, so that $\tilde{\tau}_a$ controls how far the dynamics is from equilibrium.

\subsection{Dimensionless form}
We introduce the dimensionless quantities
\begin{align}
&\tilde{\mathbf{r}}=l_0\mathbf{r}\text{, }\tilde{t}=t_0t\text{, }\tilde{V}=V_0V\text{, }\tilde{\mathbf{F}}=\frac{V_0}{l_0}\mathbf{F}\text{, }\tilde{\boldsymbol{\eta}}=\frac{1}{\sqrt{\tilde{\tau}_a}}\boldsymbol{\eta}\text{, }\nonumber\\
&\tilde{\boldsymbol{\xi}}=\frac{1}{\sqrt{t_0}}\boldsymbol{\xi}\text{, }\tilde{\boldsymbol{\xi}}_a=\frac{1}{\sqrt{t_0}}\boldsymbol{\xi}_a\text{ and } t_0=\frac{l_0^2}{\gamma V_0}\,.
\end{align}
Here $V_0$ is the energy scale of the potential, and $l_0$ is the length scale, chosen such that $L=2\pi$. We set $D=\tilde{D}/(\gamma V_0)$ and $D_a=\tilde{D}_a/(\gamma V_0)$, and $\tau_a=\tilde{\tau}_a/t_0$. The Langevin equations, Eqs.~\eqref{eq:langevin_pos}-\eqref{eq:langevin_eta}, become
\begin{align}
\frac{d\mathbf{r}}{dt} &= \mathbf{v}(\mathbf{r})+v_a\boldsymbol{\eta}+\sqrt{2D}\boldsymbol{\xi}\,,\label{eq:LG_x}\\
\frac{d\boldsymbol{\eta}}{dt} &= -\frac{1}{\tau_a}\boldsymbol{\eta}+\frac{1}{\sqrt{\tau_a}}\boldsymbol{\xi}_a\,,\label{eq:LG_eta}
\end{align}
where $\mathbf{v}=-\nabla V+\mathbf{F}$ and $v_a=\sqrt{2D_a/\tau_a}$ is the active velocity, so that the active force is now $v_a\boldsymbol{\eta}$. Each component of $\boldsymbol{\eta}$ has the stationary variance $1/2$, and the active diffusion coefficient is
\begin{equation}
D_a = \frac{v_a^2\tau_a}{2}\,.
\label{eq:Da}
\end{equation}
\indent We are interested in the drift velocity and the effective diffusion tensor,
\begin{align}
\langle \mathbf{v} \rangle &= \lim_{t\to\infty}\frac{\langle \mathbf{r}(t)\rangle}{t}\,,\label{eq:def_v}\\
\Dten &= \lim_{t\to\infty}\frac{\langle (\mathbf{r}(t)-\langle \mathbf{r}(t) \rangle)(\mathbf{r}(t)-\langle \mathbf{r}(t) \rangle)^T\rangle}{2t}\,.\label{eq:def_D}
\end{align}
where $\langle\cdot\rangle$ is the average over the noises. The components of $\Dten$ are effective diffusion coefficients; in one dimension, $\Dten$ reduces to a number, the effective diffusion coefficient $\Deff$. In two and three dimensions, we report three quantities. These are the effective diffusion coefficient along the tilt, $D_\parallel=\mathbf{n}\cdot\Dten\,\mathbf{n}$, the mean effective diffusion coefficient perpendicular to the tilt, $D_\perp=(\mathrm{tr}\,\Dten-D_\parallel)/(d-1)$, and the magnitude of the drift velocity, $|\langle\mathbf{v}\rangle|$.

\subsection{\label{subsec:pot}Potential and parameters}
We choose for $V$ a square ($d=2$) or simple cubic ($d=3$) lattice of Gaussian potential wells,
\begin{equation}
V(\mathbf{r}) = -A\prod_{i=1}^d g(x_i)\,,\qquad g(x) = \sum_{j\in\mathbb{Z}} \exp\left[-\frac{(x-jL)^2}{2\sigma^2}\right]\,,
\label{eq:pot}
\end{equation}
where $x_i$ are the components of $\mathbf{r}$, $L=2\pi$ is the period, and $\sigma=L/5$ is the width. We set $A=2.0764$, such that $\max|\partial_xV|=1$ in one dimension; the critical tilt, at which the minima of the tilted potential disappear, is then $F_c=1$. In two and three dimensions, the critical tilt depends on the direction of the tilt, $F_c=F_c(\mathbf{n})$. We compute it numerically as the largest tilt at which $U(\mathbf{r})=V(\mathbf{r})-F\,\mathbf{n}\cdot\mathbf{r}$ still has a minimum, and find $F_c=1$ along a lattice axis, as in one dimension, $F_c=1.0016$ along $[11]$ and $F_c=1.0018$ along $[111]$. $F_c$ is a property of the deterministic potential. With thermal noise and active force, the particle leaves the potential wells below $F_c$, and the tilt of maximal effective diffusion coefficient depends on the scenario, the dimension and the direction of the tilt.

\indent We choose Gaussian potential wells because simpler potentials separate or have flat channels. A sum of cosines, $\sum_i\cos x_i$, separates: each coordinate then moves independently, and two and three dimensions reduce to copies of one dimension. Products of cosines either separate in rotated axes, as $\cos x\cos y$ in two dimensions, or have flat channels; for example, $\cos x\cos y+\cos y\cos z+\cos z\cos x$ is exactly flat along lines parallel to the lattice axes. The product of Gaussians, Eq.~\eqref{eq:pot}, neither separates nor has flat channels, since the force along one axis depends on the other coordinates. Moreover, the same potential well is used in one, two and three dimensions, which makes the dimensions directly comparable; in one dimension, it replaces the cosine potential of most earlier studies \cite{reimann-prl-2001,reimann-pr-2002}. We consider tilts along a lattice axis, $\mathbf{n}=[10]$ and $[100]$, and along the diagonal, $\mathbf{n}=[11]$ and $[111]$, where a direction is written by the components of $\mathbf{n}$ up to normalization, e.g. $[111]=(1,1,1)/\sqrt{3}$. The relaxation time in a potential well is $\tau_\lambda=1/\partial_x^2V(0)=\sigma^2/A\approx0.76$.

\indent We fix the thermal diffusion coefficient to $D=0.1$, so that the thermal energy is about one twentieth of the barrier between neighboring potential wells and the potential dominates the dynamics. We fix the active velocity to $v_a=0.45$; all numerical results are for this single value, and Sec.~\ref{subsec:s3} discusses the dependence on $v_a$. The three scenarios below correspond to $\tau_a=0.05$ ($D_a=0.0051$), $\tau_a=1$ ($D_a=0.10$) and $\tau_a=100$ ($D_a=10.1$). As an example, consider a colloid of radius $1\,\mu$m in water, with $\tilde{D}=\gamma k_BT\approx0.2\,\mu\text{m}^2/\text{s}$, where $k_BT$ is the thermal energy. We take an energy scale $V_0=10\,k_BT$, so that $D=k_BT/V_0=0.1$ and the potential wells are $AV_0\approx20\,k_BT$ deep. With $l_0=1\,\mu$m, the period is about $6\,\mu$m, and the time unit is $t_0=l_0^2/(\gamma V_0)=Dl_0^2/\tilde{D}\approx0.5$~s. The active velocity $v_a=0.45$ then corresponds to about $1\,\mu$m/s, and the persistence times $\tau_a=0.05$, $1$ and $100$ to $0.025$~s, $0.5$~s and $50$~s. A Janus colloid of this size has a rotational persistence time of a few seconds, between scenarios 2 and 3, whereas swimming bacteria have persistence times of the order of a second. These are the scales of optical potentials and microstructured surfaces \cite{volpe-sm-2011,militaru-nc-2021}. Faster swimmers, of several $\mu$m/s, correspond to larger values of $v_a$, which we do not study here.

\subsection{Effect of the tilt}
We first recall the effect of the tilting force on a passive particle, $v_a=0$, shown in Fig.~\ref{fig:tilt}(a). Without tilt, $F=0$, the particle is strongly trapped in a minimum of the potential. As the tilt increases, $0<F<F_c$, the barriers between the minima become lower, and the particle can move from one minimum to the next. Diffusion is then enhanced and reaches a maximum close to the critical tilt $F_c$, where the minima disappear. Near $F_c$, the particle alternates between long residences in a potential well and fast runs over many periods, so that the spreading of the particles is largest. Far above the critical tilt, $F\gg F_c$, the potential is only a small perturbation of the tilt, and the particle drifts and diffuses almost freely.

\indent In two and three dimensions, the direction of the tilt also matters, Figs.~\ref{fig:tilt}(b) and \ref{fig:tilt}(c). For a tilt along a lattice axis, $[10]$, the particle slides along a row of potential wells, whereas for a tilt along the diagonal, $[11]$, it must pass between the potential wells.

\indent The active force adds a second, persistent drive. It keeps one direction for a time $\tau_a$, over a length $l_a\sim v_a\tau_a$. When it points along the tilt, it adds to the tilt and helps the particle over the barriers; when it points against the tilt, it holds the particle in a potential well. How this modifies the giant enhancement of diffusion depends on how $\tau_a$ compares with $\tau_\lambda$, as the trajectories of Fig.~\ref{fig:regimes} illustrate.

\subsection{Fokker-Planck equation}
We denote by $P(\mathbf{r},\boldsymbol{\eta},t\,|\,\mathbf{r}_0,\boldsymbol{\eta}_0,t_0)$ the probability density function (PDF) to find the particle at position $\mathbf{r}$ with active noise $\boldsymbol{\eta}$ at time $t$, given $\mathbf{r}_0$ and $\boldsymbol{\eta}_0$ at time $t_0$,
\begin{equation}
P(\mathbf{r},\boldsymbol{\eta},t\,|\,\mathbf{r}_0,\boldsymbol{\eta}_0,t_0)=\left\langle \delta\left(\mathbf{r}-\mathbf{r}(t)\right)\delta\left(\boldsymbol{\eta}-\boldsymbol{\eta}(t)\right) \right\rangle\,.\label{eq:pdf}
\end{equation}
where the average is over the noises in Eqs.~\eqref{eq:LG_x}-\eqref{eq:LG_eta}, with $\mathbf{r}(t_0)=\mathbf{r}_0$ and $\boldsymbol{\eta}(t_0)=\boldsymbol{\eta}_0$. To lighten the notation, we write $P=P(\mathbf{r},\boldsymbol{\eta},t)$ and set $t_0=0$. The PDF obeys the Fokker-Planck equation
\begin{align}
\frac{\partial}{\partial t}P &= -\nabla\cdot\left[\left(\mathbf{v}+v_a\boldsymbol{\eta}\right)P\right]+D\nabla^2P\nonumber\\
&+\frac{1}{\tau_a}\nabla_{\boldsymbol{\eta}}\cdot\left[\boldsymbol{\eta}P\right]+\frac{1}{2\tau_a}\nabla_{\boldsymbol{\eta}}^2P\,.
\label{eq:fpe}
\end{align}
Here $\nabla_{\boldsymbol{\eta}}$ is the gradient with respect to $\boldsymbol{\eta}$. The initial condition follows from the definition, Eq.~\eqref{eq:pdf}, at $t=t_0=0$,
\begin{equation}
P(\mathbf{r},\boldsymbol{\eta},0)=\delta(\mathbf{r}-\mathbf{r}_0)\,\delta(\boldsymbol{\eta}-\boldsymbol{\eta}_0)\,.
\label{eq:initial}
\end{equation}
The boundary conditions are natural: $P$ and the probability current vanish as $|\mathbf{r}|\to\infty$ and as $|\boldsymbol{\eta}|\to\infty$. The drift velocity and the effective diffusion tensor, Eqs.~\eqref{eq:def_v}-\eqref{eq:def_D}, are the first two moments of $P$ in $\mathbf{r}$ at long times. They do not depend on the initial condition, Eq.~\eqref{eq:initial}, which is forgotten after the longer of $\tau_a$ and the escape time from a potential well.

\subsection{Multiple scales and the three scenarios}
Equation~\eqref{eq:fpe} contains both microscopic and macroscopic scales. Since we are interested in the long-time behavior, we derive an effective equation for the macroscopic dynamics, as the limit of Eq.~\eqref{eq:fpe} when the ratio of microscopic to macroscopic scales tends to zero. We introduce the macroscopic length and time scales, $\bar{l}$ and $\bar{\tau}$, and define the small parameter
\begin{equation}
\epsilon = \frac{l_{\text{small}}}{\bar{l}}\text{, equivalently, }\epsilon =\sqrt{\frac{\tau_{\text{small}}}{\bar{\tau}}}\,,
\end{equation}
where $l_{\text{small}}$ and $\tau_{\text{small}}$ are the smallest length and time scales of the system. In one dimension, we measure lengths in units of $\bar{l}$ and times in units of $\bar{\tau}$. With $l_{\text{small}}=\tau_{\text{small}}=1$, we have $\bar{l}=1/\epsilon$ and $\bar{\tau}=1/\epsilon^2$, so that the drift terms of Eq.~\eqref{eq:fpe} gain a factor $\bar{\tau}/\bar{l}=1/\epsilon$, the diffusion term a factor $\bar{\tau}/\bar{l}^2=1$, and the Ornstein-Uhlenbeck terms a factor $\bar{\tau}$. The smallest scales, and hence $\epsilon$, depend on the scenario, as specified below. Equation~\eqref{eq:fpe} becomes
\begin{align}
\frac{\partial}{\partial t}P &= -\frac{1}{\epsilon}\frac{\partial}{\partial x}\left[v P \right]-\frac{1}{\epsilon}v_a\eta\frac{\partial}{\partial x}P+D\frac{\partial^2}{\partial x^2}P\nonumber\\
&+\frac{\bar{\tau}}{\tau_a} \frac{\partial}{\partial\eta}\left[\eta P \right]+\frac{\bar{\tau}}{2\tau_a}\frac{\partial^2}{\partial\eta^2}P\,.
\label{eq:fpe_origine}
\end{align}
Two microscopic scales are relevant: that of the Ornstein-Uhlenbeck process, with the persistence time $\tau_a$ and length $l_a$, and that of the potential, with the relaxation time $\tau_\lambda$ and the period $L$. Their ordering defines the three scenarios, illustrated in Fig.~\ref{fig:regimes}.
\begin{enumerate}
\item $\tau_a$ smallest scale, $\tau_a\ll\tau_\lambda$, Fig.~\ref{fig:regimes}(a). The particle moves in one direction for a short time $\tau_a$ before changing direction, so that the length traveled is also short. Consider, for example, a bacterium swimming near a surface with a periodic topography. It travels in one direction over a length $l_a$ much smaller than the period $L$ \cite{lee-bio-2020,cheng-fm-2019,zheng-fbb-2021}. It can therefore attach to the surface and start to form a biofilm \cite{lee-mbio-2020}, trapped in one of the periodicities of the surface.
\item $\tau_a\sim\tau_\lambda$ smallest scales, Fig.~\ref{fig:regimes}(b). The particle travels over a length comparable to the period of the potential. A bacterium swimming near the surface then visits one periodicity before choosing another direction; it can move from one periodicity to the next, and may or may not adhere to the surface \cite{cheng-fm-2019}.
\item $\tau_\lambda$ smallest scale, $\tau_\lambda\ll\tau_a$, Fig.~\ref{fig:regimes}(c). The particle travels over many periods before changing direction, so that the bacterium cannot visit each of the periodicities. For biofilms, smaller periodicities reduce the retention of bacteria \cite{cheng-fm-2019}, and periodicities can be designed to prevent bacterial colonization \cite{ma-acs-2020}.
\end{enumerate}
The small parameter is $\epsilon=\sqrt{\tau_a/\bar{\tau}}$ in scenario 1, $\epsilon=\sqrt{\tau_a/\bar{\tau}}\sim\sqrt{\tau_\lambda/\bar{\tau}}$ in scenario 2, and $\epsilon=\sqrt{\tau_\lambda/\bar{\tau}}$ in scenario 3.

\section{\label{sec:theory}Drift velocity and effective diffusion tensor}

This section gives the drift velocity and the effective diffusion tensor for the three scenarios, obtained by multiple scale analysis and homogenization \cite{bensoussan-book-2011,pavliotis-book-2008}. When the two microscopic time scales are well separated, as in scenarios 1 and 3, we homogenize in two successive steps. The first averages over the shorter scale, and the second over the longer one \cite{allaire-prsrsa-1996}. When the two scales are of the same order, as in scenario 2, we homogenize in a single step. The Supplemental Material gives the derivations for the one-dimensional case below; in two and three dimensions, the steps are the same, with vector correctors instead of scalar ones, and we give the results directly. We start with the general result, valid for any $\tau_a$ and in any dimension, from which the three scenarios follow.

\subsection{\label{subsec:general}General result}
We introduce a fast variable $\hat{\mathbf{r}}=\mathbf{r}/\epsilon$ in the unit cell of the potential and a slow one, $\mathbf{R}=\mathbf{r}$, and expand the PDF as $P=P^0+\epsilon P^1+\epsilon^2P^2$. When $\tau_a$ is of the order of $\tau_\lambda$ (scenario 2), the active noise $\boldsymbol{\eta}$ evolves on the same scale as $\hat{\mathbf{r}}$. At leading order, $P^0=w(\hat{\mathbf{r}},\boldsymbol{\eta})\rho^0(\mathbf{R},t)$, where $\rho^0$ is the density on the macroscopic scale and $w$ is the stationary density of the cell problem,
\begin{equation}
\mathcal{L}w=0\,,\qquad \int_{\text{cell}}\frac{d\hat{\mathbf{r}}}{L^d}\int d\boldsymbol{\eta}\,w=1\,,
\label{eq:cell_w}
\end{equation}
with periodic boundary conditions in $\hat{\mathbf{r}}$ and natural boundary conditions in $\boldsymbol{\eta}$. The operator $\mathcal{L}$ is the right-hand side of Eq.~\eqref{eq:fpe}, acting on $(\hat{\mathbf{r}},\boldsymbol{\eta})$, and we denote averages over $w$ by $\langle\cdot\rangle$. The marginal of $w$ in $\boldsymbol{\eta}$ is the stationary Gaussian density of the Ornstein-Uhlenbeck process, $e^{-|\boldsymbol{\eta}|^2}/\pi^{d/2}$, so that $\langle\boldsymbol{\eta}\rangle=0$. The solvability conditions at the next orders give the advection-diffusion equation $\partial_t\rho = -\langle\mathbf{v}\rangle\cdot\nabla\rho+\nabla\cdot(\Dten\nabla\rho)$, with the drift velocity
\begin{equation}
\langle\mathbf{v}\rangle=\int_{\text{cell}}\frac{d\hat{\mathbf{r}}}{L^d}\int d\boldsymbol{\eta}\,w\,\left(\mathbf{v}+v_a\boldsymbol{\eta}\right)\,.
\label{eq:drift}
\end{equation}
At the next order, $P^1=w\,\boldsymbol{\chi}\cdot\nabla_{\mathbf{R}}\rho^0$, where the vector $\boldsymbol{\chi}(\hat{\mathbf{r}},\boldsymbol{\eta})$, called the corrector, gives the first correction to the density. It solves
\begin{equation}
\mathcal{L}\left[w\boldsymbol{\chi}\right]=w\left(\mathbf{u}-\langle\mathbf{u}\rangle\right)-2D\hat{\nabla}w\,,\qquad \mathbf{u}=\mathbf{v}+v_a\boldsymbol{\eta}\,,
\label{eq:cell_chi}
\end{equation}
where $\hat{\nabla}$ is the gradient with respect to $\hat{\mathbf{r}}$. In the Supplemental Material, the operator is written with the opposite sign, $\mathcal{M}-\mathcal{Q}=-\mathcal{L}$, which changes the sign of the right-hand side. The solvability condition at $\mathcal{O}(1)$ then gives the effective diffusion tensor
\begin{equation}
\Dten = D\mathds{1}+\mathrm{sym}\left(\langle\boldsymbol{\chi}\rangle\otimes\langle\mathbf{u}\rangle-\langle\boldsymbol{\chi}\otimes\mathbf{u}\rangle\right)\,.
\label{eq:general}
\end{equation}
Here $\mathds{1}$ is the $d\times d$ identity matrix, $\otimes$ is the tensor product, $(\mathbf{a}\otimes\mathbf{b})_{ij}=a_ib_j$, and $\mathrm{sym}(\mathsf{A})=(\mathsf{A}+\mathsf{A}^T)/2$ is the symmetric part of a tensor $\mathsf{A}$, the only part that enters the advection-diffusion equation. In one dimension, Eq.~\eqref{eq:general} reduces to the result of Sec.~\ref{app:scaling2} of the Supplemental Material below,
\begin{equation}
\Deff = D+\left(\langle\chi\rangle\langle v\rangle-\langle\chi v\rangle\right)+v_a\left(\langle\chi\rangle\langle\eta\rangle-\langle\chi\eta\rangle\right)\,.
\label{eq:general1d}
\end{equation}
Equation~\eqref{eq:general} can also be written with the adjoint operator, $\mathcal{L}^\dagger=\mathbf{u}\cdot\hat{\nabla}+D\hat{\nabla}^2+\tau_a^{-1}\left(\frac12\nabla_{\boldsymbol{\eta}}^2-\boldsymbol{\eta}\cdot\nabla_{\boldsymbol{\eta}}\right)$. The backward vector corrector $\boldsymbol{\phi}(\hat{\mathbf{r}},\boldsymbol{\eta})$ solves
\begin{equation}
\mathcal{L}^\dagger\boldsymbol{\phi}=-\left(\mathbf{u}-\langle\mathbf{u}\rangle\right)\,,\qquad \langle\boldsymbol{\phi}\rangle=0\,,
\label{eq:cell}
\end{equation}
and the effective diffusion tensor is
\begin{equation}
\Dten=D\mathds{1}+2D\,\mathrm{sym}\langle\hat{\nabla}\boldsymbol{\phi}\rangle+\mathrm{sym}\langle\boldsymbol{\phi}\otimes\tilde{\mathbf{u}}\rangle\,,\qquad \tilde{\mathbf{u}}=\mathbf{u}-\langle\mathbf{u}\rangle\,,
\label{eq:Dij}
\end{equation}
where $(\hat{\nabla}\boldsymbol{\phi})_{ij}=\partial_{\hat{x}_i}\phi_j$. We solve this form numerically in two and three dimensions; in one dimension, Eqs.~\eqref{eq:general1d} and \eqref{eq:Dij} agree to machine precision. We call Eqs.~\eqref{eq:cell_w}-\eqref{eq:Dij} the general expression \cite{pavliotis-pla-2005}, in which the tilt enters as a constant force. The active force enters explicitly, through $v_a\boldsymbol{\eta}$ in $\mathbf{u}$, and implicitly, through $w$ and $\boldsymbol{\chi}$ (or $\boldsymbol{\phi}$). The active diffusion coefficient $D_a$ is therefore already contained in the general expression and must not be added separately, as two limits illustrate. Without potential, $V=0$, the corrector is $\boldsymbol{\phi}=\tau_av_a\boldsymbol{\eta}$, and Eq.~\eqref{eq:Dij} gives $\Dten=(D+D_a)\mathds{1}$. Without active force, $v_a=0$, Eqs.~\eqref{eq:cell_w}-\eqref{eq:Dij} reduce to the passive cell problem \cite{pavliotis-book-2008}: the active noise decouples, $w$ is the passive stationary density times the Gaussian, and $\boldsymbol{\phi}$ does not depend on $\boldsymbol{\eta}$. In one dimension, this limit gives the closed form of Reimann \textit{et al.}, Eq.~\eqref{eq:reimann} of Sec.~\ref{subsec:s1}, with its diffusion coefficient $D_t$ set to $D$ \cite{reimann-prl-2001}. Our numerical solution of the general expression at $v_a=0$ reproduces it to machine precision for $D=0.1$ and $1$, and for $D=0.01$ at $F\ge0.9$. At $D=0.01$ and $F\le0.8$, where the exact values are very small, the agreement is to an absolute accuracy of $10^{-12}$.

\indent The assumption $\tau_a\sim\tau_\lambda$ only serves to make $\boldsymbol{\eta}$ a variable of the cell problem, in which the persistence time then enters as a parameter. The general expression therefore holds for any fixed $\tau_a$, not only in scenario 2. This can also be argued directly, without multiple scales, under three assumptions: $D>0$, a unique stationary density, and a corrector of polynomial growth in $\boldsymbol{\eta}$. The process $(\hat{\mathbf{r}},\boldsymbol{\eta})$ lives on the unit cell times $\mathbb{R}^d$, and for $D>0$ its generator $\mathcal{L}^\dagger$ is elliptic. The function $W=1+|\boldsymbol{\eta}|^2$ satisfies $\mathcal{L}^\dagger W\le-2W/\tau_a+(d+2)/\tau_a$, which ensures the return of $\boldsymbol{\eta}$ to the origin; since the cell is compact, the first two assumptions are then plausible. Results of this type, for the Poisson equation of a diffusion on $\mathbb{R}^d$, are proven in Ref.~\cite{pardoux-ap-2001}. We assume that they carry over to the compact cell, since the condition at infinity is needed only in $\boldsymbol{\eta}$. Itô's formula applied to $\boldsymbol{\phi}$ writes the displacement as a martingale plus a term of order one, and the martingale central limit theorem then gives Eqs.~\eqref{eq:drift} and \eqref{eq:Dij}. Arguments of this type are made rigorous in Refs.~\cite{bhattacharya-ap-1985,komorowski-book-2012,pavliotis-book-2008}. The result describes observation times $t\gg\max(\tau_a,\tau_\lambda,\tau_{\text{esc}})$, where $\tau_{\text{esc}}$ is the escape time from a potential well. Scenarios 1 and 3 are its limits $\tau_a\ll\tau_\lambda$ and $\tau_a\gg\tau_\lambda$ at leading order, which in one dimension have closed-form solutions. Figure~\ref{fig:tauscan} checks these limits numerically and with simulations.

\subsection{\label{subsec:s1}Scenario 1: $\tau_a$ smallest scale}
When the active noise decorrelates before the particle relaxes in a potential well, we homogenize in two successive steps (Sec.~\ref{app:scaling1} of the Supplemental Material below). The first step, over the smallest scale $\tau_a$, averages out the active noise at fixed position and gives the Fokker-Planck equation of a passive particle with diffusion coefficient $D_t=D+D_a$. The second step, over $\tau_\lambda$, gives the passive cell problem, in which the stationary density $w_1(\hat{\mathbf{r}})$ and the vector corrector $\boldsymbol{\phi}_1(\hat{\mathbf{r}})$ solve
\begin{align}
-\hat{\nabla}\cdot\left(\mathbf{v}w_1\right)+D_t\hat{\nabla}^2w_1&=0\,,\label{eq:s1_w}\\
\mathbf{v}\cdot\hat{\nabla}\boldsymbol{\phi}_1+D_t\hat{\nabla}^2\boldsymbol{\phi}_1&=-\left(\mathbf{v}-\langle\mathbf{v}\rangle_1\right)\,,\label{eq:s1_phi}
\end{align}
with periodic boundary conditions. The drift velocity and the effective diffusion tensor are
\begin{align}
\langle\mathbf{v}\rangle&=\langle\mathbf{v}\rangle_1\,,\label{eq:s1_v}\\
\Dten&=D_t\mathds{1}+2D_t\,\mathrm{sym}\langle\hat{\nabla}\boldsymbol{\phi}_1\rangle_1+\mathrm{sym}\langle\boldsymbol{\phi}_1\otimes(\mathbf{v}-\langle\mathbf{v}\rangle_1)\rangle_1\,,\label{eq:s1_D}
\end{align}
where $\langle\cdot\rangle_1$ is the average over $w_1$. These are Eqs.~\eqref{eq:cell_w}-\eqref{eq:Dij} with $v_a=0$ and $D\to D_t$. We solve them numerically in two and three dimensions, whereas in one dimension they have the closed form of Reimann \textit{et al.} \cite{reimann-prl-2001,reimann-pr-2002}. There, $\mathbf{r}=x\,\mathbf{e}_x$ and $\mathbf{F}=F\mathbf{e}_x$, so that the tilted potential, Eq.~\eqref{eq:U}, becomes $U(x)=V(x)-Fx$, the drift velocity is $\langle\mathbf{v}\rangle=\langle v\rangle\mathbf{e}_x$, and the effective diffusion tensor reduces to the number $\Deff=\mathbf{e}_x\cdot\Dten\,\mathbf{e}_x$. With
\begin{equation}
I_\pm(x) = \frac{1}{D_t}\int_0^L dy\, \exp\left[\pm\frac{U(x)-U(x\mp y)}{D_t}\right]\,,
\end{equation}
they read
\begin{align}
\langle v\rangle &= \frac{L\left(1-e^{-FL/D_t}\right)}{\int_0^L dx\, I_+(x)}\,,\nonumber\\
\Deff &= D_t L^2\,\frac{\int_0^L dx\, I_+^2(x) I_-(x)}{\left[\int_0^L dx\, I_+(x)\right]^3}\,.
\label{eq:reimann}
\end{align}
These expressions are equivalent to Eqs.~\eqref{eq:case1_av1}-\eqref{eq:case1_av2} of the Supplemental Material.

\subsection{\label{subsec:s2}Scenario 2: $\tau_a\sim\tau_\lambda$ smallest scales}
When both scales are of the same order, neither variable can be eliminated first, and we homogenize over both in a single step (Sec.~\ref{app:scaling2} of the Supplemental Material below). The drift velocity and the effective diffusion tensor are then given by the general expression, Eqs.~\eqref{eq:cell_w}-\eqref{eq:Dij}. Here $w(\hat{\mathbf{r}},\boldsymbol{\eta})$ and $\boldsymbol{\chi}(\hat{\mathbf{r}},\boldsymbol{\eta})$ [or $\boldsymbol{\phi}$] depend on both the position in the cell and the active noise, and have no closed form. Since Eqs.~\eqref{eq:cell_w}, \eqref{eq:cell_chi} and \eqref{eq:cell} are linear, however, we solve them numerically to any accuracy (Sec.~\ref{sec:numerics}).

\indent One might neglect the coupling to $\boldsymbol{\eta}$ in $w$ and $\boldsymbol{\chi}$, keeping only their terms of order $v_a^0$. In one dimension, this gives the closed forms of Eqs.~\eqref{eq:case2_av1}-\eqref{eq:case2_av2} of the Supplemental Material, which are the passive results with the thermal diffusion coefficient $D$ alone, Eq.~\eqref{eq:reimann} with $D_t=D$. These closed forms miss the active force entirely: for $D=0.1$ and $\tau_a=1$, they give $\Deff=0.005$ instead of $0.065$ at $F=0.5$, and at large tilt they tend to $D$ instead of $D+D_a$. The active force must therefore be kept in the cell problems, and in the following we use the numerical solution of the general expression.

\subsection{\label{subsec:s3}Scenario 3: $\tau_\lambda$ smallest scale}
When the active noise varies slowly, we again homogenize in two successive steps, but in the reverse order (Sec.~\ref{app:scaling3} of the Supplemental Material below). The first step, over $\tau_\lambda$ at fixed $\boldsymbol{\eta}$, gives a passive particle in the potential tilted by $\mathbf{F}+v_a\boldsymbol{\eta}$. We denote by $\mathbf{v}_p(\mathbf{F})$ and $\mathsf{D}_p(\mathbf{F})$ the passive drift velocity and effective diffusion tensor at tilt $\mathbf{F}$, with thermal diffusion coefficient $D$. They are given by Eqs.~\eqref{eq:s1_w}-\eqref{eq:s1_D} with $D_t\to D$, and in one dimension by Eq.~\eqref{eq:reimann} with $D_t=D$. The second step, over the slow Ornstein-Uhlenbeck process, gives
\begin{align}
\langle\mathbf{v}\rangle &= \E_{\boldsymbol{\eta}}\!\left[\mathbf{v}_p(\mathbf{F}+v_a\boldsymbol{\eta})\right]\,, \label{eq:s3v}\\
\Dten &= \E_{\boldsymbol{\eta}}\!\left[\mathsf{D}_p(\mathbf{F}+v_a\boldsymbol{\eta})\right] + \tau_a\mathsf{S}\,. \label{eq:s3D}
\end{align}
Here $\E_{\boldsymbol{\eta}}$ is the average over the stationary Gaussian density of $\boldsymbol{\eta}$, of variance $1/2$ per component. The second term in Eq.~\eqref{eq:s3D} comes from the slow switching of the drift, since the particle runs with velocity $\mathbf{v}_p(\mathbf{F}+v_a\boldsymbol{\eta})$ for a time of order $\tau_a$. It is given by the vector corrector $\boldsymbol{\psi}(\boldsymbol{\eta})$ of the Ornstein-Uhlenbeck operator,
\begin{align}
\left(\frac12\nabla_{\boldsymbol{\eta}}^2-\boldsymbol{\eta}\cdot\nabla_{\boldsymbol{\eta}}\right)\boldsymbol{\psi}&=-\left[\mathbf{v}_p(\mathbf{F}+v_a\boldsymbol{\eta})-\langle\mathbf{v}\rangle\right]\,,\label{eq:s3_psi}\\
\mathsf{S}&=\mathrm{sym}\,\E_{\boldsymbol{\eta}}\!\left[\boldsymbol{\psi}\otimes\left(\mathbf{v}_p-\langle\mathbf{v}\rangle\right)\right]\,.\label{eq:s3_S}
\end{align}
Scenario 3 requires that the passive particle reaches its stationary state within $\tau_a$, including the escape from the potential wells, for the tilts $\mathbf{F}+v_a\boldsymbol{\eta}$ that matter. At small $D$ and well below $F_c$, the escape time can exceed $\tau_a$. Near the maximum of $\Deff$, however, the relevant tilts are close to or above $F_c$, where the escape is fast. Equation~\eqref{eq:s3D} is exact at order $\tau_a$, but at order 1 the term $\E_{\boldsymbol{\eta}}[\mathsf{D}_p]$ is not complete. In one dimension, the missing constant $\Delta$ has a closed form, given in Sec.~\ref{app:scaling3} of the Supplemental Material below; since it is small compared with $\tau_a\mathsf{S}$, we neglect it in the figures. In two and three dimensions, we do not compute it.
In one dimension, $\mathsf{S}$ reduces to a number, $S$ (Sec.~\ref{app:scaling3} of the Supplemental Material below),
\begin{equation}
S = \frac{2}{\sqrt{\pi}}\int_{-\infty}^{\infty}\!d\eta\, e^{\eta^2}\!\left[\int_{-\infty}^{\eta}\!d\eta'\,e^{-\eta'^2}\,\delta v_p(\eta')\right]^2,
\label{eq:s3}
\end{equation}
with $\delta v_p(\eta)=v_p(F+v_a\eta)-\langle v\rangle$. In any dimension, we expand $\mathbf{v}_p$ in Hermite polynomials. The Hermite polynomial $\mathrm{He}_k(z)$ has degree $k$, with $\mathrm{He}_0=1$, $\mathrm{He}_1=z$ and $\mathrm{He}_{k+1}(z)=z\,\mathrm{He}_k(z)-k\,\mathrm{He}_{k-1}(z)$. A multi-index $\alpha=(\alpha_1,\dots,\alpha_d)$ is a list of $d$ non-negative integers, of total degree $|\alpha|=\sum_i\alpha_i$. For each $\alpha$, we define the normalized product
\begin{equation}
h_\alpha(\mathbf{z})=\prod_{i=1}^d\frac{\mathrm{He}_{\alpha_i}(z_i)}{\sqrt{\alpha_i!}}\,.
\label{eq:halpha}
\end{equation}
We evaluate it at $\mathbf{z}=\sqrt{2}\boldsymbol{\eta}$, whose components are independent Gaussian variables of zero mean and unit variance. The $h_\alpha$ are then orthonormal, $\E_{\boldsymbol{\eta}}[h_\alpha h_\beta]=\delta_{\alpha\beta}$, and are the eigenfunctions of the Ornstein-Uhlenbeck operator of Eq.~\eqref{eq:s3_psi}, with eigenvalues $-|\alpha|$. Equation~\eqref{eq:s3_psi} then gives
\begin{equation}
\mathsf{S} = \sum_{|\alpha|\ge1}\frac{\mathbf{c}_\alpha\mathbf{c}_\alpha^T}{|\alpha|}\,,\qquad \mathbf{c}_\alpha = \E_{\boldsymbol{\eta}}\!\left[\mathbf{v}_p(\mathbf{F}+v_a\boldsymbol{\eta})\,h_\alpha(\sqrt{2}\boldsymbol{\eta})\right]\,.
\label{eq:Shermite}
\end{equation}
In one dimension, Eqs.~\eqref{eq:s3} and \eqref{eq:Shermite} agree to six digits. Since $\tau_a\mathsf{S}$ grows linearly with $\tau_a$, this term dominates at large persistence. Without potential and tilt, Eq.~\eqref{eq:s3D} gives $D+D_a$, as it should.

\indent This picture of the slow active force as a random tilt agrees with Ref.~\cite{straube-pre-2024} for active Brownian particles. There, the orientation is frozen over the reorientation time $\tau_R$, and the switching term is $\tau_R$ times the variance of the drift. For the Ornstein-Uhlenbeck force, each Hermite mode decays at its own rate, hence the factor $1/|\alpha|$ in Eq.~\eqref{eq:Shermite}. Moreover, unlike the force of an active Brownian particle, the Ornstein-Uhlenbeck force is Gaussian and unbounded. There is therefore no sharp shifted threshold, since rare large values of $\eta$ free the particle at any tilt. Equation~\eqref{eq:Shermite} also gives the dependence on the active velocity. When $v_a$ is small compared with the range of tilts over which $\mathbf{v}_p$ varies, only the modes $|\alpha|=1$ contribute, with $\mathbf{c}_\alpha=(v_a/\sqrt{2})\,\partial\mathbf{v}_p/\partial F_i$, which gives $\tau_a\mathsf{S}\simeq D_a\,\mathsf{J}\mathsf{J}^T$. Here $\mathsf{J}_{ki}=\partial v_{p,k}/\partial F_i$ is the derivative of the passive drift velocity with respect to the tilt, which measures how strongly the drift responds to a small change of the tilt. The switching term is thus the active diffusion coefficient amplified by the square of this response; it is largest near the critical tilt and grows as the thermal noise decreases. At $D=0.1$, this approximation is accurate for $v_a=0.1$, but at $v_a=0.45$ it overestimates $\mathsf{S}$ by up to a factor of two near $F_c$, so that we use the full Eq.~\eqref{eq:Shermite}. Without thermal noise, $\mathsf{J}$ diverges at $F_c$ and the expansion fails. The relevant tilts are then cut off by $v_a$ itself, and the enhancement relative to free diffusion scales as $1/v_a$ \cite{straube-pre-2024}.

\begin{figure*}[t]
  \includegraphics[width=\textwidth]{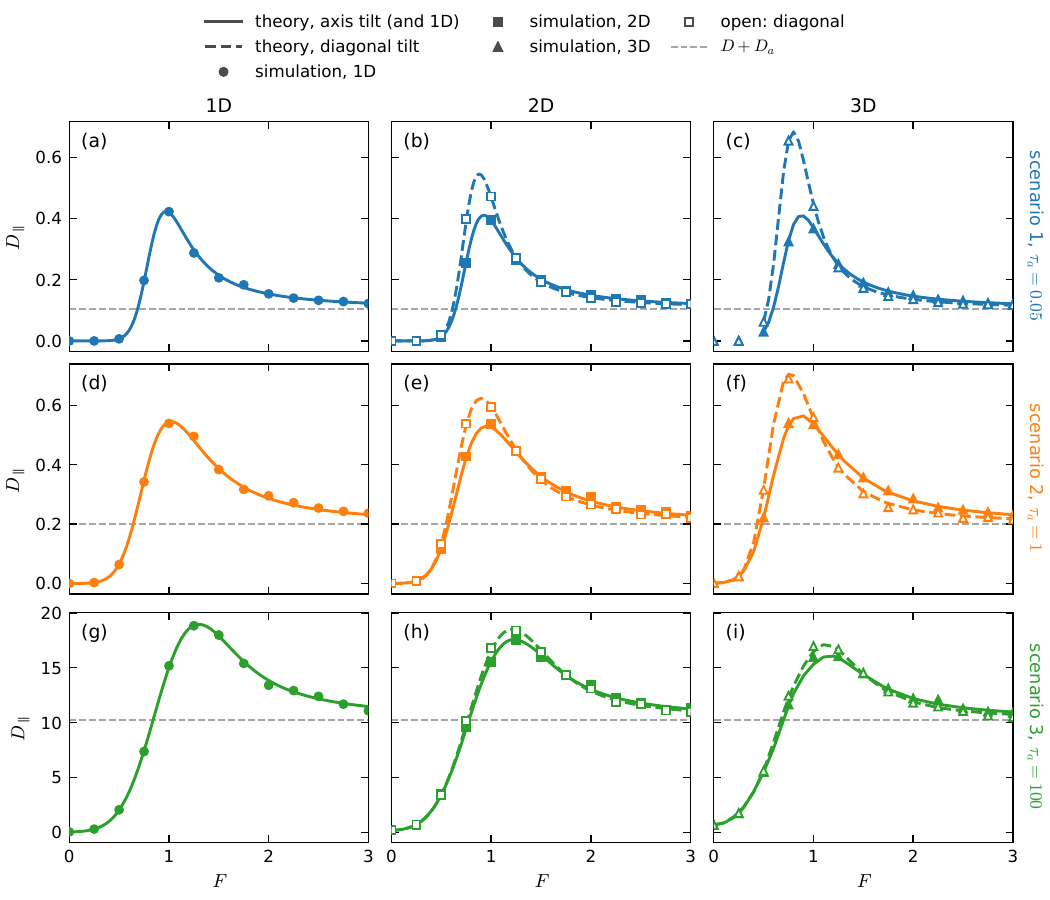}
  \caption{Effective diffusion coefficient along the tilt, $D_\parallel$ ($=\Deff$ in one dimension), versus the tilting force, for $D=0.1$ and $v_a=0.45$. Columns: one, two and three dimensions (lattices of Gaussian potential wells, Eq.~\eqref{eq:pot}). Rows: scenario 1, $\tau_a=0.05$ ($D_a=0.0051$), panels (a)-(c); scenario 2, $\tau_a=1$ ($D_a=0.10$), panels (d)-(f); scenario 3, $\tau_a=100$ ($D_a=10.1$), panels (g)-(i). Lines: theory of Sec.~\ref{sec:theory}. In one dimension, the lines are analytical for scenarios 1 and 3 [Eq.~\eqref{eq:reimann} with $D_t=D+D_a$; Eqs.~\eqref{eq:s3D}-\eqref{eq:s3}] and numerical for scenario 2. In two and three dimensions, all lines are numerical solutions of the cell problems [Eqs.~\eqref{eq:s1_w}-\eqref{eq:s1_D}; Eqs.~\eqref{eq:cell_w}-\eqref{eq:Dij}; Eqs.~\eqref{eq:s3v}-\eqref{eq:Shermite}]. Markers: simulations of Eqs.~\eqref{eq:LG_x}-\eqref{eq:LG_eta}, with $2\times10^4$ trajectories per point; circles, squares and triangles are for one, two and three dimensions, and error bars are standard errors (Sec.~\ref{sec:numerics}). Full lines and filled markers: tilt along a lattice axis. Dashed lines and open markers: diagonal tilt. Colors identify the scenario in all figures. Grey dashed lines: free diffusion coefficient, $D+D_a=0.105$, $0.20$ and $10.2$ for scenarios 1, 2 and 3. In three dimensions, the scenario-1 lines start at $F=0.5$, since the numerical solution is not converged below (Sec.~\ref{subsec:compare}).}
  \label{fig:Dpar}
\end{figure*}

\begin{figure*}[t]
  \centering
  \includegraphics{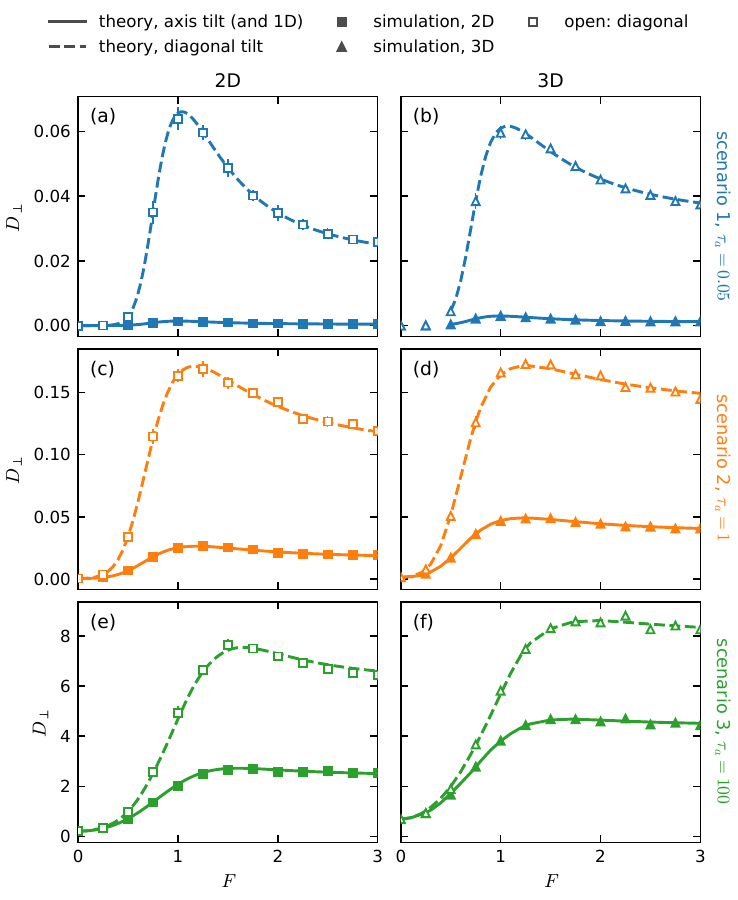}
  \caption{Mean effective diffusion coefficient perpendicular to the tilt, $D_\perp$, as a function of the tilting force. Columns: two and three dimensions. Rows: the three scenarios. Lines (numerical) and markers (simulations) as in Fig.~\ref{fig:Dpar}. The free diffusion coefficient, $D+D_a=0.105$, $0.20$ and $10.2$ for scenarios 1, 2 and 3, lies above the vertical range of the panels and is not shown.}
  \label{fig:Dperp}
\end{figure*}

\begin{figure*}[t]
  \includegraphics[width=\textwidth]{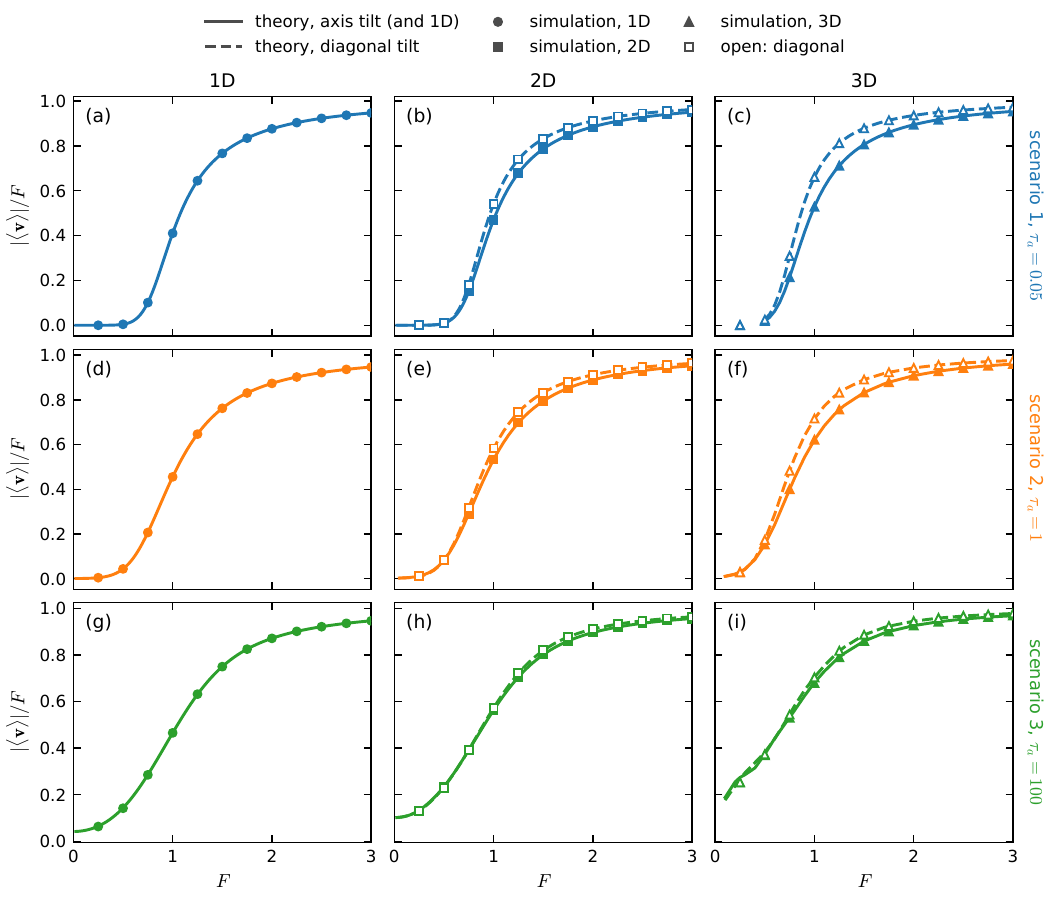}
  \caption{Relative drift velocity $|\langle\mathbf{v}\rangle|/F$, the drift velocity divided by the tilt, as a function of the tilting force. It goes from zero for a trapped particle to one for a free particle. Columns: one, two and three dimensions. Rows: the three scenarios. Lines and markers as in Fig.~\ref{fig:Dpar}.}
  \label{fig:mob}
\end{figure*}

\section{\label{sec:numerics}Numerical methods}

We use three terms throughout. \textit{Analytical} results are closed-form expressions evaluated by quadrature; they exist in one dimension for scenario 1, Eq.~\eqref{eq:reimann}, and for scenario 3, Eqs.~\eqref{eq:s3v}-\eqref{eq:s3}. \textit{Numerical} results are numerical solutions of the cell problems of Sec.~\ref{sec:theory}, which we use for scenario 2 in all dimensions and for all scenarios in two and three dimensions. Analytical and numerical results together form the \textit{theory}. \textit{Simulations} are direct integrations of the Langevin equations and are independent of the theory.

\subsection{Solution of the cell problems}
We represent the dependence on the position in the cell by Fourier series \cite{trefethen-book-2000,boyd-book-2001}. Each function is stored by its values on a regular grid in the unit cell, with $n$ points along each lattice axis and thus $n^d$ points in $d$ dimensions. Derivatives are those of the Fourier series through these values. We take $n$ odd, so that the Fourier modes on the grid come in pairs of opposite wave numbers. For $n$ even, the mode of highest wave number has no partner, and its derivative is not defined. We represent the dependence on the active noise by the polynomials $h_\alpha(\sqrt{2}\boldsymbol{\eta})$ of Eq.~\eqref{eq:halpha} \cite{boyd-book-2001}, keeping those of total degree $|\alpha|\le N$. The equations of Sec.~\ref{sec:theory} then become linear systems with sparse matrices, most of whose entries are zero. We solve Eq.~\eqref{eq:cell_w} with the normalization as an additional constraint, and Eq.~\eqref{eq:cell} with the condition $\langle\phi_i\rangle=0$.

\indent Scenarios 1 and 3 require only the passive problem, which is small enough to be solved directly by Gaussian elimination. In one dimension, we evaluate Eqs.~\eqref{eq:reimann}-\eqref{eq:s3} by quadrature. In two dimensions, we use $n=25$; there, $n=25$ and $n=33$ agree to five digits or better. In three dimensions, we use $n=17$ for scenario 1 and $n=13$ for scenario 3. In scenario 1, $n=15$, $17$ and $19$ agree to three digits or better for $F\ge0.9$, but at $F=0.5$, $n=17$ is not converged: along $[111]$, $D_\parallel=0.066$, $0.0635$ and $0.0633$ for $n=17$, $19$ and $21$. We therefore use $n=21$ at $F=0.5$ and $0.55$. Below $F=0.5$, even $n=21$ is not converged (Sec.~\ref{subsec:compare}), and we show the scenario-1 theory in three dimensions only for $F\ge0.5$. The averages over $\boldsymbol{\eta}$ in Eqs.~\eqref{eq:s3v}-\eqref{eq:Shermite} are computed by Gauss-Hermite quadrature, a weighted sum over fixed values of $\boldsymbol{\eta}$. We use $12$ values per direction in one and two dimensions and $8$ in three dimensions. In two dimensions, the results then agree with those for $32$ values per direction to two to three digits.

\indent Scenario 2 requires the full problem. In one dimension, we use $n=65$ and $N=30$. In two dimensions, $n=17$ and $N=8$ give $1.3\times10^4$ unknowns, and we solve this system directly by Gaussian elimination. In three dimensions, $n=15$ and $N=4$ give $1.2\times10^5$ unknowns, and we solve the system iteratively, by the generalized minimal residual method (GMRES) \cite{saad-siam-1986}. To speed up the iterations, we solve exactly, at each step, the equations for the position at fixed Hermite degree. The low degree $N=4$ is supported by two dimensions, where $N=4$ and $N=10$ agree to three digits at $F=0.5$ and $1$. In one dimension, a second solver, which uses a grid of positions instead of Fourier modes, gives the same results to eleven digits. In two dimensions, a finer grid ($n=25$, $N=12$) changes the results in the fourth digit at $F=0.5$, and only in the fifth or later digits for $F\ge0.9$. In three dimensions, the convergence is slower at low tilt, where the density concentrates at the bottom of the potential wells and a finer grid is needed. At $F=0.25$ along $[100]$, $D_\parallel=0.0276$, $0.0231$, $0.0246$, $0.02446$ and $0.02447$ for $n=13$, $15$, $17$, $19$ and $21$. We therefore use $n=19$ for scenario 2 at $0<F\le0.5$ in three dimensions, and $n=21$ at $F=0$, where $n=19$ and $21$ differ in the third digit. At higher tilt, the convergence is faster, and we use $n=15$: along $[111]$ at $F=1$, $D_\parallel=0.5558$, $0.5559$ and $0.5558$ for $n=15$, $17$ and $19$. Scenario 3 is more demanding in three dimensions, and with $n=13$ the results are accurate to about two digits. Along $[111]$ at $F=1$, for example, $D_\parallel=16.5$ for $n=13$ and $16.8$ for $n=15$ and $17$, while the simulations give $17.0\pm0.2$. In three dimensions, we also solve the cell problems at every simulated tilt, so that theory and simulations are compared at the same tilt.

\indent For the study at $D=0.01$, we solve the two-dimensional cell problems on finer grids, with $n=49$ for scenarios 1 and 3, and $n=25$ with $N=10$ for scenario 2. In three dimensions, the grids that our solvers can afford are not converged at this noise level, and we therefore report only simulations there.

\subsection{Simulations}
We integrate the Langevin equations, Eqs.~\eqref{eq:LG_x}-\eqref{eq:LG_eta}, with the Euler-Maruyama scheme \cite{kloeden-book-1992}. At each time step $\Delta t$, the position changes by its deterministic rate times $\Delta t$, plus a Gaussian random increment of variance $2D\Delta t$. The active noise is updated exactly: over $\Delta t$, it decays by the factor $e^{-\Delta t/\tau_a}$, and a Gaussian increment keeps its variance at $1/2$. We use $\Delta t=0.005$, except in the scan of Fig.~\ref{fig:tauscan}, where $\Delta t=\min(0.005,\tau_a/20)$. We follow $2\times10^4$ independent trajectories per parameter set, which start uniformly distributed in a cell, with the active noise drawn from its stationary Gaussian distribution. The duration $T$ of a trajectory is $T=2\times10^4$ in one dimension. In two and three dimensions, $T=600$ for $\tau_a=0.05$ and $1$, and $T=10^4$ for $\tau_a=100$, except for the three-dimensional scenario-2 simulations at $F=0.25$ and $0.5$, which use $T=2\times10^4$. We discard the first half of each trajectory to remove the effect of the initial condition. The drift velocity is the change of the mean position between $T/2$ and $T$, divided by $T/2$. The effective diffusion tensor is the change of the covariance of the position over the same time, divided, as in Eq.~\eqref{eq:def_D}, by twice the time interval, $T$. For the error bars, we split the trajectories into ten groups of equal size and compute the drift velocity and the effective diffusion tensor in each group. The error bar is the standard error of these ten values. At $D=0.1$ in two and three dimensions, the runs for the axis and the diagonal tilt use the same random numbers, so that the two directions are not statistically independent, which causes no bias. The computation uses single precision, and to keep it accurate over long runs, we store the position in two parts, its cell and its position within the cell. We checked the code against an independent program in double precision at six parameter sets in two and three dimensions. The drift velocities agree within about two standard errors, and the effective diffusion coefficients agree within the error bars at eleven of twelve values and within three standard errors at the last. The code also reproduces the analytical one-dimensional result for a passive particle, Eq.~\eqref{eq:reimann}, at 15 tilts for each of $D=0.01$ and $0.1$, with all but one of the values within about two standard errors of it.

\section{\label{sec:results}Results}

We simulate each scenario in its own regime, $\tau_a=0.05$, $1$ and $100$, and compare it with its own theory. We group the results by quantity, with one, two and three dimensions side by side. Figure~\ref{fig:Dpar} shows the effective diffusion coefficient along the tilt, Fig.~\ref{fig:Dperp} the effective diffusion coefficient perpendicular to the tilt, and Fig.~\ref{fig:mob} the drift velocity divided by the tilt, $|\langle\mathbf{v}\rangle|/F$, which we call the relative drift velocity. Figure~\ref{fig:tauscan} shows the crossover between the scenarios, and Figs.~\ref{fig:Dstudy} and \ref{fig:DperpD} show the dependence on the thermal diffusion coefficient. In each of Figs.~\ref{fig:Dpar}-\ref{fig:mob}, the rows are the three scenarios and the columns the dimensions, and the panels of a row share the same vertical scale. In one dimension, $D_\parallel=\Deff$. In two and three dimensions, solid lines and filled markers are for a tilt along a lattice axis, $[10]$ and $[100]$, and dashed lines and open markers for a diagonal tilt, $[11]$ and $[111]$. Circles, squares and triangles are for one, two and three dimensions.

\subsection{Diffusion along the tilt}
Figure~\ref{fig:Dpar} shows the effective diffusion coefficient along the tilt as a function of the tilting force $F$. In scenario 1, Figs.~\ref{fig:Dpar}(a)-(c), the particle is trapped at low tilt, $D_\parallel\ll D+D_a$. As the tilt increases, the effective diffusion coefficient increases and reaches its maximum close to the critical tilt, $F_c\approx1$ in all directions; in one dimension, $\Deff=0.42$ at $F=0.98$, about four times $D+D_a$. For larger tilts, the effective diffusion coefficient decreases towards the free value, $D+D_a$, as the influence of the potential vanishes. Since $D_a=0.0051$ is small compared with $D$, scenario 1 is close to the passive case \cite{reimann-prl-2001,reimann-prl-2008}.

\indent In scenario 2, Figs.~\ref{fig:Dpar}(d)-(f), the trend is similar, but the active force is stronger, $D_a=0.10$, and the maximum is higher, $\Deff=0.55$ at $F=1.03$ in one dimension. Below the critical tilt, the active force helps the particle over the barriers. At $F=0.5$, $\Deff=0.065$, against $0.007$ in scenario 1. In this regime, the active force must be kept in the cell problems, and we use the numerical solution of the general expression.

\indent In scenario 3, Figs.~\ref{fig:Dpar}(g)-(i), the behavior is different. The maximum of the effective diffusion coefficient is about $45$ times larger than in scenario 1, and it is shifted above $F_c$ and broadened, with $\Deff=19$ at $F=1.3$ in one dimension. The slowly varying active tilt, $F+v_a\eta$, sweeps through $F_c$, so that the particle alternates between trapped and running phases, each lasting a time of order $\tau_a$, Fig.~\ref{fig:regimes}(c). The switching term $\tau_a\mathsf{S}$ of Eq.~\eqref{eq:s3D} then dominates, and even without tilt the particle is not trapped. Above the maximum, $D_\parallel$ decreases slowly towards $D+D_a=10.2$.

\indent In two and three dimensions, we find the same three behaviors, but the direction of the tilt matters. A diagonal tilt gives a higher maximum of $D_\parallel$, at a lower tilt, than a tilt along an axis. In scenario 2, for instance, $D_\parallel=0.70$ at $F=0.75$ for $[111]$, against $0.56$ at $F=0.9$ for $[100]$. Since the critical tilts are almost equal in both directions (Sec.~\ref{subsec:pot}), the difference comes from noise-assisted escapes below $F_c$, not from the deterministic threshold.

\begin{figure}[t]
  \includegraphics[width=\columnwidth]{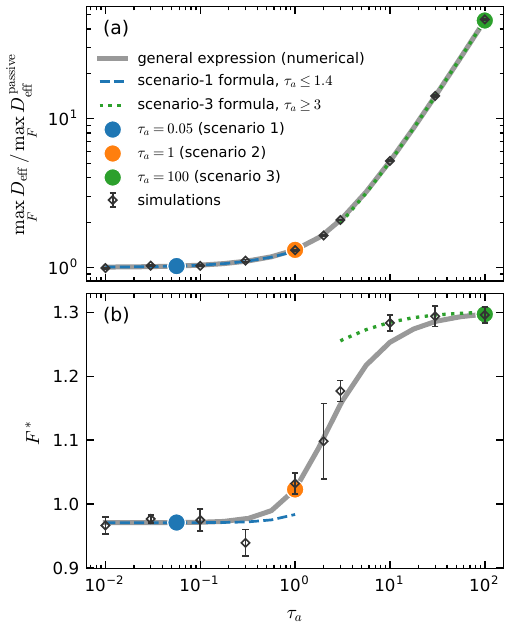}
  \caption{Crossover between the scenarios in one dimension, at $D=0.1$ and $v_a=0.45$. (a) Maximum over the tilt of $\Deff$, divided by its passive value. (b) Tilt $F^*$ of the maximum. Solid grey line: numerical solution of the general expression, Eqs.~\eqref{eq:cell_w}-\eqref{eq:Dij} of Sec.~\ref{subsec:general}; each point of the line is a separate calculation at fixed $\tau_a$, for observation times much longer than $\tau_a$. Dashed line: analytical scenario-1 formula, with $D\to D+D_a$, shown for $\tau_a\le1.4$. Dotted line: analytical scenario-3 formula, Eq.~\eqref{eq:s3D}, shown for $\tau_a\ge3$. Outside these ranges, the approximations no longer describe the solid line. Filled circles: the three values of $\tau_a$ used in Figs.~\ref{fig:Dpar}-\ref{fig:mob}, $\tau_a=0.05$ (blue, scenario 1), $1$ (orange, scenario 2) and $100$ (green, scenario 3). Open diamonds: simulations, with nine tilts per $\tau_a$ and a run length of $\max(400,400\tau_a)$.}
  \label{fig:tauscan}
\end{figure}

\indent Figure~\ref{fig:tauscan} shows how persistence controls the maximum. We solve the general expression, Eqs.~\eqref{eq:cell_w}-\eqref{eq:Dij} of Sec.~\ref{subsec:general}, for $\tau_a$ between $0.01$ and $100$, at fixed $v_a$ and $D$. For $\tau_a\lesssim0.3$, the maximum stays close to the passive value, slightly above it, at the passive position $F^*=0.97$, in agreement with the scenario-1 formula. Around $\tau_a\sim\tau_\lambda$, the maximum starts to grow and moves to larger tilts. For $\tau_a\gtrsim10$, it grows linearly with $\tau_a$, as the switching term predicts, and the scenario-3 formula gives the same result. At $\tau_a=100$, the maximum is $46$ times the passive one, at $F^*=1.30$. At fixed $v_a$, most of this rise reflects the growth of $D_a=v_a^2\tau_a/2$. Relative to the free diffusion coefficient $D+D_a$, the maximum is $4.2$ for the passive particle, $4.0$ in scenario 1 and $1.9$ in scenario 3. The scenario-1 formula describes the peak up to $\tau_a\approx1.4$, and the scenario-3 formula from $\tau_a\approx3$; in between, only the general expression applies. The simulations agree with the solid line over the whole range. The largest deviation occurs at $\tau_a=2$, where the simulated maximum lies about two and a half standard errors below the line. Runs of half and a quarter of the length give values within three standard errors of the full runs, also at $\tau_a=100$. The three scenarios are thus limits of one theory, joined by a smooth crossover.

\subsection{Diffusion perpendicular to the tilt}
Figure~\ref{fig:Dperp} shows the effective diffusion coefficient perpendicular to the tilt in two and three dimensions. For a tilt along a lattice axis, in scenarios 1 and 2, the particle slides along its row of potential wells, and $D_\perp$ stays small, Figs.~\ref{fig:Dperp}(a)-(d). For a diagonal tilt, the particle must pass between the potential wells, and above $F_c$, $D_\perp$ becomes a sizable fraction of $D_\parallel$. In three dimensions for scenario 2, for example, $D_\perp=0.16$ against $D_\parallel=0.25$ at $F=2$. In scenario 3, Figs.~\ref{fig:Dperp}(e)-(f), the slow active force also points sideways, so that $D_\perp$ is large for both directions of the tilt, of the order of $D_a$. At $F=2$ in three dimensions, $D_\perp=4.6$ and $8.6$ for $[100]$ and $[111]$, compared with $D+D_a=10.2$. The geometry of the potential and the direction of the tilt therefore control how much a driven active particle spreads sideways.

\subsection{Drift velocity}
Figure~\ref{fig:mob} shows the relative drift velocity $|\langle\mathbf{v}\rangle|/F$, which goes from zero, for a particle trapped in the potential, to one, for a free particle. In all three scenarios, the relative drift velocity increases sharply around $F_c$. Below $F_c$, it depends strongly on the persistence of the active force: at $F=0.5$ in one dimension, $|\langle v\rangle|/F=0.004$, $0.044$ and $0.14$ for $\tau_a=0.05$, $1$ and $100$. In scenario 3, the particle runs whenever $F+v_a\eta>F_c$, so that its relative drift velocity remains finite as $F\to0$, $|\langle v\rangle|/F\approx0.04$ in one dimension. In two and three dimensions, around and above the critical tilt, a diagonal tilt gives a higher relative drift velocity than a tilt along an axis. The reason is the same as above: the particle starts running at a lower tilt. At low tilt, $F\lesssim0.5$, the tilt along an axis can give the higher relative drift velocity.

\subsection{Dependence on the thermal diffusion coefficient}
\begin{figure*}[t]
  \includegraphics[width=\textwidth]{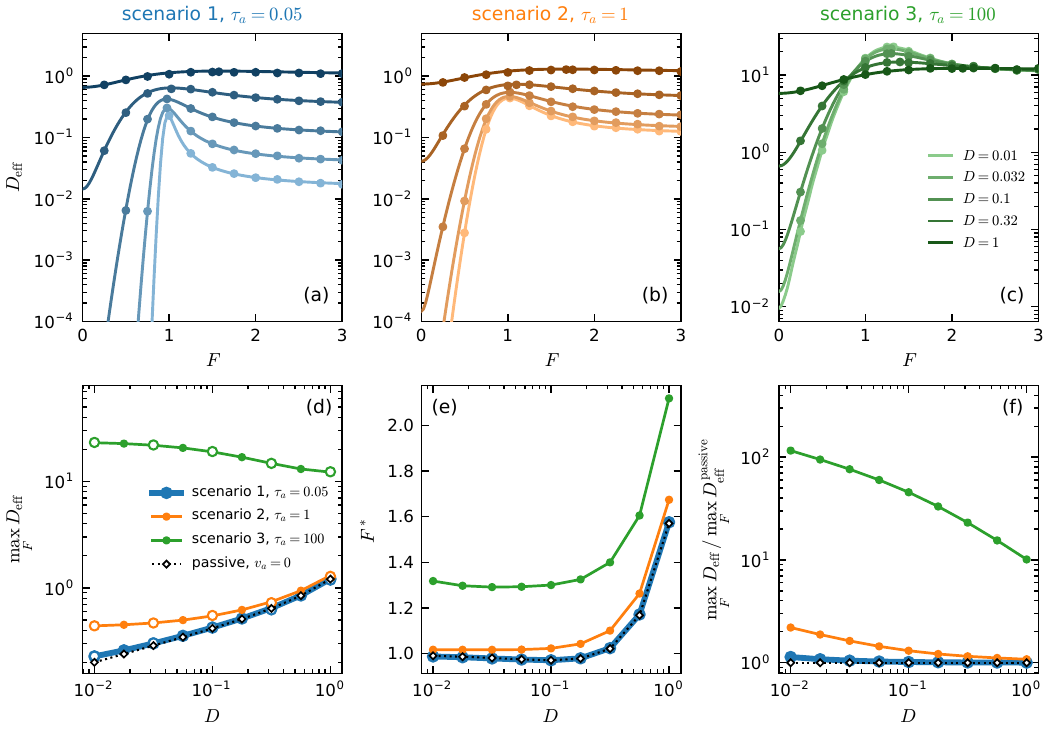}
  \caption{Dependence on the thermal diffusion coefficient in one dimension, $v_a=0.45$. (a)-(c) Effective diffusion coefficient as a function of the tilting force, for $D=0.01$, $0.032$, $0.1$, $0.32$ and $1$ (light to dark), in scenario 1, $\tau_a=0.05$, scenario 2, $\tau_a=1$, and scenario 3, $\tau_a=100$. Lines: theory, analytical for scenarios 1 and 3 [Eq.~\eqref{eq:reimann} with $D_t=D+D_a$; Eqs.~\eqref{eq:s3D}-\eqref{eq:Shermite}] and numerical for scenario 2 [general expression]. Markers: simulations, $2\times10^4$ trajectories per point. The run length is set from the predicted correlation time and doubled until the standard error is small, so that the error bars are smaller than the symbols. Points with $\Deff<10^{-3}$ are not simulated. (d) Maximum over the tilt, $\max_F\Deff$, for nine values of $D$. Black dotted line and open diamonds: passive particle. The passive and scenario~1 curves nearly coincide in (d)-(f), since $D_a\ll D$ except at the smallest $D$. Open markers: largest simulated value. (e) Tilt $F^*$ of the maximum. (f) Maximum relative to that of the passive particle at the same $D$. We locate the maximum by computing $\Deff$ on a grid of tilts with spacing $0.05$, and then refining it to within $0.002$ between the two neighboring grid points (Brent's method).}
  \label{fig:Dstudy}
\end{figure*}

The giant enhancement of diffusion of a passive particle grows as the thermal noise decreases. To see how the active force modifies it, we vary the thermal diffusion coefficient over two decades, $0.01\le D\le1$, at fixed $v_a=0.45$ and in one dimension, Fig.~\ref{fig:Dstudy}. Figures~\ref{fig:Dstudy}(a)-(c) show the full curves $\Deff(F)$, which we compare with simulations at the tilts where $\Deff>10^{-3}$. Below this value, a particle does not leave its potential well within any affordable simulation time, and only the theory gives $\Deff$. Over the whole range of $D$, the simulations agree with the theory.

\indent In scenario 1, the effective diffusion coefficient below the critical tilt is thermally activated and collapses as $D$ decreases. At $F=0.5$, $\Deff=0.26$, $7\times10^{-3}$ and $3\times10^{-18}$ for $D=0.32$, $0.1$ and $0.01$, while the peak at $F_c$ becomes sharper. In scenario 2, the active force removes this collapse: at $F=0.5$ and $D=0.01$, $\Deff=2.8\times10^{-3}$, fifteen orders of magnitude above scenario 1. Above the critical tilt, both tend to the free value $D+D_a$. In scenario 3, the curves cross near $F=0.8$. Below this tilt, a larger thermal noise increases $\Deff$, since it helps the particle out of the trapped phases. Above it, a smaller noise gives a larger $\Deff$, since it makes the switch between trapped and running phases sharper. All curves join the free value $D+D_a\approx10$ at large tilt.

\indent Figures~\ref{fig:Dstudy}(d)-(e) show the maximum over the tilt, $\max_F\Deff$, and the tilt $F^*$ at which it is reached, and Fig.~\ref{fig:Dstudy}(f) shows the maximum relative to that of a passive particle. Scenarios 1 and 2 behave like a passive particle. The maximum increases with $D$, from $0.23$ and $0.44$ at $D=0.01$ to $1.21$ and $1.31$ at $D=1$, and is reached close to the critical tilt, $F^*\approx1.0$, as long as $D\lesssim0.2$. The active force matters most at small $D$. In scenario 1, it raises the maximum only slightly, most at $D=0.01$, where $D_a=0.0051$ is half of $D$, and the change is negligible at $D=1$. In scenario 2, the maximum is $2.2$ times the passive one at $D=0.01$, and $1.08$ times at $D=1$. At small $D$, the escape from the potential wells is controlled by the active force rather than by the thermal noise. Scenario 3 behaves in the opposite way. The maximum is ten to a hundred times larger than in scenario 1 and decreases with $D$, from $23$ at $D=0.01$ to $12$ at $D=1$. It is reached above the critical tilt, $F^*\approx1.3$, and moves to larger tilts at large $D$. Relative to the passive particle, the enhancement goes from a factor $10$ at $D=1$ to a factor $115$ at $D=0.01$. Relative to the free diffusion coefficient $D+D_a$, however, the maximum at $D=0.01$ is $2.3$, against $20$ for the passive particle. At $D=0.01$, the largest simulated values agree with this maximum, Fig.~\ref{fig:Dstudy}(d). The switching term $\tau_a\mathsf{S}$ dominates here; it is largest when the passive drift $v_p(F+v_a\eta)$ changes sharply with the active tilt, that is, at small thermal noise.

\begin{figure*}[t]
  \includegraphics[width=\textwidth]{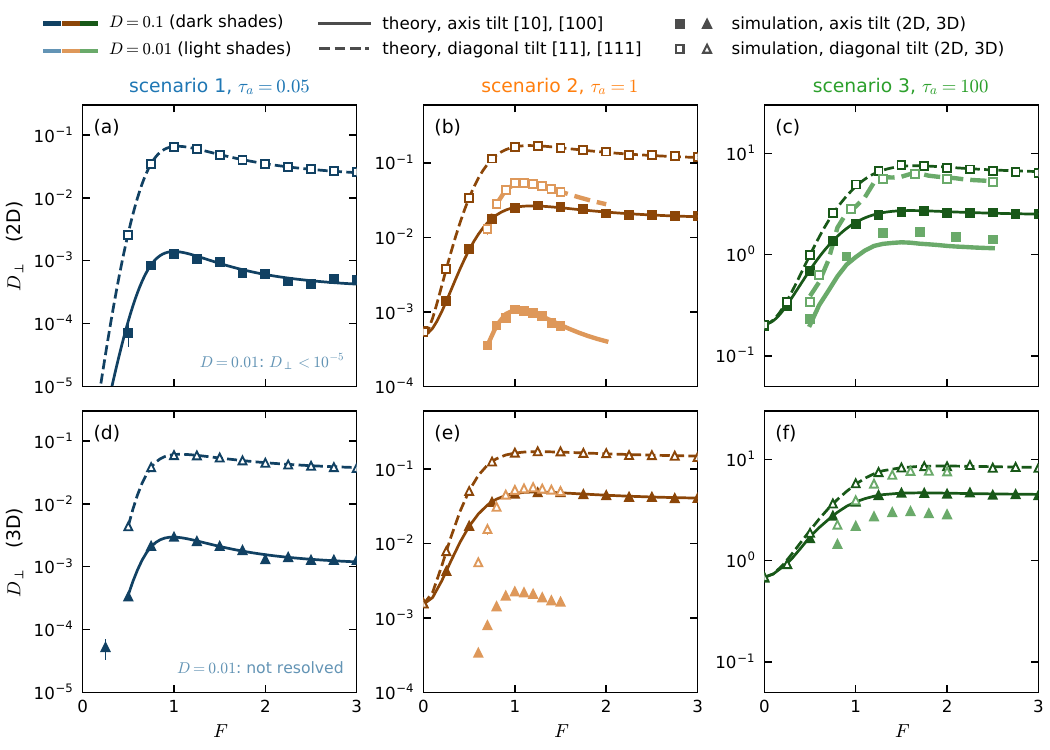}
  \caption{Effective diffusion coefficient perpendicular to the tilt at two thermal diffusion coefficients, $D=0.1$ (dark) and $D=0.01$ (light). Top: two dimensions. Bottom: three dimensions. Columns: scenario 1, $\tau_a=0.05$; scenario 2, $\tau_a=1$; scenario 3, $\tau_a=100$; $v_a=0.45$. Solid lines and filled markers: tilt along $[10]$ or $[100]$. Dashed lines and open markers: tilt along $[11]$ or $[111]$. Lines: theory, from numerical solutions of the cell problems; there is no converged numerical solution in three dimensions at $D=0.01$. In three dimensions, the scenario-1 line at $D=0.1$ starts at $F=0.5$, as in Fig.~\ref{fig:Dpar}. In two dimensions, the scenario-2 line at $D=0.01$ starts at $F=0.7$, since the numerical solution is not converged below. Markers: simulations, shown where $D_\perp$ exceeds twice its standard error. In scenario 1 at $D=0.01$, $D_\perp$ is below $10^{-5}$ in two dimensions and is not resolved by the simulations in three dimensions. The vertical range differs between scenarios.}
  \label{fig:DperpD}
\end{figure*}

\indent In two and three dimensions at $D=0.01$, the effective diffusion coefficient along the tilt shows no new behavior. Along an axis, its maximum is close to the one-dimensional one, and along a diagonal, it is larger, as at $D=0.1$. The diffusion perpendicular to the tilt, on the other hand, changes qualitatively, Fig.~\ref{fig:DperpD}, whose vertical range differs between the columns. To leave its row of potential wells sideways, a particle must cross a barrier that the tilt does not lower. In scenario 1, this crossing is thermally activated and disappears at small $D$: for a diagonal tilt at $F=1.2$, $D_\perp$ drops from $0.06$ at $D=0.1$ to below $10^{-5}$ at $D=0.01$. In scenario 2, the active force pushes the particle over the transverse barrier. Along $[11]$ and $[111]$, $D_\perp$ only drops by a factor of three, from $0.17$ to $0.05$. Along a lattice axis, it drops from $0.03$ to $10^{-3}$ in two dimensions, and from $0.05$ to $2\times10^{-3}$ in three dimensions. In scenario 3, $D_\perp$ changes by at most a factor of two: at $F=1.2$ along $[11]$, $D_\perp=6.3$ and $5.2$ for $D=0.1$ and $0.01$, and along $[10]$, $D_\perp=2.5$ and $1.2$. At weak thermal noise, the sideways spreading of a driven particle is therefore caused by the active force alone. At fixed $v_a$, this requires that the active force persists over the time needed to cross a potential well, $\tau_a\gtrsim\tau_\lambda$. A short-lived active force of the same $v_a$ has a small $D_a$ and acts as a weak additional white noise. In three dimensions at $D=0.01$, the cell problems require resolutions beyond our solvers, and we show only simulations there.

\subsection{\label{subsec:compare}Comparison between theory and simulations}
In all panels of Figs.~\ref{fig:Dpar}-\ref{fig:mob}, the theory agrees with the simulations. For $F\ge0.5$, the differences in the effective diffusion coefficients are comparable to the error bars. A few points lie clearly outside the error bars; most of them are drift velocities, which are measured more precisely, so that small systematic differences become visible. In three dimensions, the numerical solution converges slowly at low tilt (Sec.~\ref{sec:numerics}); along $[111]$ in scenario 1 at $F=0.5$, the simulations give $D_\parallel=0.063$, as the grid $n=21$ used there. In one dimension, scenarios 1 and 3 are approximations, and the differences are their corrections of higher order (Sec.~\ref{subsec:general}). At lower tilt, the simulations deviate visibly from the theory. In scenario 1 in three dimensions, the numerical solution is not converged below $F\approx0.5$. At $F=0.25$, grids with $n=17$, $19$ and $21$ give $D_\parallel$ between $1\times10^{-4}$ and $9\times10^{-4}$, and the simulations give $2\times10^{-4}$ to $3\times10^{-4}$, within this range. We therefore show this curve only for $F\ge0.5$. In scenario 3, the simulations give a lower drift than the theory for $F\le0.5$. Since the general result of Sec.~\ref{subsec:general} agrees with the simulations there in one dimension, this difference is the error of the scenario-3 approximation, to which the coarse grid adds in three dimensions. For scenario 2 at low tilt in three dimensions, we ran long simulations ($T=2\times10^4$). At $F=0.25$ along $[100]$, they give $D_\parallel=0.0250\pm0.0004$, against $0.0245$ from the theory. At $F=0$, where the diffusion is very small, the theory gives $1.5\times10^{-3}$ and the simulations give $(1.6\pm0.1)\times10^{-3}$.

\section{\label{sec:conclusion}Conclusion}

Active particles often move in complex environments. In this work, we combined the active force, a periodic potential representing the environment, and a tilting force in one model. We derived the long-time drift velocity and effective diffusion tensor of an active Ornstein-Uhlenbeck particle in one, two and three dimensions. Three scenarios arise, depending on how the persistence time $\tau_a$ compares with the relaxation time $\tau_\lambda$ in a potential well, and we derived each of them by multiple scale analysis and homogenization.

\indent For a short persistence, $\tau_a\ll\tau_\lambda$, the active force acts as an additional white noise, $D\to D+D_a$, and the classical results for passive particles apply. For a long persistence, $\tau_a\gg\tau_\lambda$, the active force acts as a slowly switching tilt. The drift velocity is then the passive one averaged over the active tilt, and the effective diffusion coefficient gains a switching contribution proportional to $\tau_a$, which shifts and broadens the giant enhancement of diffusion. In the intermediate scenario, $\tau_a\sim\tau_\lambda$, no reduction applies, and the drift velocity and the effective diffusion tensor are given by a general expression. It contains the active force through the stationary density and the corrector of the full problem in position and active noise. This problem has no closed form but is readily solved numerically, and its solution joins the two limits smoothly as $\tau_a$ varies.

\indent In one dimension, the theory is analytical for scenarios 1 and 3 and numerical for scenario 2; in two and three dimensions, it is numerical for all scenarios. In all cases, it agrees with simulations of the Langevin equations, with differences in the effective diffusion coefficient comparable to the error bars. The larger deviations at low tilt come from the scenario-3 approximation and from the numerical grids in three dimensions. In two and three dimensions, the direction of the tilt controls the diffusion perpendicular to it. A tilt along a lattice axis channels the particle along rows of potential wells, whereas a diagonal tilt spreads it across them.

\indent The thermal noise sets the scale of these effects. As $D$ decreases, the maximum of the effective diffusion coefficient decreases for a short persistence, as for a passive particle, but increases for a long persistence. At $D=0.01$ in one dimension, it reaches $115$ times the passive value. In two and three dimensions at weak noise, the diffusion perpendicular to the tilt is caused by the active force alone. At fixed $v_a$ and $\tau_a\ll\tau_\lambda$, it vanishes, since $D_a$ is then small: at $D=0.01$, $D_\perp<10^{-5}$ in two dimensions, and it is below the resolution of the simulations in three. For $\tau_a\gtrsim\tau_\lambda$, the persistent active force carries the particle over the transverse barriers, and $D_\perp$ remains finite. Homogenization reduces the intermediate scenario to two stationary linear cell problems in position and active noise, which are solved in seconds to minutes per point in one and two dimensions. In three dimensions at weak thermal noise, the required resolution exceeds what our solvers can afford, and we rely on simulations.

\indent These results suggest possible applications. Below the critical tilt, the drift and the diffusion of an active particle depend on its persistence by orders of magnitude. At $F=0.5$ and the same active velocity $v_a$, the relative drift velocity changes by a factor of about thirty between $\tau_a=0.05$ and $\tau_a=100$. A periodic structure with a moderate bias might therefore separate active particles by persistence, with a resolution given by the effective diffusion coefficient, Eqs.~\eqref{eq:Dij} and \eqref{eq:s3D}. In porous media and tissues, these results may help to describe the hopping and trapping of bacteria or microrobots under a bias. In two and three dimensions, the direction of the bias relative to the structure controls the lateral spreading. On surfaces, a short persistence may favor trapping in the periodicities, and thus adhesion, whereas a long persistence may let the bacteria run across them. These predictions can be tested with active colloids or bacteria on periodically structured surfaces or in optical potentials, where the persistence time, the period and the bias can be tuned \cite{volpe-sm-2011,militaru-nc-2021}. A natural extension is to active Brownian particles \cite{straube-pre-2024}, whose orientation dynamics changes the statistics of the active force. We expect the homogenization to proceed in the same way, with the orientation as the variable of the cell problem.

\section*{Data availability}
{\interlinepenalty=10000 The code and data that support the findings of this article are openly available at \url{https://github.com/jvachier/giant-diffusion-active-particles}.\par}

\begin{acknowledgments}
I gratefully acknowledge Ralf Eichhorn for his contributions to the early stages of this work. I thank Marc S. Simon, Kristian S. Olsen, Anthony Bonfils, John S. Wettlaufer and Sivaramakrishnan Ravichandran for helpful conversations. Generative AI has been used in this work.
\end{acknowledgments}
\vspace*{\fill}

\bibliography{biblio}

\begin{thebibliography}{95}%
\makeatletter
\providecommand \@ifxundefined [1]{%
 \@ifx{#1\undefined}
}%
\providecommand \@ifnum [1]{%
 \ifnum #1\expandafter \@firstoftwo
 \else \expandafter \@secondoftwo
 \fi
}%
\providecommand \@ifx [1]{%
 \ifx #1\expandafter \@firstoftwo
 \else \expandafter \@secondoftwo
 \fi
}%
\providecommand \natexlab [1]{#1}%
\providecommand \enquote  [1]{``#1''}%
\providecommand \bibnamefont  [1]{#1}%
\providecommand \bibfnamefont [1]{#1}%
\providecommand \citenamefont [1]{#1}%
\providecommand \href@noop [0]{\@secondoftwo}%
\providecommand \href [0]{\begingroup \@sanitize@url \@href}%
\providecommand \@href[1]{\@@startlink{#1}\@@href}%
\providecommand \@@href[1]{\endgroup#1\@@endlink}%
\providecommand \@sanitize@url [0]{\catcode `\\12\catcode `\$12\catcode
  `\&12\catcode `\#12\catcode `\^12\catcode `\_12\catcode `\%12\relax}%
\providecommand \@@startlink[1]{}%
\providecommand \@@endlink[0]{}%
\providecommand \url  [0]{\begingroup\@sanitize@url \@url }%
\providecommand \@url [1]{\endgroup\@href {#1}{\urlprefix }}%
\providecommand \urlprefix  [0]{URL }%
\providecommand \Eprint [0]{\href }%
\providecommand \doibase [0]{http://dx.doi.org/}%
\providecommand \selectlanguage [0]{\@gobble}%
\providecommand \bibinfo  [0]{\@secondoftwo}%
\providecommand \bibfield  [0]{\@secondoftwo}%
\providecommand \translation [1]{[#1]}%
\providecommand \BibitemOpen [0]{}%
\providecommand \bibitemStop [0]{}%
\providecommand \bibitemNoStop [0]{.\EOS\space}%
\providecommand \EOS [0]{\spacefactor3000\relax}%
\providecommand \BibitemShut  [1]{\csname bibitem#1\endcsname}%
\let\auto@bib@innerbib\@empty
\bibitem [{\citenamefont {Fulde}\ \emph {et~al.}(1975)\citenamefont {Fulde},
  \citenamefont {Pietronero}, \citenamefont {Schneider},\ and\ \citenamefont
  {Str{\"a}ssler}}]{fulde-prl-1975}%
  \BibitemOpen
  \bibfield  {author} {\bibinfo {author} {\bibfnamefont {P.}~\bibnamefont
  {Fulde}}, \bibinfo {author} {\bibfnamefont {L.}~\bibnamefont {Pietronero}},
  \bibinfo {author} {\bibfnamefont {W.}~\bibnamefont {Schneider}}, \ and\
  \bibinfo {author} {\bibfnamefont {S.}~\bibnamefont {Str{\"a}ssler}},\
  }\href@noop {} {\bibfield  {journal} {\bibinfo  {journal} {Phys. Rev. Lett.}\
  }\textbf {\bibinfo {volume} {35}},\ \bibinfo {pages} {1776} (\bibinfo {year}
  {1975})}\BibitemShut {NoStop}%
\bibitem [{\citenamefont {Lindner}\ \emph {et~al.}(2001)\citenamefont
  {Lindner}, \citenamefont {Kostur},\ and\ \citenamefont
  {Schimansky-Geier}}]{lindner-fnl-2001}%
  \BibitemOpen
  \bibfield  {author} {\bibinfo {author} {\bibfnamefont {B.}~\bibnamefont
  {Lindner}}, \bibinfo {author} {\bibfnamefont {M.}~\bibnamefont {Kostur}}, \
  and\ \bibinfo {author} {\bibfnamefont {L.}~\bibnamefont {Schimansky-Geier}},\
  }\href@noop {} {\bibfield  {journal} {\bibinfo  {journal} {Fluct. Noise
  Lett.}\ }\textbf {\bibinfo {volume} {1}},\ \bibinfo {pages} {R25} (\bibinfo
  {year} {2001})}\BibitemShut {NoStop}%
\bibitem [{\citenamefont {Risken}(1996)}]{risken-book-1996}%
  \BibitemOpen
  \bibfield  {author} {\bibinfo {author} {\bibfnamefont {H.}~\bibnamefont
  {Risken}},\ }in\ \href@noop {} {\emph {\bibinfo {booktitle} {The
  {F}okker-{P}lanck {E}quation}}}\ (\bibinfo  {publisher} {Springer},\ \bibinfo
  {year} {1996})\ pp.\ \bibinfo {pages} {63--95}\BibitemShut {NoStop}%
\bibitem [{\citenamefont {Barone}\ and\ \citenamefont
  {Paterno}(1982)}]{barone-book-1982}%
  \BibitemOpen
  \bibfield  {author} {\bibinfo {author} {\bibfnamefont {A.}~\bibnamefont
  {Barone}}\ and\ \bibinfo {author} {\bibfnamefont {G.}~\bibnamefont
  {Paterno}},\ }\href@noop {} {\emph {\bibinfo {title} {Physics and
  applications of the {J}osephson effect}}},\ Vol.~\bibinfo {volume} {1}\
  (\bibinfo  {publisher} {Wiley Online Library},\ \bibinfo {year}
  {1982})\BibitemShut {NoStop}%
\bibitem [{\citenamefont {Reimann}(2002)}]{reimann-pr-2002}%
  \BibitemOpen
  \bibfield  {author} {\bibinfo {author} {\bibfnamefont {P.}~\bibnamefont
  {Reimann}},\ }\href@noop {} {\bibfield  {journal} {\bibinfo  {journal} {Phys.
  Rep.}\ }\textbf {\bibinfo {volume} {361}},\ \bibinfo {pages} {57} (\bibinfo
  {year} {2002})}\BibitemShut {NoStop}%
\bibitem [{\citenamefont {Reimann}\ \emph {et~al.}(2012)\citenamefont
  {Reimann}, \citenamefont {Meyer},\ and\ \citenamefont
  {Getfert}}]{reimann-bj-2012}%
  \BibitemOpen
  \bibfield  {author} {\bibinfo {author} {\bibfnamefont {P.}~\bibnamefont
  {Reimann}}, \bibinfo {author} {\bibfnamefont {A.}~\bibnamefont {Meyer}}, \
  and\ \bibinfo {author} {\bibfnamefont {S.}~\bibnamefont {Getfert}},\
  }\href@noop {} {\bibfield  {journal} {\bibinfo  {journal} {Biophys. J.}\
  }\textbf {\bibinfo {volume} {103}},\ \bibinfo {pages} {889} (\bibinfo {year}
  {2012})}\BibitemShut {NoStop}%
\bibitem [{\citenamefont {Lifson}\ and\ \citenamefont
  {Jackson}(1962)}]{lifson-jcp-1962}%
  \BibitemOpen
  \bibfield  {author} {\bibinfo {author} {\bibfnamefont {S.}~\bibnamefont
  {Lifson}}\ and\ \bibinfo {author} {\bibfnamefont {J.~L.}\ \bibnamefont
  {Jackson}},\ }\href@noop {} {\bibfield  {journal} {\bibinfo  {journal} {J.
  Chem. Phys.}\ }\textbf {\bibinfo {volume} {36}},\ \bibinfo {pages} {2410}
  (\bibinfo {year} {1962})}\BibitemShut {NoStop}%
\bibitem [{\citenamefont {Reimann}\ \emph {et~al.}(2001)\citenamefont
  {Reimann}, \citenamefont {Van~den Broeck}, \citenamefont {Linke},
  \citenamefont {H{\"a}nggi}, \citenamefont {Rub{\'\i}},\ and\ \citenamefont
  {P{\'e}rez-Madrid}}]{reimann-prl-2001}%
  \BibitemOpen
  \bibfield  {author} {\bibinfo {author} {\bibfnamefont {P.}~\bibnamefont
  {Reimann}}, \bibinfo {author} {\bibfnamefont {C.}~\bibnamefont {Van~den
  Broeck}}, \bibinfo {author} {\bibfnamefont {H.}~\bibnamefont {Linke}},
  \bibinfo {author} {\bibfnamefont {P.}~\bibnamefont {H{\"a}nggi}}, \bibinfo
  {author} {\bibfnamefont {J.}~\bibnamefont {Rub{\'\i}}}, \ and\ \bibinfo
  {author} {\bibfnamefont {A.}~\bibnamefont {P{\'e}rez-Madrid}},\ }\href@noop
  {} {\bibfield  {journal} {\bibinfo  {journal} {Phys. Rev. Lett.}\ }\textbf
  {\bibinfo {volume} {87}},\ \bibinfo {pages} {010602} (\bibinfo {year}
  {2001})}\BibitemShut {NoStop}%
\bibitem [{\citenamefont {Reimann}\ and\ \citenamefont
  {Eichhorn}(2008)}]{reimann-prl-2008}%
  \BibitemOpen
  \bibfield  {author} {\bibinfo {author} {\bibfnamefont {P.}~\bibnamefont
  {Reimann}}\ and\ \bibinfo {author} {\bibfnamefont {R.}~\bibnamefont
  {Eichhorn}},\ }\href@noop {} {\bibfield  {journal} {\bibinfo  {journal}
  {Phys. Rev. Lett.}\ }\textbf {\bibinfo {volume} {101}},\ \bibinfo {pages}
  {180601} (\bibinfo {year} {2008})}\BibitemShut {NoStop}%
\bibitem [{\citenamefont {Dagdug}\ and\ \citenamefont
  {Berezhkovskii}(2009)}]{dagdug-jcp-2009}%
  \BibitemOpen
  \bibfield  {author} {\bibinfo {author} {\bibfnamefont {L.}~\bibnamefont
  {Dagdug}}\ and\ \bibinfo {author} {\bibfnamefont {A.~M.}\ \bibnamefont
  {Berezhkovskii}},\ }\href@noop {} {\bibfield  {journal} {\bibinfo  {journal}
  {J. Chem. Phys.}\ }\textbf {\bibinfo {volume} {131}},\ \bibinfo {pages}
  {056101} (\bibinfo {year} {2009})}\BibitemShut {NoStop}%
\bibitem [{\citenamefont {Evstigneev}\ \emph {et~al.}(2009)\citenamefont
  {Evstigneev}, \citenamefont {von Gehlen},\ and\ \citenamefont
  {Reimann}}]{evstigneev-pre-2009}%
  \BibitemOpen
  \bibfield  {author} {\bibinfo {author} {\bibfnamefont {M.}~\bibnamefont
  {Evstigneev}}, \bibinfo {author} {\bibfnamefont {S.}~\bibnamefont {von
  Gehlen}}, \ and\ \bibinfo {author} {\bibfnamefont {P.}~\bibnamefont
  {Reimann}},\ }\href@noop {} {\bibfield  {journal} {\bibinfo  {journal} {Phys.
  Rev. E}\ }\textbf {\bibinfo {volume} {79}},\ \bibinfo {pages} {011116}
  (\bibinfo {year} {2009})}\BibitemShut {NoStop}%
\bibitem [{\citenamefont {Evstigneev}\ \emph {et~al.}(2008)\citenamefont
  {Evstigneev}, \citenamefont {Zvyagolskaya}, \citenamefont {Bleil},
  \citenamefont {Eichhorn}, \citenamefont {Bechinger},\ and\ \citenamefont
  {Reimann}}]{evstigneev-pre-2008}%
  \BibitemOpen
  \bibfield  {author} {\bibinfo {author} {\bibfnamefont {M.}~\bibnamefont
  {Evstigneev}}, \bibinfo {author} {\bibfnamefont {O.}~\bibnamefont
  {Zvyagolskaya}}, \bibinfo {author} {\bibfnamefont {S.}~\bibnamefont {Bleil}},
  \bibinfo {author} {\bibfnamefont {R.}~\bibnamefont {Eichhorn}}, \bibinfo
  {author} {\bibfnamefont {C.}~\bibnamefont {Bechinger}}, \ and\ \bibinfo
  {author} {\bibfnamefont {P.}~\bibnamefont {Reimann}},\ }\href@noop {}
  {\bibfield  {journal} {\bibinfo  {journal} {Phys. Rev. E}\ }\textbf {\bibinfo
  {volume} {77}},\ \bibinfo {pages} {041107} (\bibinfo {year}
  {2008})}\BibitemShut {NoStop}%
\bibitem [{\citenamefont {Blickle}\ \emph {et~al.}(2007)\citenamefont
  {Blickle}, \citenamefont {Speck}, \citenamefont {Seifert},\ and\
  \citenamefont {Bechinger}}]{blickle-pre-2007}%
  \BibitemOpen
  \bibfield  {author} {\bibinfo {author} {\bibfnamefont {V.}~\bibnamefont
  {Blickle}}, \bibinfo {author} {\bibfnamefont {T.}~\bibnamefont {Speck}},
  \bibinfo {author} {\bibfnamefont {U.}~\bibnamefont {Seifert}}, \ and\
  \bibinfo {author} {\bibfnamefont {C.}~\bibnamefont {Bechinger}},\ }\href@noop
  {} {\bibfield  {journal} {\bibinfo  {journal} {Phys. Rev. E}\ }\textbf
  {\bibinfo {volume} {75}},\ \bibinfo {pages} {060101} (\bibinfo {year}
  {2007})}\BibitemShut {NoStop}%
\bibitem [{\citenamefont {Heinsalu}\ \emph {et~al.}(2008)\citenamefont
  {Heinsalu}, \citenamefont {Patriarca},\ and\ \citenamefont
  {Marchesoni}}]{heinsalu-pre-2008}%
  \BibitemOpen
  \bibfield  {author} {\bibinfo {author} {\bibfnamefont {E.}~\bibnamefont
  {Heinsalu}}, \bibinfo {author} {\bibfnamefont {M.}~\bibnamefont {Patriarca}},
  \ and\ \bibinfo {author} {\bibfnamefont {F.}~\bibnamefont {Marchesoni}},\
  }\href@noop {} {\bibfield  {journal} {\bibinfo  {journal} {Phys. Rev. E}\
  }\textbf {\bibinfo {volume} {77}},\ \bibinfo {pages} {021129} (\bibinfo
  {year} {2008})}\BibitemShut {NoStop}%
\bibitem [{\citenamefont {Cao}\ \emph {et~al.}(2019)\citenamefont {Cao},
  \citenamefont {Panizon}, \citenamefont {Vanossi}, \citenamefont {Manini},\
  and\ \citenamefont {Bechinger}}]{cao-np-2019}%
  \BibitemOpen
  \bibfield  {author} {\bibinfo {author} {\bibfnamefont {X.}~\bibnamefont
  {Cao}}, \bibinfo {author} {\bibfnamefont {E.}~\bibnamefont {Panizon}},
  \bibinfo {author} {\bibfnamefont {A.}~\bibnamefont {Vanossi}}, \bibinfo
  {author} {\bibfnamefont {N.}~\bibnamefont {Manini}}, \ and\ \bibinfo {author}
  {\bibfnamefont {C.}~\bibnamefont {Bechinger}},\ }\href@noop {} {\bibfield
  {journal} {\bibinfo  {journal} {Nature Physics}\ }\textbf {\bibinfo {volume}
  {15}},\ \bibinfo {pages} {776} (\bibinfo {year} {2019})}\BibitemShut
  {NoStop}%
\bibitem [{\citenamefont {Ma}\ \emph {et~al.}(2015)\citenamefont {Ma},
  \citenamefont {Lai}, \citenamefont {Ackerson},\ and\ \citenamefont
  {Tong}}]{ma-sm-2015}%
  \BibitemOpen
  \bibfield  {author} {\bibinfo {author} {\bibfnamefont {X.-G.}\ \bibnamefont
  {Ma}}, \bibinfo {author} {\bibfnamefont {P.-Y.}\ \bibnamefont {Lai}},
  \bibinfo {author} {\bibfnamefont {B.~J.}\ \bibnamefont {Ackerson}}, \ and\
  \bibinfo {author} {\bibfnamefont {P.}~\bibnamefont {Tong}},\ }\href@noop {}
  {\bibfield  {journal} {\bibinfo  {journal} {Soft Matter}\ }\textbf {\bibinfo
  {volume} {11}},\ \bibinfo {pages} {1182} (\bibinfo {year}
  {2015})}\BibitemShut {NoStop}%
\bibitem [{\citenamefont {Volpe}\ \emph {et~al.}(2011)\citenamefont {Volpe},
  \citenamefont {Buttinoni}, \citenamefont {Vogt}, \citenamefont
  {K{\"u}mmerer},\ and\ \citenamefont {Bechinger}}]{volpe-sm-2011}%
  \BibitemOpen
  \bibfield  {author} {\bibinfo {author} {\bibfnamefont {G.}~\bibnamefont
  {Volpe}}, \bibinfo {author} {\bibfnamefont {I.}~\bibnamefont {Buttinoni}},
  \bibinfo {author} {\bibfnamefont {D.}~\bibnamefont {Vogt}}, \bibinfo {author}
  {\bibfnamefont {H.-J.}\ \bibnamefont {K{\"u}mmerer}}, \ and\ \bibinfo
  {author} {\bibfnamefont {C.}~\bibnamefont {Bechinger}},\ }\href@noop {}
  {\bibfield  {journal} {\bibinfo  {journal} {Soft Matter}\ }\textbf {\bibinfo
  {volume} {7}},\ \bibinfo {pages} {8810} (\bibinfo {year} {2011})}\BibitemShut
  {NoStop}%
\bibitem [{\citenamefont {Elgeti}\ \emph {et~al.}(2015)\citenamefont {Elgeti},
  \citenamefont {Winkler},\ and\ \citenamefont {Gompper}}]{elgeti-rpp-2015}%
  \BibitemOpen
  \bibfield  {author} {\bibinfo {author} {\bibfnamefont {J.}~\bibnamefont
  {Elgeti}}, \bibinfo {author} {\bibfnamefont {R.~G.}\ \bibnamefont {Winkler}},
  \ and\ \bibinfo {author} {\bibfnamefont {G.}~\bibnamefont {Gompper}},\
  }\href@noop {} {\bibfield  {journal} {\bibinfo  {journal} {Rep. Prog. Phys.}\
  }\textbf {\bibinfo {volume} {78}},\ \bibinfo {pages} {056601} (\bibinfo
  {year} {2015})}\BibitemShut {NoStop}%
\bibitem [{\citenamefont {Romanczuk}\ \emph {et~al.}(2012)\citenamefont
  {Romanczuk}, \citenamefont {B{\"a}r}, \citenamefont {Ebeling}, \citenamefont
  {Lindner},\ and\ \citenamefont {Schimansky-Geier}}]{romanczuk-epjst-2012}%
  \BibitemOpen
  \bibfield  {author} {\bibinfo {author} {\bibfnamefont {P.}~\bibnamefont
  {Romanczuk}}, \bibinfo {author} {\bibfnamefont {M.}~\bibnamefont {B{\"a}r}},
  \bibinfo {author} {\bibfnamefont {W.}~\bibnamefont {Ebeling}}, \bibinfo
  {author} {\bibfnamefont {B.}~\bibnamefont {Lindner}}, \ and\ \bibinfo
  {author} {\bibfnamefont {L.}~\bibnamefont {Schimansky-Geier}},\ }\href@noop
  {} {\bibfield  {journal} {\bibinfo  {journal} {The European Physical Journal
  Special Topics}\ }\textbf {\bibinfo {volume} {202}},\ \bibinfo {pages} {1}
  (\bibinfo {year} {2012})}\BibitemShut {NoStop}%
\bibitem [{\citenamefont {Lee}\ \emph {et~al.}(2021)\citenamefont {Lee},
  \citenamefont {Phillips}, \citenamefont {Gu}, \citenamefont
  {Kazemzadeh-Narbat},\ and\ \citenamefont {Ren}}]{lee-bio-2020}%
  \BibitemOpen
  \bibfield  {author} {\bibinfo {author} {\bibfnamefont {S.~W.}\ \bibnamefont
  {Lee}}, \bibinfo {author} {\bibfnamefont {K.~S.}\ \bibnamefont {Phillips}},
  \bibinfo {author} {\bibfnamefont {H.}~\bibnamefont {Gu}}, \bibinfo {author}
  {\bibfnamefont {M.}~\bibnamefont {Kazemzadeh-Narbat}}, \ and\ \bibinfo
  {author} {\bibfnamefont {D.}~\bibnamefont {Ren}},\ }\href@noop {} {\bibfield
  {journal} {\bibinfo  {journal} {Biomaterials}\ }\textbf {\bibinfo {volume}
  {268}},\ \bibinfo {pages} {120595} (\bibinfo {year} {2021})}\BibitemShut
  {NoStop}%
\bibitem [{\citenamefont {Fragkopoulos}\ \emph {et~al.}(2021)\citenamefont
  {Fragkopoulos}, \citenamefont {Vachier}, \citenamefont {Frey}, \citenamefont
  {Le~Menn}, \citenamefont {Mazza}, \citenamefont {Wilczek}, \citenamefont
  {Zwicker},\ and\ \citenamefont {B{\"a}umchen}}]{fragkopoulos-jrsi-2021}%
  \BibitemOpen
  \bibfield  {author} {\bibinfo {author} {\bibfnamefont {A.}~\bibnamefont
  {Fragkopoulos}}, \bibinfo {author} {\bibfnamefont {J.}~\bibnamefont
  {Vachier}}, \bibinfo {author} {\bibfnamefont {J.}~\bibnamefont {Frey}},
  \bibinfo {author} {\bibfnamefont {F.-M.}\ \bibnamefont {Le~Menn}}, \bibinfo
  {author} {\bibfnamefont {M.}~\bibnamefont {Mazza}}, \bibinfo {author}
  {\bibfnamefont {M.}~\bibnamefont {Wilczek}}, \bibinfo {author} {\bibfnamefont
  {D.}~\bibnamefont {Zwicker}}, \ and\ \bibinfo {author} {\bibfnamefont
  {O.}~\bibnamefont {B{\"a}umchen}},\ }\href@noop {} {\bibfield  {journal}
  {\bibinfo  {journal} {J. R. Soc. Interface}\ }\textbf {\bibinfo {volume}
  {18}},\ \bibinfo {pages} {20210553} (\bibinfo {year} {2021})}\BibitemShut
  {NoStop}%
\bibitem [{\citenamefont {Bechinger}\ \emph {et~al.}(2016)\citenamefont
  {Bechinger}, \citenamefont {Di~Leonardo}, \citenamefont {L{\"o}wen},
  \citenamefont {Reichhardt}, \citenamefont {Volpe},\ and\ \citenamefont
  {Volpe}}]{bechinger-rmp-2016}%
  \BibitemOpen
  \bibfield  {author} {\bibinfo {author} {\bibfnamefont {C.}~\bibnamefont
  {Bechinger}}, \bibinfo {author} {\bibfnamefont {R.}~\bibnamefont
  {Di~Leonardo}}, \bibinfo {author} {\bibfnamefont {H.}~\bibnamefont
  {L{\"o}wen}}, \bibinfo {author} {\bibfnamefont {C.}~\bibnamefont
  {Reichhardt}}, \bibinfo {author} {\bibfnamefont {G.}~\bibnamefont {Volpe}}, \
  and\ \bibinfo {author} {\bibfnamefont {G.}~\bibnamefont {Volpe}},\
  }\href@noop {} {\bibfield  {journal} {\bibinfo  {journal} {Rev. Mod. Phys.}\
  }\textbf {\bibinfo {volume} {88}},\ \bibinfo {pages} {045006} (\bibinfo
  {year} {2016})}\BibitemShut {NoStop}%
\bibitem [{\citenamefont {Palacci}\ \emph {et~al.}(2010)\citenamefont
  {Palacci}, \citenamefont {Cottin-Bizonne}, \citenamefont {Ybert},\ and\
  \citenamefont {Bocquet}}]{palacci-prl-2010}%
  \BibitemOpen
  \bibfield  {author} {\bibinfo {author} {\bibfnamefont {J.}~\bibnamefont
  {Palacci}}, \bibinfo {author} {\bibfnamefont {C.}~\bibnamefont
  {Cottin-Bizonne}}, \bibinfo {author} {\bibfnamefont {C.}~\bibnamefont
  {Ybert}}, \ and\ \bibinfo {author} {\bibfnamefont {L.}~\bibnamefont
  {Bocquet}},\ }\href@noop {} {\bibfield  {journal} {\bibinfo  {journal} {Phys.
  Rev. Lett.}\ }\textbf {\bibinfo {volume} {105}},\ \bibinfo {pages} {088304}
  (\bibinfo {year} {2010})}\BibitemShut {NoStop}%
\bibitem [{\citenamefont {Ghosh}\ and\ \citenamefont
  {Fischer}(2009)}]{ghosh-nl-2009}%
  \BibitemOpen
  \bibfield  {author} {\bibinfo {author} {\bibfnamefont {A.}~\bibnamefont
  {Ghosh}}\ and\ \bibinfo {author} {\bibfnamefont {P.}~\bibnamefont
  {Fischer}},\ }\href@noop {} {\bibfield  {journal} {\bibinfo  {journal} {Nano
  Letters}\ }\textbf {\bibinfo {volume} {9}},\ \bibinfo {pages} {2243}
  (\bibinfo {year} {2009})}\BibitemShut {NoStop}%
\bibitem [{\citenamefont {Kim}\ \emph {et~al.}(2013)\citenamefont {Kim},
  \citenamefont {Qiu}, \citenamefont {Kim}, \citenamefont {Ghanbari},
  \citenamefont {Moon}, \citenamefont {Zhang}, \citenamefont {Nelson},\ and\
  \citenamefont {Choi}}]{kim-am-2013}%
  \BibitemOpen
  \bibfield  {author} {\bibinfo {author} {\bibfnamefont {S.}~\bibnamefont
  {Kim}}, \bibinfo {author} {\bibfnamefont {F.}~\bibnamefont {Qiu}}, \bibinfo
  {author} {\bibfnamefont {S.}~\bibnamefont {Kim}}, \bibinfo {author}
  {\bibfnamefont {A.}~\bibnamefont {Ghanbari}}, \bibinfo {author}
  {\bibfnamefont {C.}~\bibnamefont {Moon}}, \bibinfo {author} {\bibfnamefont
  {L.}~\bibnamefont {Zhang}}, \bibinfo {author} {\bibfnamefont {B.~J.}\
  \bibnamefont {Nelson}}, \ and\ \bibinfo {author} {\bibfnamefont
  {H.}~\bibnamefont {Choi}},\ }\href@noop {} {\bibfield  {journal} {\bibinfo
  {journal} {Adv. Mater.}\ }\textbf {\bibinfo {volume} {25}},\ \bibinfo {pages}
  {5863} (\bibinfo {year} {2013})}\BibitemShut {NoStop}%
\bibitem [{\citenamefont {Dietrich}\ \emph {et~al.}(2018)\citenamefont
  {Dietrich}, \citenamefont {Volpe}, \citenamefont {Sulaiman}, \citenamefont
  {Renggli}, \citenamefont {Buttinoni},\ and\ \citenamefont
  {Isa}}]{dietrich-prl-2018}%
  \BibitemOpen
  \bibfield  {author} {\bibinfo {author} {\bibfnamefont {K.}~\bibnamefont
  {Dietrich}}, \bibinfo {author} {\bibfnamefont {G.}~\bibnamefont {Volpe}},
  \bibinfo {author} {\bibfnamefont {M.}~\bibnamefont {Sulaiman}}, \bibinfo
  {author} {\bibfnamefont {D.}~\bibnamefont {Renggli}}, \bibinfo {author}
  {\bibfnamefont {I.}~\bibnamefont {Buttinoni}}, \ and\ \bibinfo {author}
  {\bibfnamefont {L.}~\bibnamefont {Isa}},\ }\href@noop {} {\bibfield
  {journal} {\bibinfo  {journal} {Phys. Rev. Lett.}\ }\textbf {\bibinfo
  {volume} {120}},\ \bibinfo {pages} {268004} (\bibinfo {year}
  {2018})}\BibitemShut {NoStop}%
\bibitem [{\citenamefont {Madigan}\ \emph {et~al.}(2008)\citenamefont
  {Madigan}, \citenamefont {Martinko}, \citenamefont {Dunlap},\ and\
  \citenamefont {Clark}}]{madigan-book-2008}%
  \BibitemOpen
  \bibfield  {author} {\bibinfo {author} {\bibfnamefont {M.~T.}\ \bibnamefont
  {Madigan}}, \bibinfo {author} {\bibfnamefont {J.~M.}\ \bibnamefont
  {Martinko}}, \bibinfo {author} {\bibfnamefont {P.~V.}\ \bibnamefont
  {Dunlap}}, \ and\ \bibinfo {author} {\bibfnamefont {D.~P.}\ \bibnamefont
  {Clark}},\ }\href@noop {} {\emph {\bibinfo {title} {Brock Biology of
  Microorganisms}}},\ \bibinfo {edition} {12th}\ ed.\ (\bibinfo  {publisher}
  {Pearson},\ \bibinfo {address} {San Francisco},\ \bibinfo {year}
  {2008})\BibitemShut {NoStop}%
\bibitem [{\citenamefont {Adler}(1966)}]{adler-science-1966}%
  \BibitemOpen
  \bibfield  {author} {\bibinfo {author} {\bibfnamefont {J.}~\bibnamefont
  {Adler}},\ }\href@noop {} {\bibfield  {journal} {\bibinfo  {journal}
  {Science}\ }\textbf {\bibinfo {volume} {153}},\ \bibinfo {pages} {708}
  (\bibinfo {year} {1966})}\BibitemShut {NoStop}%
\bibitem [{\citenamefont {Hazelbauer}(2012)}]{hazelbauer-arm-2012}%
  \BibitemOpen
  \bibfield  {author} {\bibinfo {author} {\bibfnamefont {G.~L.}\ \bibnamefont
  {Hazelbauer}},\ }\href@noop {} {\bibfield  {journal} {\bibinfo  {journal}
  {Annual Review of Microbiology}\ }\textbf {\bibinfo {volume} {66}},\ \bibinfo
  {pages} {285} (\bibinfo {year} {2012})}\BibitemShut {NoStop}%
\bibitem [{\citenamefont {Fragkopoulos}\ \emph {et~al.}(2020)\citenamefont
  {Fragkopoulos}, \citenamefont {Vachier}, \citenamefont {Frey}, \citenamefont
  {Le~Menn}, \citenamefont {Wilczek}, \citenamefont {Mazza},\ and\
  \citenamefont {B{\"a}umchen}}]{fragkopoulos-arxiv-2020}%
  \BibitemOpen
  \bibfield  {author} {\bibinfo {author} {\bibfnamefont {A.~A.}\ \bibnamefont
  {Fragkopoulos}}, \bibinfo {author} {\bibfnamefont {J.}~\bibnamefont
  {Vachier}}, \bibinfo {author} {\bibfnamefont {J.}~\bibnamefont {Frey}},
  \bibinfo {author} {\bibfnamefont {F.~M.}\ \bibnamefont {Le~Menn}}, \bibinfo
  {author} {\bibfnamefont {M.}~\bibnamefont {Wilczek}}, \bibinfo {author}
  {\bibfnamefont {M.~G.}\ \bibnamefont {Mazza}}, \ and\ \bibinfo {author}
  {\bibfnamefont {O.}~\bibnamefont {B{\"a}umchen}},\ }\href@noop {} {\bibfield
  {journal} {\bibinfo  {journal} {arXiv preprint arXiv:2006.01675}\ } (\bibinfo
  {year} {2020})}\BibitemShut {NoStop}%
\bibitem [{\citenamefont {Galajda}\ \emph {et~al.}(2007)\citenamefont
  {Galajda}, \citenamefont {Keymer}, \citenamefont {Chaikin},\ and\
  \citenamefont {Austin}}]{galajda-jb-2007}%
  \BibitemOpen
  \bibfield  {author} {\bibinfo {author} {\bibfnamefont {P.}~\bibnamefont
  {Galajda}}, \bibinfo {author} {\bibfnamefont {J.}~\bibnamefont {Keymer}},
  \bibinfo {author} {\bibfnamefont {P.}~\bibnamefont {Chaikin}}, \ and\
  \bibinfo {author} {\bibfnamefont {R.}~\bibnamefont {Austin}},\ }\href@noop {}
  {\bibfield  {journal} {\bibinfo  {journal} {J. Bacteriol.}\ }\textbf
  {\bibinfo {volume} {189}},\ \bibinfo {pages} {8704} (\bibinfo {year}
  {2007})}\BibitemShut {NoStop}%
\bibitem [{\citenamefont {Mijalkov}\ and\ \citenamefont
  {Volpe}(2013)}]{mijalkov-sm-2013}%
  \BibitemOpen
  \bibfield  {author} {\bibinfo {author} {\bibfnamefont {M.}~\bibnamefont
  {Mijalkov}}\ and\ \bibinfo {author} {\bibfnamefont {G.}~\bibnamefont
  {Volpe}},\ }\href@noop {} {\bibfield  {journal} {\bibinfo  {journal} {Soft
  Matter}\ }\textbf {\bibinfo {volume} {9}},\ \bibinfo {pages} {6376} (\bibinfo
  {year} {2013})}\BibitemShut {NoStop}%
\bibitem [{\citenamefont {Reichhardt}\ and\ \citenamefont
  {Reichhardt}(2017)}]{reichhardt-arcmp-2017}%
  \BibitemOpen
  \bibfield  {author} {\bibinfo {author} {\bibfnamefont {C.~J.~O.}\
  \bibnamefont {Reichhardt}}\ and\ \bibinfo {author} {\bibfnamefont
  {C.}~\bibnamefont {Reichhardt}},\ }\href@noop {} {\bibfield  {journal}
  {\bibinfo  {journal} {Annu. Rev. Condens. Matter Phys.}\ }\textbf {\bibinfo
  {volume} {8}},\ \bibinfo {pages} {51} (\bibinfo {year} {2017})}\BibitemShut
  {NoStop}%
\bibitem [{\citenamefont {Di~Leonardo}\ \emph {et~al.}(2010)\citenamefont
  {Di~Leonardo}, \citenamefont {Angelani}, \citenamefont {Dell'Arciprete},
  \citenamefont {Ruocco}, \citenamefont {Iebba}, \citenamefont {Schippa},
  \citenamefont {Conte}, \citenamefont {Mecarini}, \citenamefont {De~Angelis},\
  and\ \citenamefont {Di~Fabrizio}}]{dileonardo-pnas-2010}%
  \BibitemOpen
  \bibfield  {author} {\bibinfo {author} {\bibfnamefont {R.}~\bibnamefont
  {Di~Leonardo}}, \bibinfo {author} {\bibfnamefont {L.}~\bibnamefont
  {Angelani}}, \bibinfo {author} {\bibfnamefont {D.}~\bibnamefont
  {Dell'Arciprete}}, \bibinfo {author} {\bibfnamefont {G.}~\bibnamefont
  {Ruocco}}, \bibinfo {author} {\bibfnamefont {V.}~\bibnamefont {Iebba}},
  \bibinfo {author} {\bibfnamefont {S.}~\bibnamefont {Schippa}}, \bibinfo
  {author} {\bibfnamefont {M.~P.}\ \bibnamefont {Conte}}, \bibinfo {author}
  {\bibfnamefont {F.}~\bibnamefont {Mecarini}}, \bibinfo {author}
  {\bibfnamefont {F.}~\bibnamefont {De~Angelis}}, \ and\ \bibinfo {author}
  {\bibfnamefont {E.}~\bibnamefont {Di~Fabrizio}},\ }\href@noop {} {\bibfield
  {journal} {\bibinfo  {journal} {Proc. Natl. Acad. Sci. USA}\ }\textbf
  {\bibinfo {volume} {107}},\ \bibinfo {pages} {9541} (\bibinfo {year}
  {2010})}\BibitemShut {NoStop}%
\bibitem [{\citenamefont {Bhattacharjee}\ and\ \citenamefont
  {Datta}(2019)}]{bhattacharjee-nc-2019}%
  \BibitemOpen
  \bibfield  {author} {\bibinfo {author} {\bibfnamefont {T.}~\bibnamefont
  {Bhattacharjee}}\ and\ \bibinfo {author} {\bibfnamefont {S.~S.}\ \bibnamefont
  {Datta}},\ }\href@noop {} {\bibfield  {journal} {\bibinfo  {journal} {Nat.
  Commun.}\ }\textbf {\bibinfo {volume} {10}},\ \bibinfo {pages} {2075}
  (\bibinfo {year} {2019})}\BibitemShut {NoStop}%
\bibitem [{\citenamefont {Nelson}\ \emph {et~al.}(2010)\citenamefont {Nelson},
  \citenamefont {Kaliakatsos},\ and\ \citenamefont
  {Abbott}}]{nelson-arbe-2010}%
  \BibitemOpen
  \bibfield  {author} {\bibinfo {author} {\bibfnamefont {B.~J.}\ \bibnamefont
  {Nelson}}, \bibinfo {author} {\bibfnamefont {I.~K.}\ \bibnamefont
  {Kaliakatsos}}, \ and\ \bibinfo {author} {\bibfnamefont {J.~J.}\ \bibnamefont
  {Abbott}},\ }\href@noop {} {\bibfield  {journal} {\bibinfo  {journal} {Annu.
  Rev. Biomed. Eng.}\ }\textbf {\bibinfo {volume} {12}},\ \bibinfo {pages} {55}
  (\bibinfo {year} {2010})}\BibitemShut {NoStop}%
\bibitem [{\citenamefont {Cheng}\ \emph {et~al.}(2019)\citenamefont {Cheng},
  \citenamefont {Feng},\ and\ \citenamefont {Moraru}}]{cheng-fm-2019}%
  \BibitemOpen
  \bibfield  {author} {\bibinfo {author} {\bibfnamefont {Y.}~\bibnamefont
  {Cheng}}, \bibinfo {author} {\bibfnamefont {G.}~\bibnamefont {Feng}}, \ and\
  \bibinfo {author} {\bibfnamefont {C.~I.}\ \bibnamefont {Moraru}},\
  }\href@noop {} {\bibfield  {journal} {\bibinfo  {journal} {Front.
  Microbiol.}\ }\textbf {\bibinfo {volume} {10}},\ \bibinfo {pages} {191}
  (\bibinfo {year} {2019})}\BibitemShut {NoStop}%
\bibitem [{\citenamefont {Zheng}\ \emph {et~al.}(2021)\citenamefont {Zheng},
  \citenamefont {Bawazir}, \citenamefont {Dhall}, \citenamefont {Kim},
  \citenamefont {He}, \citenamefont {Heo},\ and\ \citenamefont
  {Hwang}}]{zheng-fbb-2021}%
  \BibitemOpen
  \bibfield  {author} {\bibinfo {author} {\bibfnamefont {S.}~\bibnamefont
  {Zheng}}, \bibinfo {author} {\bibfnamefont {M.}~\bibnamefont {Bawazir}},
  \bibinfo {author} {\bibfnamefont {A.}~\bibnamefont {Dhall}}, \bibinfo
  {author} {\bibfnamefont {H.-E.}\ \bibnamefont {Kim}}, \bibinfo {author}
  {\bibfnamefont {L.}~\bibnamefont {He}}, \bibinfo {author} {\bibfnamefont
  {J.}~\bibnamefont {Heo}}, \ and\ \bibinfo {author} {\bibfnamefont
  {G.}~\bibnamefont {Hwang}},\ }\href@noop {} {\bibfield  {journal} {\bibinfo
  {journal} {Frontiers in Bioengineering and Biotechnology}\ }\textbf {\bibinfo
  {volume} {9}},\ \bibinfo {pages} {643722} (\bibinfo {year}
  {2021})}\BibitemShut {NoStop}%
\bibitem [{\citenamefont {Helbig}\ \emph {et~al.}(2016)\citenamefont {Helbig},
  \citenamefont {G{\"u}nther}, \citenamefont {Friedrichs}, \citenamefont
  {R{\"o}{\ss}ler}, \citenamefont {Lasagni},\ and\ \citenamefont
  {Werner}}]{helbig-bioscien-2016}%
  \BibitemOpen
  \bibfield  {author} {\bibinfo {author} {\bibfnamefont {R.}~\bibnamefont
  {Helbig}}, \bibinfo {author} {\bibfnamefont {D.}~\bibnamefont {G{\"u}nther}},
  \bibinfo {author} {\bibfnamefont {J.}~\bibnamefont {Friedrichs}}, \bibinfo
  {author} {\bibfnamefont {F.}~\bibnamefont {R{\"o}{\ss}ler}}, \bibinfo
  {author} {\bibfnamefont {A.}~\bibnamefont {Lasagni}}, \ and\ \bibinfo
  {author} {\bibfnamefont {C.}~\bibnamefont {Werner}},\ }\href@noop {}
  {\bibfield  {journal} {\bibinfo  {journal} {Biomater. Sci.}\ }\textbf
  {\bibinfo {volume} {4}},\ \bibinfo {pages} {1074} (\bibinfo {year}
  {2016})}\BibitemShut {NoStop}%
\bibitem [{\citenamefont {Yuan}\ \emph {et~al.}(2017)\citenamefont {Yuan},
  \citenamefont {Hays}, \citenamefont {Hardwidge},\ and\ \citenamefont
  {Kim}}]{yuan-rsc-2017}%
  \BibitemOpen
  \bibfield  {author} {\bibinfo {author} {\bibfnamefont {Y.}~\bibnamefont
  {Yuan}}, \bibinfo {author} {\bibfnamefont {M.~P.}\ \bibnamefont {Hays}},
  \bibinfo {author} {\bibfnamefont {P.~R.}\ \bibnamefont {Hardwidge}}, \ and\
  \bibinfo {author} {\bibfnamefont {J.}~\bibnamefont {Kim}},\ }\href@noop {}
  {\bibfield  {journal} {\bibinfo  {journal} {RSC advances}\ }\textbf {\bibinfo
  {volume} {7}},\ \bibinfo {pages} {14254} (\bibinfo {year}
  {2017})}\BibitemShut {NoStop}%
\bibitem [{\citenamefont {Ma}\ \emph {et~al.}(2020)\citenamefont {Ma},
  \citenamefont {Jiang}, \citenamefont {Hu}, \citenamefont {Liu}, \citenamefont
  {Wang}, \citenamefont {Zuo}, \citenamefont {Ji}, \citenamefont {Qu},\ and\
  \citenamefont {Cui}}]{ma-acs-2020}%
  \BibitemOpen
  \bibfield  {author} {\bibinfo {author} {\bibfnamefont {Y.}~\bibnamefont
  {Ma}}, \bibinfo {author} {\bibfnamefont {L.}~\bibnamefont {Jiang}}, \bibinfo
  {author} {\bibfnamefont {J.}~\bibnamefont {Hu}}, \bibinfo {author}
  {\bibfnamefont {H.}~\bibnamefont {Liu}}, \bibinfo {author} {\bibfnamefont
  {S.}~\bibnamefont {Wang}}, \bibinfo {author} {\bibfnamefont {P.}~\bibnamefont
  {Zuo}}, \bibinfo {author} {\bibfnamefont {P.}~\bibnamefont {Ji}}, \bibinfo
  {author} {\bibfnamefont {L.}~\bibnamefont {Qu}}, \ and\ \bibinfo {author}
  {\bibfnamefont {T.}~\bibnamefont {Cui}},\ }\href@noop {} {\bibfield
  {journal} {\bibinfo  {journal} {ACS applied materials \& interfaces}\
  }\textbf {\bibinfo {volume} {12}},\ \bibinfo {pages} {17155} (\bibinfo {year}
  {2020})}\BibitemShut {NoStop}%
\bibitem [{\citenamefont {Lindner}\ and\ \citenamefont
  {Nicola}(2008)}]{lindner-prl-2008}%
  \BibitemOpen
  \bibfield  {author} {\bibinfo {author} {\bibfnamefont {B.}~\bibnamefont
  {Lindner}}\ and\ \bibinfo {author} {\bibfnamefont {E.~M.}\ \bibnamefont
  {Nicola}},\ }\href@noop {} {\bibfield  {journal} {\bibinfo  {journal} {Phys.
  Rev. Lett.}\ }\textbf {\bibinfo {volume} {101}},\ \bibinfo {pages} {190603}
  (\bibinfo {year} {2008})}\BibitemShut {NoStop}%
\bibitem [{\citenamefont {Su}\ and\ \citenamefont
  {Lindner}(2023)}]{su-epje-2023}%
  \BibitemOpen
  \bibfield  {author} {\bibinfo {author} {\bibfnamefont {M.}~\bibnamefont
  {Su}}\ and\ \bibinfo {author} {\bibfnamefont {B.}~\bibnamefont {Lindner}},\
  }\href {\doibase 10.1140/epje/s10189-023-00283-w} {\bibfield  {journal}
  {\bibinfo  {journal} {Eur. Phys. J. E}\ }\textbf {\bibinfo {volume} {46}},\
  \bibinfo {pages} {22} (\bibinfo {year} {2023})}\BibitemShut {NoStop}%
\bibitem [{\citenamefont {Gao}\ \emph {et~al.}(2013)\citenamefont {Gao},
  \citenamefont {Pei}, \citenamefont {Feng}, \citenamefont {Hennessy},\ and\
  \citenamefont {Wang}}]{gao-jacs-2013}%
  \BibitemOpen
  \bibfield  {author} {\bibinfo {author} {\bibfnamefont {W.}~\bibnamefont
  {Gao}}, \bibinfo {author} {\bibfnamefont {A.}~\bibnamefont {Pei}}, \bibinfo
  {author} {\bibfnamefont {X.}~\bibnamefont {Feng}}, \bibinfo {author}
  {\bibfnamefont {C.}~\bibnamefont {Hennessy}}, \ and\ \bibinfo {author}
  {\bibfnamefont {J.}~\bibnamefont {Wang}},\ }\href@noop {} {\bibfield
  {journal} {\bibinfo  {journal} {J. Am. Chem. Soc.}\ }\textbf {\bibinfo
  {volume} {135}},\ \bibinfo {pages} {998} (\bibinfo {year}
  {2013})}\BibitemShut {NoStop}%
\bibitem [{\citenamefont {Choudhury}\ \emph {et~al.}(2015)\citenamefont
  {Choudhury}, \citenamefont {Soler}, \citenamefont {Gibbs}, \citenamefont
  {Sanchez},\ and\ \citenamefont {Fischer}}]{choudhury-cc-2015}%
  \BibitemOpen
  \bibfield  {author} {\bibinfo {author} {\bibfnamefont {U.}~\bibnamefont
  {Choudhury}}, \bibinfo {author} {\bibfnamefont {L.}~\bibnamefont {Soler}},
  \bibinfo {author} {\bibfnamefont {J.~G.}\ \bibnamefont {Gibbs}}, \bibinfo
  {author} {\bibfnamefont {S.}~\bibnamefont {Sanchez}}, \ and\ \bibinfo
  {author} {\bibfnamefont {P.}~\bibnamefont {Fischer}},\ }\href@noop {}
  {\bibfield  {journal} {\bibinfo  {journal} {Chem. Comm.}\ }\textbf {\bibinfo
  {volume} {51}},\ \bibinfo {pages} {8660} (\bibinfo {year}
  {2015})}\BibitemShut {NoStop}%
\bibitem [{\citenamefont {Choudhury}\ \emph {et~al.}(2017)\citenamefont
  {Choudhury}, \citenamefont {Straube}, \citenamefont {Fischer}, \citenamefont
  {Gibbs},\ and\ \citenamefont {H{\"o}fling}}]{choudhury-njp-2017}%
  \BibitemOpen
  \bibfield  {author} {\bibinfo {author} {\bibfnamefont {U.}~\bibnamefont
  {Choudhury}}, \bibinfo {author} {\bibfnamefont {A.}~\bibnamefont {Straube}},
  \bibinfo {author} {\bibfnamefont {P.}~\bibnamefont {Fischer}}, \bibinfo
  {author} {\bibfnamefont {J.}~\bibnamefont {Gibbs}}, \ and\ \bibinfo {author}
  {\bibfnamefont {F.}~\bibnamefont {H{\"o}fling}},\ }\href@noop {} {\bibfield
  {journal} {\bibinfo  {journal} {New J. Phys.}\ }\textbf {\bibinfo {volume}
  {19}},\ \bibinfo {pages} {125010} (\bibinfo {year} {2017})}\BibitemShut
  {NoStop}%
\bibitem [{\citenamefont {Caprini}\ \emph
  {et~al.}(2019{\natexlab{a}})\citenamefont {Caprini}, \citenamefont {Marconi},
  \citenamefont {Puglisi},\ and\ \citenamefont {Vulpiani}}]{caprini-jcp-2019}%
  \BibitemOpen
  \bibfield  {author} {\bibinfo {author} {\bibfnamefont {L.}~\bibnamefont
  {Caprini}}, \bibinfo {author} {\bibfnamefont {U.~M.~B.}\ \bibnamefont
  {Marconi}}, \bibinfo {author} {\bibfnamefont {A.}~\bibnamefont {Puglisi}}, \
  and\ \bibinfo {author} {\bibfnamefont {A.}~\bibnamefont {Vulpiani}},\
  }\href@noop {} {\bibfield  {journal} {\bibinfo  {journal} {J. Chem. Phys.}\
  }\textbf {\bibinfo {volume} {150}},\ \bibinfo {pages} {024902} (\bibinfo
  {year} {2019}{\natexlab{a}})}\BibitemShut {NoStop}%
\bibitem [{\citenamefont {Woillez}\ \emph {et~al.}(2020)\citenamefont
  {Woillez}, \citenamefont {Kafri},\ and\ \citenamefont
  {Lecomte}}]{woillez-jsm-2020}%
  \BibitemOpen
  \bibfield  {author} {\bibinfo {author} {\bibfnamefont {E.}~\bibnamefont
  {Woillez}}, \bibinfo {author} {\bibfnamefont {Y.}~\bibnamefont {Kafri}}, \
  and\ \bibinfo {author} {\bibfnamefont {V.}~\bibnamefont {Lecomte}},\
  }\href@noop {} {\bibfield  {journal} {\bibinfo  {journal} {J. Stat. Mech.}\
  ,\ \bibinfo {pages} {063204}} (\bibinfo {year} {2020})}\BibitemShut {NoStop}%
\bibitem [{\citenamefont {Militaru}\ \emph {et~al.}(2021)\citenamefont
  {Militaru}, \citenamefont {Innerbichler}, \citenamefont {Frimmer},
  \citenamefont {Tebbenjohanns}, \citenamefont {Novotny},\ and\ \citenamefont
  {Dellago}}]{militaru-nc-2021}%
  \BibitemOpen
  \bibfield  {author} {\bibinfo {author} {\bibfnamefont {A.}~\bibnamefont
  {Militaru}}, \bibinfo {author} {\bibfnamefont {M.}~\bibnamefont
  {Innerbichler}}, \bibinfo {author} {\bibfnamefont {M.}~\bibnamefont
  {Frimmer}}, \bibinfo {author} {\bibfnamefont {F.}~\bibnamefont
  {Tebbenjohanns}}, \bibinfo {author} {\bibfnamefont {L.}~\bibnamefont
  {Novotny}}, \ and\ \bibinfo {author} {\bibfnamefont {C.}~\bibnamefont
  {Dellago}},\ }\href@noop {} {\bibfield  {journal} {\bibinfo  {journal} {Nat.
  Commun.}\ }\textbf {\bibinfo {volume} {12}},\ \bibinfo {pages} {2446}
  (\bibinfo {year} {2021})}\BibitemShut {NoStop}%
\bibitem [{\citenamefont {Le~Doussal}\ \emph {et~al.}(2020)\citenamefont
  {Le~Doussal}, \citenamefont {Majumdar},\ and\ \citenamefont
  {Schehr}}]{ledoussal-epl-2020}%
  \BibitemOpen
  \bibfield  {author} {\bibinfo {author} {\bibfnamefont {P.}~\bibnamefont
  {Le~Doussal}}, \bibinfo {author} {\bibfnamefont {S.~N.}\ \bibnamefont
  {Majumdar}}, \ and\ \bibinfo {author} {\bibfnamefont {G.}~\bibnamefont
  {Schehr}},\ }\href {\doibase 10.1209/0295-5075/130/40002} {\bibfield
  {journal} {\bibinfo  {journal} {EPL}\ }\textbf {\bibinfo {volume} {130}},\
  \bibinfo {pages} {40002} (\bibinfo {year} {2020})}\BibitemShut {NoStop}%
\bibitem [{\citenamefont {Bia{\l}as}\ \emph {et~al.}(2020)\citenamefont
  {Bia{\l}as}, \citenamefont {{\L}uczka}, \citenamefont {H{\"a}nggi},\ and\
  \citenamefont {Spiechowicz}}]{bialas-pre-2020}%
  \BibitemOpen
  \bibfield  {author} {\bibinfo {author} {\bibfnamefont {K.}~\bibnamefont
  {Bia{\l}as}}, \bibinfo {author} {\bibfnamefont {J.}~\bibnamefont
  {{\L}uczka}}, \bibinfo {author} {\bibfnamefont {P.}~\bibnamefont
  {H{\"a}nggi}}, \ and\ \bibinfo {author} {\bibfnamefont {J.}~\bibnamefont
  {Spiechowicz}},\ }\href {\doibase 10.1103/PhysRevE.102.042121} {\bibfield
  {journal} {\bibinfo  {journal} {Phys. Rev. E}\ }\textbf {\bibinfo {volume}
  {102}},\ \bibinfo {pages} {042121} (\bibinfo {year} {2020})}\BibitemShut
  {NoStop}%
\bibitem [{\citenamefont {Bia{\l}as}\ \emph {et~al.}(2023)\citenamefont
  {Bia{\l}as}, \citenamefont {{\L}uczka},\ and\ \citenamefont
  {Spiechowicz}}]{bialas-pre-2023a}%
  \BibitemOpen
  \bibfield  {author} {\bibinfo {author} {\bibfnamefont {K.}~\bibnamefont
  {Bia{\l}as}}, \bibinfo {author} {\bibfnamefont {J.}~\bibnamefont
  {{\L}uczka}}, \ and\ \bibinfo {author} {\bibfnamefont {J.}~\bibnamefont
  {Spiechowicz}},\ }\href {\doibase 10.1103/PhysRevE.107.024107} {\bibfield
  {journal} {\bibinfo  {journal} {Phys. Rev. E}\ }\textbf {\bibinfo {volume}
  {107}},\ \bibinfo {pages} {024107} (\bibinfo {year} {2023})}\BibitemShut
  {NoStop}%
\bibitem [{\citenamefont {Bia{\l}as}\ and\ \citenamefont
  {Spiechowicz}(2023)}]{bialas-pre-2023b}%
  \BibitemOpen
  \bibfield  {author} {\bibinfo {author} {\bibfnamefont {K.}~\bibnamefont
  {Bia{\l}as}}\ and\ \bibinfo {author} {\bibfnamefont {J.}~\bibnamefont
  {Spiechowicz}},\ }\href {\doibase 10.1103/PhysRevE.107.064120} {\bibfield
  {journal} {\bibinfo  {journal} {Phys. Rev. E}\ }\textbf {\bibinfo {volume}
  {107}},\ \bibinfo {pages} {064120} (\bibinfo {year} {2023})}\BibitemShut
  {NoStop}%
\bibitem [{\citenamefont {Straube}\ and\ \citenamefont
  {H{\"o}fling}(2024)}]{straube-pre-2024}%
  \BibitemOpen
  \bibfield  {author} {\bibinfo {author} {\bibfnamefont {A.~V.}\ \bibnamefont
  {Straube}}\ and\ \bibinfo {author} {\bibfnamefont {F.}~\bibnamefont
  {H{\"o}fling}},\ }\href {\doibase 10.1103/PhysRevE.110.L062601} {\bibfield
  {journal} {\bibinfo  {journal} {Phys. Rev. E}\ }\textbf {\bibinfo {volume}
  {110}},\ \bibinfo {pages} {L062601} (\bibinfo {year} {2024})}\BibitemShut
  {NoStop}%
\bibitem [{\citenamefont {Pavliotis}(2005)}]{pavliotis-pla-2005}%
  \BibitemOpen
  \bibfield  {author} {\bibinfo {author} {\bibfnamefont {G.~A.}\ \bibnamefont
  {Pavliotis}},\ }\href {\doibase 10.1016/j.physleta.2005.06.115} {\bibfield
  {journal} {\bibinfo  {journal} {Phys. Lett. A}\ }\textbf {\bibinfo {volume}
  {344}},\ \bibinfo {pages} {331} (\bibinfo {year} {2005})}\BibitemShut
  {NoStop}%
\bibitem [{\citenamefont {P{\'e}rez-Guerrero}\ \emph
  {et~al.}(2021)\citenamefont {P{\'e}rez-Guerrero}, \citenamefont {Arauz-Lara},
  \citenamefont {Sarmiento-G{\'o}mez},\ and\ \citenamefont
  {Guerrero-Garc{\'\i}a}}]{perez-fp-2021}%
  \BibitemOpen
  \bibfield  {author} {\bibinfo {author} {\bibfnamefont {D.}~\bibnamefont
  {P{\'e}rez-Guerrero}}, \bibinfo {author} {\bibfnamefont {J.~L.}\ \bibnamefont
  {Arauz-Lara}}, \bibinfo {author} {\bibfnamefont {E.}~\bibnamefont
  {Sarmiento-G{\'o}mez}}, \ and\ \bibinfo {author} {\bibfnamefont {G.~I.}\
  \bibnamefont {Guerrero-Garc{\'\i}a}},\ }\href@noop {} {\bibfield  {journal}
  {\bibinfo  {journal} {Front. Phys.}\ }\textbf {\bibinfo {volume} {9}},\
  \bibinfo {pages} {635269} (\bibinfo {year} {2021})}\BibitemShut {NoStop}%
\bibitem [{\citenamefont {Bonilla}(2019)}]{bonilla-pre-2019}%
  \BibitemOpen
  \bibfield  {author} {\bibinfo {author} {\bibfnamefont {L.~L.}\ \bibnamefont
  {Bonilla}},\ }\href@noop {} {\bibfield  {journal} {\bibinfo  {journal} {Phys.
  Rev. E}\ }\textbf {\bibinfo {volume} {100}},\ \bibinfo {pages} {022601}
  (\bibinfo {year} {2019})}\BibitemShut {NoStop}%
\bibitem [{\citenamefont {Fodor}\ \emph {et~al.}(2016)\citenamefont {Fodor},
  \citenamefont {Nardini}, \citenamefont {Cates}, \citenamefont {Tailleur},
  \citenamefont {Visco},\ and\ \citenamefont {van Wijland}}]{fodor-prl-2016}%
  \BibitemOpen
  \bibfield  {author} {\bibinfo {author} {\bibfnamefont {{\'E}.}~\bibnamefont
  {Fodor}}, \bibinfo {author} {\bibfnamefont {C.}~\bibnamefont {Nardini}},
  \bibinfo {author} {\bibfnamefont {M.~E.}\ \bibnamefont {Cates}}, \bibinfo
  {author} {\bibfnamefont {J.}~\bibnamefont {Tailleur}}, \bibinfo {author}
  {\bibfnamefont {P.}~\bibnamefont {Visco}}, \ and\ \bibinfo {author}
  {\bibfnamefont {F.}~\bibnamefont {van Wijland}},\ }\href@noop {} {\bibfield
  {journal} {\bibinfo  {journal} {Phys. Rev. Lett.}\ }\textbf {\bibinfo
  {volume} {117}},\ \bibinfo {pages} {038103} (\bibinfo {year}
  {2016})}\BibitemShut {NoStop}%
\bibitem [{\citenamefont {Caprini}\ and\ \citenamefont
  {Marconi}(2018)}]{caprini-sm-2018}%
  \BibitemOpen
  \bibfield  {author} {\bibinfo {author} {\bibfnamefont {L.}~\bibnamefont
  {Caprini}}\ and\ \bibinfo {author} {\bibfnamefont {U.~M.~B.}\ \bibnamefont
  {Marconi}},\ }\href@noop {} {\bibfield  {journal} {\bibinfo  {journal} {Soft
  Matter}\ }\textbf {\bibinfo {volume} {14}},\ \bibinfo {pages} {9044}
  (\bibinfo {year} {2018})}\BibitemShut {NoStop}%
\bibitem [{\citenamefont {Martin}\ \emph {et~al.}(2021)\citenamefont {Martin},
  \citenamefont {O'Byrne}, \citenamefont {Cates}, \citenamefont {Fodor},
  \citenamefont {Nardini}, \citenamefont {Tailleur},\ and\ \citenamefont {van
  Wijland}}]{martin-pre-2021}%
  \BibitemOpen
  \bibfield  {author} {\bibinfo {author} {\bibfnamefont {D.}~\bibnamefont
  {Martin}}, \bibinfo {author} {\bibfnamefont {J.}~\bibnamefont {O'Byrne}},
  \bibinfo {author} {\bibfnamefont {M.~E.}\ \bibnamefont {Cates}}, \bibinfo
  {author} {\bibfnamefont {{\'E}.}~\bibnamefont {Fodor}}, \bibinfo {author}
  {\bibfnamefont {C.}~\bibnamefont {Nardini}}, \bibinfo {author} {\bibfnamefont
  {J.}~\bibnamefont {Tailleur}}, \ and\ \bibinfo {author} {\bibfnamefont
  {F.}~\bibnamefont {van Wijland}},\ }\href@noop {} {\bibfield  {journal}
  {\bibinfo  {journal} {Phys. Rev. E}\ }\textbf {\bibinfo {volume} {103}},\
  \bibinfo {pages} {032607} (\bibinfo {year} {2021})}\BibitemShut {NoStop}%
\bibitem [{\citenamefont {Dabelow}\ and\ \citenamefont
  {Eichhorn}(2021)}]{lennart-fp-2021}%
  \BibitemOpen
  \bibfield  {author} {\bibinfo {author} {\bibfnamefont {L.}~\bibnamefont
  {Dabelow}}\ and\ \bibinfo {author} {\bibfnamefont {R.}~\bibnamefont
  {Eichhorn}},\ }\href {\doibase 10.3389/fphy.2020.582992} {\bibfield
  {journal} {\bibinfo  {journal} {Front. Phys.}\ }\textbf {\bibinfo {volume}
  {8}},\ \bibinfo {pages} {582992} (\bibinfo {year} {2021})}\BibitemShut
  {NoStop}%
\bibitem [{\citenamefont {Caprini}\ \emph
  {et~al.}(2019{\natexlab{b}})\citenamefont {Caprini}, \citenamefont
  {Marconi},\ and\ \citenamefont {Puglisi}}]{caprini-sr-2019}%
  \BibitemOpen
  \bibfield  {author} {\bibinfo {author} {\bibfnamefont {L.}~\bibnamefont
  {Caprini}}, \bibinfo {author} {\bibfnamefont {U.~M.~B.}\ \bibnamefont
  {Marconi}}, \ and\ \bibinfo {author} {\bibfnamefont {A.}~\bibnamefont
  {Puglisi}},\ }\href@noop {} {\bibfield  {journal} {\bibinfo  {journal} {Sci.
  Rep.}\ }\textbf {\bibinfo {volume} {9}},\ \bibinfo {pages} {1386} (\bibinfo
  {year} {2019}{\natexlab{b}})}\BibitemShut {NoStop}%
\bibitem [{\citenamefont {Dabelow}\ \emph {et~al.}(2019)\citenamefont
  {Dabelow}, \citenamefont {Bo},\ and\ \citenamefont
  {Eichhorn}}]{dabelow-prx-2019}%
  \BibitemOpen
  \bibfield  {author} {\bibinfo {author} {\bibfnamefont {L.}~\bibnamefont
  {Dabelow}}, \bibinfo {author} {\bibfnamefont {S.}~\bibnamefont {Bo}}, \ and\
  \bibinfo {author} {\bibfnamefont {R.}~\bibnamefont {Eichhorn}},\ }\href@noop
  {} {\bibfield  {journal} {\bibinfo  {journal} {Phys. Rev. X}\ }\textbf
  {\bibinfo {volume} {9}},\ \bibinfo {pages} {021009} (\bibinfo {year}
  {2019})}\BibitemShut {NoStop}%
\bibitem [{\citenamefont {Vachier}\ and\ \citenamefont
  {Wettlaufer}(2022)}]{vachier-pre-2022}%
  \BibitemOpen
  \bibfield  {author} {\bibinfo {author} {\bibfnamefont {J.}~\bibnamefont
  {Vachier}}\ and\ \bibinfo {author} {\bibfnamefont {J.}~\bibnamefont
  {Wettlaufer}},\ }\href@noop {} {\bibfield  {journal} {\bibinfo  {journal}
  {Phys. Rev. E}\ }\textbf {\bibinfo {volume} {105}},\ \bibinfo {pages}
  {024601} (\bibinfo {year} {2022})}\BibitemShut {NoStop}%
\bibitem [{\citenamefont {Sevilla}\ \emph {et~al.}(2019)\citenamefont
  {Sevilla}, \citenamefont {Rodr{\'\i}guez},\ and\ \citenamefont
  {Gomez-Solano}}]{sevilla-pre-2019}%
  \BibitemOpen
  \bibfield  {author} {\bibinfo {author} {\bibfnamefont {F.~J.}\ \bibnamefont
  {Sevilla}}, \bibinfo {author} {\bibfnamefont {R.~F.}\ \bibnamefont
  {Rodr{\'\i}guez}}, \ and\ \bibinfo {author} {\bibfnamefont {J.~R.}\
  \bibnamefont {Gomez-Solano}},\ }\href@noop {} {\bibfield  {journal} {\bibinfo
   {journal} {Phys. Rev. E}\ }\textbf {\bibinfo {volume} {100}},\ \bibinfo
  {pages} {032123} (\bibinfo {year} {2019})}\BibitemShut {NoStop}%
\bibitem [{\citenamefont {Maggi}\ \emph {et~al.}(2014)\citenamefont {Maggi},
  \citenamefont {Paoluzzi}, \citenamefont {Pellicciotta}, \citenamefont
  {Lepore}, \citenamefont {Angelani},\ and\ \citenamefont
  {Di~Leonardo}}]{maggi-prl-2014}%
  \BibitemOpen
  \bibfield  {author} {\bibinfo {author} {\bibfnamefont {C.}~\bibnamefont
  {Maggi}}, \bibinfo {author} {\bibfnamefont {M.}~\bibnamefont {Paoluzzi}},
  \bibinfo {author} {\bibfnamefont {N.}~\bibnamefont {Pellicciotta}}, \bibinfo
  {author} {\bibfnamefont {A.}~\bibnamefont {Lepore}}, \bibinfo {author}
  {\bibfnamefont {L.}~\bibnamefont {Angelani}}, \ and\ \bibinfo {author}
  {\bibfnamefont {R.}~\bibnamefont {Di~Leonardo}},\ }\href@noop {} {\bibfield
  {journal} {\bibinfo  {journal} {Phys. Rev. Lett.}\ }\textbf {\bibinfo
  {volume} {113}},\ \bibinfo {pages} {238303} (\bibinfo {year}
  {2014})}\BibitemShut {NoStop}%
\bibitem [{\citenamefont {Maggi}\ \emph {et~al.}(2017)\citenamefont {Maggi},
  \citenamefont {Paoluzzi}, \citenamefont {Angelani},\ and\ \citenamefont
  {Di~Leonardo}}]{maggi-sp-2017}%
  \BibitemOpen
  \bibfield  {author} {\bibinfo {author} {\bibfnamefont {C.}~\bibnamefont
  {Maggi}}, \bibinfo {author} {\bibfnamefont {M.}~\bibnamefont {Paoluzzi}},
  \bibinfo {author} {\bibfnamefont {L.}~\bibnamefont {Angelani}}, \ and\
  \bibinfo {author} {\bibfnamefont {R.}~\bibnamefont {Di~Leonardo}},\
  }\href@noop {} {\bibfield  {journal} {\bibinfo  {journal} {Sci. Rep.}\
  }\textbf {\bibinfo {volume} {7}},\ \bibinfo {pages} {17588} (\bibinfo {year}
  {2017})}\BibitemShut {NoStop}%
\bibitem [{\citenamefont {Marconi}\ \emph {et~al.}(2016)\citenamefont
  {Marconi}, \citenamefont {Maggi},\ and\ \citenamefont
  {Melchionna}}]{marconi-sofmatter-2016}%
  \BibitemOpen
  \bibfield  {author} {\bibinfo {author} {\bibfnamefont {U.~M.~B.}\
  \bibnamefont {Marconi}}, \bibinfo {author} {\bibfnamefont {C.}~\bibnamefont
  {Maggi}}, \ and\ \bibinfo {author} {\bibfnamefont {S.}~\bibnamefont
  {Melchionna}},\ }\href@noop {} {\bibfield  {journal} {\bibinfo  {journal}
  {Soft Matter}\ }\textbf {\bibinfo {volume} {12}},\ \bibinfo {pages} {5727}
  (\bibinfo {year} {2016})}\BibitemShut {NoStop}%
\bibitem [{\citenamefont {Bensoussan}\ \emph {et~al.}(2011)\citenamefont
  {Bensoussan}, \citenamefont {Lions},\ and\ \citenamefont
  {Papanicolaou}}]{bensoussan-book-2011}%
  \BibitemOpen
  \bibfield  {author} {\bibinfo {author} {\bibfnamefont {A.}~\bibnamefont
  {Bensoussan}}, \bibinfo {author} {\bibfnamefont {J.-L.}\ \bibnamefont
  {Lions}}, \ and\ \bibinfo {author} {\bibfnamefont {G.}~\bibnamefont
  {Papanicolaou}},\ }\href@noop {} {\emph {\bibinfo {title} {Asymptotic
  analysis for periodic structures}}},\ Vol.\ \bibinfo {volume} {374}\
  (\bibinfo  {publisher} {American Mathematical Soc.},\ \bibinfo {year}
  {2011})\BibitemShut {NoStop}%
\bibitem [{\citenamefont {Pavliotis}\ and\ \citenamefont
  {Stuart}(2008)}]{pavliotis-book-2008}%
  \BibitemOpen
  \bibfield  {author} {\bibinfo {author} {\bibfnamefont {G.}~\bibnamefont
  {Pavliotis}}\ and\ \bibinfo {author} {\bibfnamefont {A.}~\bibnamefont
  {Stuart}},\ }\href@noop {} {\emph {\bibinfo {title} {Multiscale methods:
  averaging and homogenization}}}\ (\bibinfo  {publisher} {Springer Science \&
  Business Media},\ \bibinfo {year} {2008})\BibitemShut {NoStop}%
\bibitem [{\citenamefont {Aurell}\ \emph {et~al.}(2016)\citenamefont {Aurell},
  \citenamefont {Bo}, \citenamefont {Dias}, \citenamefont {Eichhorn},\ and\
  \citenamefont {Marino}}]{aurell-epl-2016}%
  \BibitemOpen
  \bibfield  {author} {\bibinfo {author} {\bibfnamefont {E.}~\bibnamefont
  {Aurell}}, \bibinfo {author} {\bibfnamefont {S.}~\bibnamefont {Bo}}, \bibinfo
  {author} {\bibfnamefont {M.}~\bibnamefont {Dias}}, \bibinfo {author}
  {\bibfnamefont {R.}~\bibnamefont {Eichhorn}}, \ and\ \bibinfo {author}
  {\bibfnamefont {R.}~\bibnamefont {Marino}},\ }\href@noop {} {\bibfield
  {journal} {\bibinfo  {journal} {EPL (Europhysics Letters)}\ }\textbf
  {\bibinfo {volume} {114}},\ \bibinfo {pages} {30005} (\bibinfo {year}
  {2016})}\BibitemShut {NoStop}%
\bibitem [{\citenamefont {Aurell}\ and\ \citenamefont
  {Bo}(2017)}]{aurell-pre-2017}%
  \BibitemOpen
  \bibfield  {author} {\bibinfo {author} {\bibfnamefont {E.}~\bibnamefont
  {Aurell}}\ and\ \bibinfo {author} {\bibfnamefont {S.}~\bibnamefont {Bo}},\
  }\href@noop {} {\bibfield  {journal} {\bibinfo  {journal} {Phys. Rev. E}\
  }\textbf {\bibinfo {volume} {96}},\ \bibinfo {pages} {032140} (\bibinfo
  {year} {2017})}\BibitemShut {NoStop}%
\bibitem [{\citenamefont {Bo}\ \emph {et~al.}(2019)\citenamefont {Bo},
  \citenamefont {Lim},\ and\ \citenamefont {Eichhorn}}]{bo-jsm-2019}%
  \BibitemOpen
  \bibfield  {author} {\bibinfo {author} {\bibfnamefont {S.}~\bibnamefont
  {Bo}}, \bibinfo {author} {\bibfnamefont {S.~H.}\ \bibnamefont {Lim}}, \ and\
  \bibinfo {author} {\bibfnamefont {R.}~\bibnamefont {Eichhorn}},\ }\href@noop
  {} {\bibfield  {journal} {\bibinfo  {journal} {J. Stat. Mech.-Theory E.}\
  }\textbf {\bibinfo {volume} {2019}},\ \bibinfo {pages} {084005} (\bibinfo
  {year} {2019})}\BibitemShut {NoStop}%
\bibitem [{\citenamefont {Chen}\ and\ \citenamefont
  {Thiffeault}(2021)}]{chen-arxiv-2020}%
  \BibitemOpen
  \bibfield  {author} {\bibinfo {author} {\bibfnamefont {H.}~\bibnamefont
  {Chen}}\ and\ \bibinfo {author} {\bibfnamefont {J.~L.}\ \bibnamefont
  {Thiffeault}},\ }\href {\doibase 10.1017/jfm.2021.144} {\bibfield  {journal}
  {\bibinfo  {journal} {J. Fluid Mech.}\ }\textbf {\bibinfo {volume} {916}},\
  \bibinfo {pages} {A15} (\bibinfo {year} {2021})}\BibitemShut {NoStop}%
\bibitem [{\citenamefont {Vandebroek}\ and\ \citenamefont
  {Vanderzande}(2017)}]{vandebroek-sm-2017}%
  \BibitemOpen
  \bibfield  {author} {\bibinfo {author} {\bibfnamefont {H.}~\bibnamefont
  {Vandebroek}}\ and\ \bibinfo {author} {\bibfnamefont {C.}~\bibnamefont
  {Vanderzande}},\ }\href@noop {} {\bibfield  {journal} {\bibinfo  {journal}
  {Soft Matter}\ }\textbf {\bibinfo {volume} {13}},\ \bibinfo {pages} {2181}
  (\bibinfo {year} {2017})}\BibitemShut {NoStop}%
\bibitem [{\citenamefont {Romanczuk}\ and\ \citenamefont
  {Schimansky-Geier}(2011)}]{romanczuk-prl-2011}%
  \BibitemOpen
  \bibfield  {author} {\bibinfo {author} {\bibfnamefont {P.}~\bibnamefont
  {Romanczuk}}\ and\ \bibinfo {author} {\bibfnamefont {L.}~\bibnamefont
  {Schimansky-Geier}},\ }\href@noop {} {\bibfield  {journal} {\bibinfo
  {journal} {Phys. Rev. Lett.}\ }\textbf {\bibinfo {volume} {106}},\ \bibinfo
  {pages} {230601} (\bibinfo {year} {2011})}\BibitemShut {NoStop}%
\bibitem [{\citenamefont {Peruani}\ and\ \citenamefont
  {Morelli}(2007)}]{peruani-prl-2007}%
  \BibitemOpen
  \bibfield  {author} {\bibinfo {author} {\bibfnamefont {F.}~\bibnamefont
  {Peruani}}\ and\ \bibinfo {author} {\bibfnamefont {L.~G.}\ \bibnamefont
  {Morelli}},\ }\href@noop {} {\bibfield  {journal} {\bibinfo  {journal} {Phys.
  Rev. Lett.}\ }\textbf {\bibinfo {volume} {99}},\ \bibinfo {pages} {010602}
  (\bibinfo {year} {2007})}\BibitemShut {NoStop}%
\bibitem [{\citenamefont {Lee}\ \emph {et~al.}(2020)\citenamefont {Lee},
  \citenamefont {Vachier}, \citenamefont {de~Anda}, \citenamefont {Zhao},
  \citenamefont {Baker}, \citenamefont {Bennett}, \citenamefont {Armbruster},
  \citenamefont {Lewis}, \citenamefont {Tarnopol}, \citenamefont {Lomba} \emph
  {et~al.}}]{lee-mbio-2020}%
  \BibitemOpen
  \bibfield  {author} {\bibinfo {author} {\bibfnamefont {C.~K.}\ \bibnamefont
  {Lee}}, \bibinfo {author} {\bibfnamefont {J.}~\bibnamefont {Vachier}},
  \bibinfo {author} {\bibfnamefont {J.}~\bibnamefont {de~Anda}}, \bibinfo
  {author} {\bibfnamefont {K.}~\bibnamefont {Zhao}}, \bibinfo {author}
  {\bibfnamefont {A.~E.}\ \bibnamefont {Baker}}, \bibinfo {author}
  {\bibfnamefont {R.~R.}\ \bibnamefont {Bennett}}, \bibinfo {author}
  {\bibfnamefont {C.~R.}\ \bibnamefont {Armbruster}}, \bibinfo {author}
  {\bibfnamefont {K.~A.}\ \bibnamefont {Lewis}}, \bibinfo {author}
  {\bibfnamefont {R.~L.}\ \bibnamefont {Tarnopol}}, \bibinfo {author}
  {\bibfnamefont {C.~J.}\ \bibnamefont {Lomba}},  \emph {et~al.},\ }\href@noop
  {} {\bibfield  {journal} {\bibinfo  {journal} {Mbio}\ }\textbf {\bibinfo
  {volume} {11}},\ \bibinfo {pages} {e02644} (\bibinfo {year}
  {2020})}\BibitemShut {NoStop}%
\bibitem [{\citenamefont {Allaire}\ and\ \citenamefont
  {Briane}(1996)}]{allaire-prsrsa-1996}%
  \BibitemOpen
  \bibfield  {author} {\bibinfo {author} {\bibfnamefont {G.}~\bibnamefont
  {Allaire}}\ and\ \bibinfo {author} {\bibfnamefont {M.}~\bibnamefont
  {Briane}},\ }\href@noop {} {\bibfield  {journal} {\bibinfo  {journal} {Proc.
  Roy. Soc. Edinburgh A}\ }\textbf {\bibinfo {volume} {126}},\ \bibinfo {pages}
  {297} (\bibinfo {year} {1996})}\BibitemShut {NoStop}%
\bibitem [{\citenamefont {Pardoux}\ and\ \citenamefont
  {Veretennikov}(2001)}]{pardoux-ap-2001}%
  \BibitemOpen
  \bibfield  {author} {\bibinfo {author} {\bibfnamefont {E.}~\bibnamefont
  {Pardoux}}\ and\ \bibinfo {author} {\bibfnamefont {A.~Y.}\ \bibnamefont
  {Veretennikov}},\ }\href {\doibase 10.1214/aop/1015345596} {\bibfield
  {journal} {\bibinfo  {journal} {Ann. Probab.}\ }\textbf {\bibinfo {volume}
  {29}},\ \bibinfo {pages} {1061} (\bibinfo {year} {2001})}\BibitemShut
  {NoStop}%
\bibitem [{\citenamefont {Bhattacharya}(1985)}]{bhattacharya-ap-1985}%
  \BibitemOpen
  \bibfield  {author} {\bibinfo {author} {\bibfnamefont {R.~N.}\ \bibnamefont
  {Bhattacharya}},\ }\href {\doibase 10.1214/aop/1176992998} {\bibfield
  {journal} {\bibinfo  {journal} {Ann. Probab.}\ }\textbf {\bibinfo {volume}
  {13}},\ \bibinfo {pages} {385} (\bibinfo {year} {1985})}\BibitemShut
  {NoStop}%
\bibitem [{\citenamefont {Komorowski}\ \emph {et~al.}(2012)\citenamefont
  {Komorowski}, \citenamefont {Landim},\ and\ \citenamefont
  {Olla}}]{komorowski-book-2012}%
  \BibitemOpen
  \bibfield  {author} {\bibinfo {author} {\bibfnamefont {T.}~\bibnamefont
  {Komorowski}}, \bibinfo {author} {\bibfnamefont {C.}~\bibnamefont {Landim}},
  \ and\ \bibinfo {author} {\bibfnamefont {S.}~\bibnamefont {Olla}},\ }\href
  {\doibase 10.1007/978-3-642-29880-6} {\emph {\bibinfo {title} {Fluctuations
  in {M}arkov Processes}}}\ (\bibinfo  {publisher} {Springer},\ \bibinfo
  {address} {Berlin},\ \bibinfo {year} {2012})\BibitemShut {NoStop}%
\bibitem [{\citenamefont {Trefethen}(2000)}]{trefethen-book-2000}%
  \BibitemOpen
  \bibfield  {author} {\bibinfo {author} {\bibfnamefont {L.~N.}\ \bibnamefont
  {Trefethen}},\ }\href@noop {} {\emph {\bibinfo {title} {Spectral Methods in
  {MATLAB}}}}\ (\bibinfo  {publisher} {SIAM},\ \bibinfo {address}
  {Philadelphia},\ \bibinfo {year} {2000})\BibitemShut {NoStop}%
\bibitem [{\citenamefont {Boyd}(2001)}]{boyd-book-2001}%
  \BibitemOpen
  \bibfield  {author} {\bibinfo {author} {\bibfnamefont {J.~P.}\ \bibnamefont
  {Boyd}},\ }\href@noop {} {\emph {\bibinfo {title} {Chebyshev and {F}ourier
  Spectral Methods}}},\ \bibinfo {edition} {2nd}\ ed.\ (\bibinfo  {publisher}
  {Dover},\ \bibinfo {address} {New York},\ \bibinfo {year} {2001})\BibitemShut
  {NoStop}%
\bibitem [{\citenamefont {Saad}\ and\ \citenamefont
  {Schultz}(1986)}]{saad-siam-1986}%
  \BibitemOpen
  \bibfield  {author} {\bibinfo {author} {\bibfnamefont {Y.}~\bibnamefont
  {Saad}}\ and\ \bibinfo {author} {\bibfnamefont {M.~H.}\ \bibnamefont
  {Schultz}},\ }\href@noop {} {\bibfield  {journal} {\bibinfo  {journal} {SIAM
  J. Sci. Stat. Comput.}\ }\textbf {\bibinfo {volume} {7}},\ \bibinfo {pages}
  {856} (\bibinfo {year} {1986})}\BibitemShut {NoStop}%
\bibitem [{\citenamefont {Kloeden}\ and\ \citenamefont
  {Platen}(1992)}]{kloeden-book-1992}%
  \BibitemOpen
  \bibfield  {author} {\bibinfo {author} {\bibfnamefont {P.~E.}\ \bibnamefont
  {Kloeden}}\ and\ \bibinfo {author} {\bibfnamefont {E.}~\bibnamefont
  {Platen}},\ }\href@noop {} {\emph {\bibinfo {title} {Numerical Solution of
  Stochastic Differential Equations}}}\ (\bibinfo  {publisher} {Springer},\
  \bibinfo {address} {Berlin},\ \bibinfo {year} {1992})\BibitemShut {NoStop}%
\bibitem [{\citenamefont {S{\'a}nchez-Palencia}(1980)}]{sanchez-book-1980}%
  \BibitemOpen
  \bibfield  {author} {\bibinfo {author} {\bibfnamefont {E.}~\bibnamefont
  {S{\'a}nchez-Palencia}},\ }\href@noop {} {\bibfield  {journal} {\bibinfo
  {journal} {Lecture notes in physics}\ }\textbf {\bibinfo {volume} {127}}
  (\bibinfo {year} {1980})}\BibitemShut {NoStop}%
\bibitem [{\citenamefont {Bender}\ and\ \citenamefont
  {Orszag}(2013)}]{bender-book-2013}%
  \BibitemOpen
  \bibfield  {author} {\bibinfo {author} {\bibfnamefont {C.~M.}\ \bibnamefont
  {Bender}}\ and\ \bibinfo {author} {\bibfnamefont {S.~A.}\ \bibnamefont
  {Orszag}},\ }\href@noop {} {\emph {\bibinfo {title} {Advanced mathematical
  methods for scientists and engineers I: {A}symptotic methods and perturbation
  theory}}}\ (\bibinfo  {publisher} {Springer Science \& Business Media},\
  \bibinfo {year} {2013})\BibitemShut {NoStop}%
\bibitem [{\citenamefont {Auriault}\ \emph {et~al.}(2009)\citenamefont
  {Auriault}, \citenamefont {Boutin},\ and\ \citenamefont
  {Geindreau}}]{auriault-book-2010}%
  \BibitemOpen
  \bibfield  {author} {\bibinfo {author} {\bibfnamefont {J.-L.}\ \bibnamefont
  {Auriault}}, \bibinfo {author} {\bibfnamefont {C.}~\bibnamefont {Boutin}}, \
  and\ \bibinfo {author} {\bibfnamefont {C.}~\bibnamefont {Geindreau}},\
  }\href@noop {} {\emph {\bibinfo {title} {Homogenization of coupled phenomena
  in heterogenous media}}}\ (\bibinfo  {publisher} {John Wiley \& Sons},\
  \bibinfo {year} {2009})\BibitemShut {NoStop}%
\bibitem [{Chi(2009)}]{Chipot2009}%
  \BibitemOpen
  \enquote {\bibinfo {title} {Weak {F}ormulation of {E}lliptic {P}roblems},}\
  in\ \href {\doibase 10.1007/978-3-7643-9982-5_3} {\emph {\bibinfo {booktitle}
  {{E}lliptic {E}quations: {A}n {I}ntroductory {C}ourse}}}\ (\bibinfo
  {publisher} {Birkh{\"a}user Basel},\ \bibinfo {address} {Basel},\ \bibinfo
  {year} {2009})\ pp.\ \bibinfo {pages} {35--42}\BibitemShut {NoStop}%
\bibitem [{\citenamefont {Hsiao}\ and\ \citenamefont
  {Wendland}(2008)}]{hsiao-book-2008}%
  \BibitemOpen
  \bibfield  {author} {\bibinfo {author} {\bibfnamefont {G.~C.}\ \bibnamefont
  {Hsiao}}\ and\ \bibinfo {author} {\bibfnamefont {W.~L.}\ \bibnamefont
  {Wendland}},\ }\href@noop {} {\emph {\bibinfo {title} {Boundary integral
  equations}}}\ (\bibinfo  {publisher} {Springer},\ \bibinfo {year}
  {2008})\BibitemShut {NoStop}%
\bibitem [{\citenamefont {Jikov}\ \emph {et~al.}(2012)\citenamefont {Jikov},
  \citenamefont {Kozlov},\ and\ \citenamefont {Oleinik}}]{jikov-book-2012}%
  \BibitemOpen
  \bibfield  {author} {\bibinfo {author} {\bibfnamefont {V.~V.}\ \bibnamefont
  {Jikov}}, \bibinfo {author} {\bibfnamefont {S.~M.}\ \bibnamefont {Kozlov}}, \
  and\ \bibinfo {author} {\bibfnamefont {O.~A.}\ \bibnamefont {Oleinik}},\
  }\href@noop {} {\emph {\bibinfo {title} {Homogenization of differential
  operators and integral functionals}}}\ (\bibinfo  {publisher} {Springer
  Science \& Business Media},\ \bibinfo {year} {2012})\BibitemShut {NoStop}%
\bibitem [{\citenamefont {Bakhvalov}\ and\ \citenamefont
  {Panasenko}(2012)}]{bakhvalov-book-2012}%
  \BibitemOpen
  \bibfield  {author} {\bibinfo {author} {\bibfnamefont {N.~S.}\ \bibnamefont
  {Bakhvalov}}\ and\ \bibinfo {author} {\bibfnamefont {G.}~\bibnamefont
  {Panasenko}},\ }\href@noop {} {\emph {\bibinfo {title} {Homogenisation:
  averaging processes in periodic media: mathematical problems in the mechanics
  of composite materials}}},\ Vol.~\bibinfo {volume} {36}\ (\bibinfo
  {publisher} {Springer Science \& Business Media},\ \bibinfo {year}
  {2012})\BibitemShut {NoStop}%
\bibitem [{\citenamefont {Kre{\ss}}(1977)}]{kress-jde-1977}%
  \BibitemOpen
  \bibfield  {author} {\bibinfo {author} {\bibfnamefont {R.}~\bibnamefont
  {Kre{\ss}}},\ }\href@noop {} {\bibfield  {journal} {\bibinfo  {journal}
  {Journal of Differential Equations}\ }\textbf {\bibinfo {volume} {25}},\
  \bibinfo {pages} {216} (\bibinfo {year} {1977})}\BibitemShut {NoStop}%
\bibitem [{\citenamefont {Reed}(2012)}]{reed-book-2012}%
  \BibitemOpen
  \bibfield  {author} {\bibinfo {author} {\bibfnamefont {M.}~\bibnamefont
  {Reed}},\ }\href@noop {} {\emph {\bibinfo {title} {Methods of modern
  mathematical physics: {F}unctional analysis}}}\ (\bibinfo  {publisher}
  {Elsevier},\ \bibinfo {year} {2012})\BibitemShut {NoStop}%
\end{thebibliography}%

\clearpage
\setcounter{equation}{0}\setcounter{figure}{0}\setcounter{section}{0}
\renewcommand{\theequation}{S\arabic{equation}}
\renewcommand{\thesection}{S\arabic{section}}
\renewcommand{\thesubsection}{\thesection.\Alph{subsection}}
\renewcommand{\thefigure}{S\arabic{figure}}
\section*{Supplemental Material}
This Supplemental Material gives the derivation of the drift velocity and of the effective diffusion coefficient for the three scenarios in the one-dimensional case. It starts from the Fokker-Planck equation, Eq.~\eqref{eq:fpe_origine} of the main text, for the probability density function (PDF) $P=P(x,\eta,t)$, with the initial and boundary conditions of Sec.~\ref{sec:model} of the main text. In the fast variables, $P$ is periodic in $\hat{x}$, with period $L$, and decays as $|\eta|\to\infty$. For each scenario, we first introduce the scaled variables, then expand $P$ in powers of $\epsilon$ and use the solvability condition at each order. In two and three dimensions, the steps are the same and lead to Eqs.~\eqref{eq:cell_w}-\eqref{eq:Dij} of the main text, which we do not derive again here. Only three things change: the scalar corrector $\chi$ becomes a vector $\boldsymbol{\chi}$, with one component per direction; products such as $\langle\chi v\rangle$ become tensor products, of which only the symmetric part enters; and the Ornstein-Uhlenbeck operator acts on each component of $\boldsymbol{\eta}$, so that its eigenfunctions are products of one-dimensional Hermite polynomials. Equations and sections numbered with the prefix S refer to this Supplemental Material. The others refer to the main text.

\section{\label{app:scaling1}Scenario 1: $\tau_a$ smallest scale}
In scenario 1, we homogenize in two successive steps. The first step averages over the smallest scale, $\tau_a$, and gives an effective Fokker-Planck equation. The second step averages this equation over the next scale, $\tau_{\lambda}$, and gives the drift velocity and the effective diffusion coefficient of this scenario.

\subsection{First step: average over the active noise}
In dimensionless form, the Fokker-Planck equation reads
\begin{align}
\frac{\partial}{\partial t}P &= -\frac{1}{\epsilon}\frac{\partial}{\partial x}\left[vP \right]-\frac{1}{\epsilon}v_a\eta\frac{\partial}{\partial x}P+D\frac{\partial^2}{\partial x^2}P \nonumber\\
&+\frac{1}{\epsilon^2}\frac{\partial}{\partial\eta}\left[\eta P \right]+\frac{1}{2\epsilon^2}\frac{\partial^2}{\partial \eta^2}P\,.
\label{eq:case1_level1_fpe}
\end{align}
We introduce the scaled variables
\begin{equation}
\hat{x}=\frac{1}{\epsilon}x\text{, } X = x \text{, }\theta =\frac{1}{\epsilon^2}t\text{, } s = \frac{1}{\epsilon}t \text{, }T = t\,,
\label{eq:case1_livel1_scaling}
\end{equation}
Here $\hat{x}$ is the fast position, in the cell of the potential, $X$ is the slow position, and $\theta$, $s$ and $T$ are the fast, intermediate and slow times.
We use a power series ansatz
\begin{equation}
P = P^0 + \epsilon P^1 + \epsilon^2 P^2\,,
\label{eq:power_series_ansatz}
\end{equation}
to derive a system of equations at each order in $\epsilon$ \cite{bensoussan-book-2011,sanchez-book-1980,bender-book-2013},
\begin{widetext}
\begin{align}
\mathcal{O}(\frac{1}{\epsilon^2})\text{ : } \mathcal{L}P^0 &= 0\,,\label{eq:case1_level1_hiere_1}\\
\mathcal{O}(\frac{1}{\epsilon})\text{ : } \mathcal{L}P^1 &= -\frac{\partial}{\partial s}P^0-\frac{\partial}{\partial X}\left[ vP^0\right]-v_a\eta\frac{\partial}{\partial X}P^0+2D\frac{\partial}{\partial \hat{x}}\frac{\partial}{\partial X}P^0\,,\label{eq:case1_level1_hiere_2}\\
\mathcal{O}(1)\text{ : } \mathcal{L}P^2 &= -\frac{\partial}{\partial s}P^1-\frac{\partial}{\partial T}P^0-\frac{\partial}{\partial X}\left[ vP^1\right]-v_a\eta\frac{\partial}{\partial X}P^1+2D\frac{\partial}{\partial \hat{x}}\frac{\partial}{\partial X}P^1+D\frac{\partial^2}{\partial X^2} P^0\,,\label{eq:case1_level1_hiere_3}
\end{align}
\end{widetext}
where $\mathcal{L}=\mathcal{M}-\mathcal{Q}$, with $\mathcal{M}=\frac{\partial}{\partial \hat{x}}v+v_a\eta\frac{\partial}{\partial \hat{x}}-D\frac{\partial^2}{\partial \hat{x}^2}$ and $\mathcal{Q}=\frac{\partial}{\partial\eta}\eta+\frac{1}{2}\frac{\partial^2}{\partial \eta^2}$. We drop the derivative with respect to the fast time $\theta$, which describes only the initial relaxation in the cell. To solve Eqs. \eqref{eq:case1_level1_hiere_1}-\eqref{eq:case1_level1_hiere_3}, we follow Refs.~\cite{pavliotis-book-2008,aurell-epl-2016}. We solve the leading-order Eq. \eqref{eq:case1_level1_hiere_1} with the product ansatz
\begin{equation}
P^0(\hat{x},X,\eta,s,T)=w(\hat{x},\eta)\rho^0(X,s,T)\,.
\label{eq:case1_level1_1ansatz}
\end{equation}
Here $\rho^0$ is the density on the macroscopic scale. 
Integrating by parts over the fast variables $\hat{x}$ and $\eta$, with the periodic boundary conditions, gives the weak formulation of the leading-order equation \cite{auriault-book-2010,Chipot2009}. Since $\eta$ is unbounded, we use the space $L^2$ weighted by $e^{\eta^2}$, the inverse of the stationary Gaussian density of $\eta$, in which the Ornstein-Uhlenbeck operator is self-adjoint and has a spectral gap. The Lax-Milgram theorem in this weighted space then ensures that $P^0$ exists and is unique \cite{auriault-book-2010,hsiao-book-2008,pardoux-ap-2001}; this result is also known as the solvability condition \cite{jikov-book-2012,pavliotis-book-2008,bakhvalov-book-2012} or the Fredholm alternative \cite{kress-jde-1977,reed-book-2012}. In this first step, the external force $v$ acts only on the macroscopic scale and therefore depends on $X$ only, so that $w$ is constant over the period, $w(\hat{x},\eta)=w(\eta)$, and the leading-order Eq. \eqref{eq:case1_level1_hiere_1} becomes
\begin{equation}
w(\eta)=\frac{1}{\sqrt{\pi}}e^{-\eta^2}\,.
\end{equation}
The solvability condition for the $\mathcal{O}(\frac{1}{\epsilon})$ equation is 
\begin{align}
\int\limits_0^L \frac{d\hat{x}}{L}\int\limits_{-\infty}^{+\infty} d\eta &\left(-w\frac{\partial}{\partial s}\rho^0 - w\frac{\partial}{\partial X}\left[ v\rho^0\right] - w v_a\eta\frac{\partial}{\partial X}\rho^0\right) \nonumber\\
&= 0\,,
\label{eq:case1_level1_solvability_second}
\end{align}  
which depends on the leading-order result, $P^0$, from which we find
\begin{equation}
\frac{\partial}{\partial s}\rho^0 = - \frac{\partial}{\partial X}\left[v\rho^0 \right]\,,
\label{eq:case1_level1_solvability_second_step1}
\end{equation}
and the $\mathcal{O}(\frac{1}{\epsilon})$ equation becomes
\begin{equation}
\mathcal{L}P^1 = -w\eta v_a\frac{\partial}{\partial X}\rho^0\,.
\label{eq:case1_level1_solvability_second_step2}
\end{equation}
We assume that
\begin{equation}
P^1=w\kappa v_a\frac{\partial}{\partial X}\rho^0\,,
\label{eq:case1_level1_2ansatz}
\end{equation}
We then find
\begin{equation}
\kappa = -\eta\,.
\label{eq:case1_level1_solution_1auxiliary}
\end{equation}
We substitute $P^1$ into the $\mathcal{O}(1)$ equation and use the solvability condition. We obtain
\begin{equation}
\frac{\partial}{\partial T}\rho^0 = \left(D_a+D \right)\frac{\partial^2}{\partial X^2}\rho^0\,,
\label{eq:case1_level1_fpe_dimless}
\end{equation}
which, in the original (unscaled) dimensionless variables, reads
\begin{equation}
\frac{\partial}{\partial t}\rho = -\frac{\partial}{\partial x}\left[v\rho \right]+\left(D_a+D \right)\frac{\partial^2}{\partial x^2}\rho\,.
\label{eq:case1_level1_fpe_b}
\end{equation}
In Eq.~\eqref{eq:case1_level1_fpe}, time is measured in units of the smallest scale, $\tau_a$, in which $D_a=v_a^2/2$; restoring the time unit gives $D_a=v_a^2\tau_a/2$, Eq.~\eqref{eq:Da} of the main text.

This completes the first step, over the smallest scale $\tau_a$, which gives the Fokker-Planck equation, Eq. \eqref{eq:case1_level1_fpe_b}. We now average this equation over the next scale, $\tau_{\lambda}$, to obtain the drift velocity and the effective diffusion coefficient.

\subsection{Second step: average over the potential period}
In dimensionless form, the Fokker-Planck equation, Eq. \eqref{eq:case1_level1_fpe_b}, reads
\begin{align}
\frac{\partial}{\partial t}P &= -\frac{1}{\epsilon}\frac{\partial}{\partial x}\left[v P \right]+(D_a+D)\frac{\partial^2}{\partial x^2}P\,.
\label{eq:case1_level2_fpe}
\end{align}
We introduce the scaled variables
\begin{equation}
\hat{x}=\frac{1}{\epsilon}x\text{, } X = x \text{, }\theta =\frac{1}{\epsilon^2}t\text{, } s = \frac{1}{\epsilon}t \text{, }T = t\,,
\label{eq:case1_level2_scaling}
\end{equation}
We use the power series ansatz Eq. \eqref{eq:power_series_ansatz} to derive a system of equations at each order in $\epsilon$ \cite{bensoussan-book-2011,sanchez-book-1980,bender-book-2013},
\begin{widetext}
\begin{align}
\mathcal{O}(\frac{1}{\epsilon^2})\text{ : } \mathcal{L}P^0 &= 0\,,\label{eq:case1_level2_hiere_1}\\
\mathcal{O}(\frac{1}{\epsilon})\text{ : } \mathcal{L}P^1 &= -\frac{\partial}{\partial s}P^0 -\frac{\partial}{\partial X}\left[v P^0\right] + 2(D_a+D)\frac{\partial}{\partial\hat{x}}\frac{\partial}{\partial X}P^0\,,\label{eq:case1_level2_hiere_2}\\
\mathcal{O}(1)\text{ : } \mathcal{L}P^2 &= -\frac{\partial}{\partial s}P^1-\frac{\partial}{\partial T}P^0 - \frac{\partial}{\partial X}\left[ vP^1\right] + 2(D_a+D)\frac{\partial}{\partial\hat{x}}\frac{\partial}{\partial X}P^1+(D_a+D)\frac{\partial^2}{\partial X^2}P^0\,,\label{eq:case1_level2_hiere_3}
\end{align}
\end{widetext}
where $\mathcal{L}=\frac{\partial}{\partial\hat{x}}v-(D_a+D)\frac{\partial^2}{\partial \hat{x}^2}$. As before, we drop the derivative with respect to the fast time $\theta$. To solve Eqs. \eqref{eq:case1_level2_hiere_1}-\eqref{eq:case1_level2_hiere_3}, we follow Refs.~\cite{pavliotis-book-2008,aurell-epl-2016}. We solve the leading-order Eq. \eqref{eq:case1_level2_hiere_1} with the product ansatz
\begin{equation}
P^0(\hat{x},X,s,T)=w(\hat{x})\rho^0(X,s,T)\,,
\label{eq:case1_level2_1ansatz}
\end{equation} 
Integrating by parts over the fast variable $\hat{x}$, with the periodic boundary conditions, we find
\begin{equation}
w(\hat{x})=\frac{\exp[-\Xi_1]}{Z_1}\int\limits_{\hat{x}}^{\hat{x}+L}d\hat{x}'\exp\left[\Xi_1\right]\,,
\end{equation}
where $\Xi_1 = \frac{V-F\hat{x}}{D_a+D}$, and $Z_1$ is the normalization, given below Eq.~\eqref{eq:case1_av2}. The solvability condition for the $\mathcal{O}(\frac{1}{\epsilon})$ equation is 
{\small
\begin{align}
\int\limits_{0}^{L}\frac{d\hat{x}}{L} &\left(-w\frac{\partial}{\partial s}\rho^0 - w\frac{\partial}{\partial X}\left[v \rho^0\right] + 2(D_a+D)\frac{\partial}{\partial\hat{x}}w\frac{\partial}{\partial X}\rho^0\right) \nonumber\\
&= 0\,,
\label{eq:case1_level2_solvability_second}
\end{align}  }
which depends on the leading-order result, $P^0$, from which we find
\begin{equation}
\frac{\partial}{\partial s}\rho^0 = - \langle v\rangle\frac{\partial}{\partial X}\rho^0\,,
\label{eq:case1_level2_solvability_second_step1}
\end{equation}
and the $\mathcal{O}(\frac{1}{\epsilon})$ equation becomes
\begin{equation}
\mathcal{L}P^1 = w\left(\langle v\rangle  - v\right)\frac{\partial}{\partial X}\rho^0 + 2(D_a+D)\frac{\partial}{\partial\hat{x}}w\frac{\partial}{\partial X}\rho^0\,.
\label{eq:case1_level2_solvability_second_step2}
\end{equation}
We assume that
\begin{equation}
P^1=w\chi\frac{\partial}{\partial X}\rho^0 \text{ and } \chi=\hat{\chi}-\hat{x}\,,
\label{eq:case1_level2_2ansatz}
\end{equation}
where $\chi=\hat{\chi}-\hat{x}$ is periodic in $\hat{x}$. We then find
\begin{align}
&w\hat{\chi}=-wL+\frac{\exp[-\Xi_1]}{Z_1}\nonumber\\
&\times\int\limits_{\hat{x}}^{\hat{x}+L}d\hat{x}'\exp[\Xi_1]\int\limits_0^{\hat{x}'}d\hat{x}''w\,.
\label{eq:case1_level2_secondansatz}
\end{align}
We substitute $P^1$ into the $\mathcal{O}(1)$ equation and use the solvability condition. We obtain
\begin{equation}
\frac{\partial}{\partial t}\rho = -\frac{\langle v \rangle}{\epsilon}\frac{\partial}{\partial x}\rho + D_{\text{eff}}\frac{\partial^2}{\partial x^2}\rho\,,
\label{eq:case1_level2_fpe_dimless}
\end{equation}
which, in the original (unscaled) dimensionless variables, reads
\begin{equation}
\frac{\partial}{\partial t}\rho = -\langle v \rangle\frac{\partial}{\partial x}\rho + D_{\text{eff}}\frac{\partial^2}{\partial x^2}\rho\,.
\label{eq:case1_level2_fpe_dim}
\end{equation}
The drift velocity is
\begin{equation}
\langle v \rangle = \frac{\left( D_a + D\right)\left(1-\exp\left[-\frac{FL}{D_a + D}\right]\right)}{Z_1}\,,
\label{eq:case1_av1}
\end{equation}
and the effective diffusion coefficient is
\begin{equation}
D_{\text{eff}} = \frac{D_a + D}{L Z_1^3}\int\limits_0^L d x G_1\exp[-\Xi_1]K_1^2\,,
\label{eq:case1_av2}
\end{equation}
with $Z_1 = \int\limits_0^L \frac{d x}{L} \exp[-\Xi_1]K_1$, $K_1 = \int\limits_{x}^{x+L}dx' \exp[\Xi_1]$, 
$G_1=\int\limits_{x-L}^{x} dx'\exp[-\Xi_1]$ and $\Xi_1 = \frac{V-Fx}{D_a + D}$.

\section{\label{app:scaling2}Scenario 2: $\tau_a\sim\tau_{\lambda}$ smallest scales}
In scenario 2, the scales $\tau_a$ and $\tau_{\lambda}$ are of the same order, and we therefore homogenize over both in a single step to obtain the drift velocity and the effective diffusion coefficient.

\subsection{Single step: average over the active noise and the potential period}
In dimensionless form, the Fokker-Planck equation reads
\begin{align}
\frac{\partial}{\partial t}P &= -\frac{1}{\epsilon}\frac{\partial}{\partial x}\left[vP \right]-\frac{1}{\epsilon}v_a\eta\frac{\partial}{\partial x}P+D\frac{\partial^2}{\partial x^2}P \nonumber\\
&+\frac{1}{\epsilon^2}\frac{\partial}{\partial\eta}\left[\eta P \right]+\frac{1}{2\epsilon^2}\frac{\partial^2}{\partial \eta^2}P\,.
\label{eq:case2_level1_fpe}
\end{align}
We introduce the scaled variables
\begin{equation}
\hat{x}=\frac{1}{\epsilon}x\text{, } X = x \text{, }\theta =\frac{1}{\epsilon^2}t\text{, } s = \frac{1}{\epsilon}t \text{, }T = t\,,
\label{eq:case2_livel1_scaling}
\end{equation}
We use the power series ansatz Eq. \eqref{eq:power_series_ansatz} to derive a system of equations at each order in $\epsilon$ \cite{bensoussan-book-2011,sanchez-book-1980,bender-book-2013},
\begin{widetext}
\begin{align}
\mathcal{O}(\frac{1}{\epsilon^2})\text{ : } \mathcal{L}P^0 &= 0\,,\label{eq:case2_level1_hiere_1}\\
\mathcal{O}(\frac{1}{\epsilon})\text{ : } \mathcal{L}P^1 &= -\frac{\partial}{\partial s}P^0 - \frac{\partial}{\partial X}\left[ vP^0\right] - v_a\eta\frac{\partial}{\partial X}P^0 + 2D\frac{\partial}{\partial \hat{x}}\frac{\partial}{\partial X}P^0\,,\label{eq:case2_level1_hiere_2}\\
\mathcal{O}(1)\text{ : } \mathcal{L}P^2 &= -\frac{\partial}{\partial s}P^1-\frac{\partial}{\partial T}P^0 - \frac{\partial}{\partial X}\left[ vP^1\right] - v_a\eta\frac{\partial}{\partial X}P^1 + 2D\frac{\partial}{\partial \hat{x}}\frac{\partial}{\partial X}P^1 + D\frac{\partial^2}{\partial X^2} P^0\,,\label{eq:case2_level1_hiere_3}
\end{align}
\end{widetext}
where $\mathcal{L}=\mathcal{M}-\mathcal{Q}$, with $\mathcal{M}=\frac{\partial}{\partial \hat{x}}v+v_a\eta\frac{\partial}{\partial \hat{x}}-D\frac{\partial^2}{\partial \hat{x}^2}$ and $\mathcal{Q}=\frac{\partial}{\partial\eta}\eta+\frac{1}{2}\frac{\partial^2}{\partial \eta^2}$. We drop the derivative with respect to the fast time $\theta$, which describes only the initial relaxation in the cell. To solve Eqs. \eqref{eq:case2_level1_hiere_1}-\eqref{eq:case2_level1_hiere_3}, we follow Refs.~\cite{pavliotis-book-2008,aurell-epl-2016}. We solve the leading-order Eq. \eqref{eq:case2_level1_hiere_1} with the product ansatz
\begin{equation}
P^0(\hat{x},X,\eta,s,T)=w(\hat{x},\eta)\rho^0(X,s,T)\,.
\label{eq:case2_level1_1ansatz}
\end{equation} 
The solvability condition for the $\mathcal{O}(\frac{1}{\epsilon})$ equation is 
{\footnotesize
\begin{align}
\int\limits_0^L \frac{d\hat{x}}{L}\int\limits_{-\infty}^{+\infty}d\eta &\left( -w\frac{\partial}{\partial s}\rho^0 - w\frac{\partial}{\partial X}\left[ v\rho^0\right]\right.\nonumber\\ &\left. - w v_a\eta\frac{\partial}{\partial X}\rho^0 + 2D\frac{\partial}{\partial \hat{x}}w\frac{\partial}{\partial X}\rho^0\right) \nonumber\\
&= 0\,,
\label{eq:case2_level1_solvability_second}
\end{align}}
which depends on the leading-order result, $P^0$, from which we find
\begin{equation}
\frac{\partial}{\partial s}\rho^0 = - \left(\langle v\rangle +v_a\langle \eta \rangle \right)\frac{\partial}{\partial X}\rho^0 \,,
\label{eq:case2_level1_solvability_second_step1}
\end{equation}
and the $\mathcal{O}(\frac{1}{\epsilon})$ equation becomes
\begin{align}
\mathcal{L}P^1 &= w \left(\langle v\rangle + v_a\langle \eta \rangle \right) \frac{\partial}{\partial X}\rho^0 - w v\frac{\partial}{\partial X}\rho^0\nonumber\\
& + 2D\frac{\partial}{\partial\hat{x}}w\frac{\partial}{\partial X}\rho^0  - w v_a\eta\frac{\partial}{\partial X}\rho^0\,.
\label{eq:case2_level1_solvability_second_step2}
\end{align}
We assume that
\begin{equation}
P^1=w\chi \frac{\partial}{\partial X}\rho^0\,,
\label{eq:case2_level1_2ansatz}
\end{equation}
We substitute $P^1$ into the $\mathcal{O}(1)$ equation and use the solvability condition. We obtain
\begin{align}
\frac{\partial}{\partial t}\rho &= -\frac{1}{\epsilon}\left( \langle v \rangle + v_a\langle \eta\rangle\right)\frac{\partial}{\partial X}\rho^0+\left(\langle\chi \rangle\langle v \rangle-\langle\chi v \rangle \right)\frac{\partial^2}{\partial X^2}\rho^0\nonumber\\
&+v_a\left(\langle \chi \rangle\langle \eta \rangle-\langle\chi\eta\rangle \right)\frac{\partial^2}{\partial X^2}\rho^0 + D\frac{\partial^2}{\partial X^2}\rho^0\,.
\label{eq:case2_general}
\end{align}
As in scenario 1, time is measured in units of $\tau_a$; restoring it multiplies $\mathcal{Q}$ by $1/\tau_a$, as in Eq.~\eqref{eq:fpe} of the main text.
Equation \eqref{eq:case2_general} is the general result for this scenario, valid for any $v_a$. The active force enters explicitly, through the drift $v_a\langle\eta\rangle$ and the term $v_a\left(\langle\chi\rangle\langle\eta\rangle-\langle\chi\eta\rangle\right)$, and implicitly, through the stationary density $w$ and the corrector $\chi$ of the full operator $\mathcal{L}$. Both are defined on the periodic cell in $\hat{x}$ times the real line in $\eta$, and the density solves $\mathcal{L}w=0$ with $\langle 1\rangle = 1$. From Eqs. \eqref{eq:case2_level1_solvability_second_step2}-\eqref{eq:case2_level1_2ansatz}, the corrector solves
\begin{equation}
\mathcal{L}\left[w\chi\right] = w\left(\langle v\rangle+v_a\langle\eta\rangle - v - v_a\eta\right) + 2D\frac{\partial}{\partial\hat{x}}w\,.
\label{eq:case2_cell}
\end{equation}
The active diffusion coefficient $D_a=v_a^2\tau_a/2$ is therefore already contained in Eq. \eqref{eq:case2_general}, through $w$, $\chi$ and the term $v_a\left(\langle\chi\rangle\langle\eta\rangle-\langle\chi\eta\rangle\right)$, and must not be added separately. The functions $w$ and $\chi$ have no closed form. Since Eq.~\eqref{eq:case2_cell} and $\mathcal{L}w=0$ are linear, however, we solve them numerically to any accuracy, expanding the dependence on $\hat{x}$ in Fourier modes and the dependence on $\eta$ in Hermite polynomials, which turns them into sparse linear systems (Sec.~\ref{sec:numerics} of the main text). A second solver, on a grid of positions, gives the same results to eleven digits, and both agree with the simulations (Sec.~\ref{sec:results} of the main text).

One might neglect the coupling to $\eta$ in $w$ and $\chi$, i.e. keep only their terms of order $v_a^0$. Then $w=w_0^0(\hat{x})\,e^{-\eta^2}/\sqrt{\pi}$, with
\begin{equation}
w_0^0(\hat{x}) = \frac{\exp\left[-\Xi_2 \right]}{Z_2}K_2\,,
\end{equation}
the passive stationary density at the thermal diffusion coefficient $D$. Here $\Xi_2 = (V-F\hat{x})/D$, $K_2 = \int_{\hat{x}}^{\hat{x}+L}d\hat{x}'\exp\left[\Xi_2 \right]$ and $Z_2 = \int_0^L \frac{d\hat{x}}{L}\exp\left[-\Xi_2 \right]K_2$. The corrector $\chi$ is then the passive one, so that this truncation misses the active force entirely: for $D=0.1$ and $\tau_a=1$, it gives $D_{\text{eff}}=0.005$ instead of $0.065$ at $F=0.5$, and at large tilt it tends to $D$ instead of $D+D_a$. In the main text, we therefore use the numerical solution of Eq.~\eqref{eq:case2_general}; for completeness, we give the truncated result here. We substitute $P^0$ and $P^1$ into the $\mathcal{O}(1)$ equation and obtain
\begin{equation}
\frac{\partial}{\partial t}\rho = -\frac{\langle v \rangle}{\epsilon}\frac{\partial}{\partial x}\rho + D_{\text{eff}}\frac{\partial^2}{\partial x^2}\rho\,,
\end{equation}
which, in the original (unscaled) dimensionless variables, reads
\begin{equation}
\frac{\partial}{\partial t}\rho = -\langle v \rangle\frac{\partial}{\partial x}\rho + D_{\text{eff}}\frac{\partial^2}{\partial x^2}\rho\,.
\end{equation}
The drift velocity is 
\begin{equation}
\langle v \rangle = \frac{D\left(1-\exp\left[-\frac{FL}{D} \right] \right)}{Z_2}\,,
\label{eq:case2_av1}
\end{equation}
and the effective diffusion coefficient is
\begin{equation}
D_{\text{eff}} = \frac{D}{L Z_2^3}\int\limits_0^L d x G_2\exp\left[-\Xi_2 \right]K_2^2\,,
\label{eq:case2_av2}
\end{equation}
with $\Xi_2 = \frac{V-Fx}{D}$, $Z_2=\int\limits_0^L \frac{dx}{L} \exp\left[ -\Xi_2\right]K_2$, $K_2=\int\limits_{x}^{x+L}dx'\exp\left[\Xi_2 \right]$ and $G_2=\int\limits_{x-L}^{x}dx' \exp\left[ -\Xi_2 \right]$.

\section{\label{app:scaling3}Scenario 3: $\tau_{\lambda}$ smallest scale}
In scenario 3, we homogenize in two successive steps, in the reverse order. The first step averages over the smallest scale, $\tau_{\lambda}$, and gives an effective Fokker-Planck equation. The second step averages this equation over the next scale, $\tau_a$, and gives the drift velocity and the effective diffusion coefficient of this scenario.

\subsection{First step: average over the potential period}
In dimensionless form, the Fokker-Planck equation reads
\begin{align}
\frac{\partial}{\partial t}P &= -\frac{1}{\epsilon}\frac{\partial}{\partial x}\left[ vP \right]-\frac{1}{\epsilon}v_a\eta\frac{\partial}{\partial x}P+D\frac{\partial^2}{\partial x^2}P\nonumber\\
&+\frac{\bar{\tau}}{\tau_a}\frac{\partial}{\partial \eta}\left[ \eta P \right]+\frac{\bar{\tau}}{2\tau_a}\frac{\partial^2}{\partial \eta^2}P\,.
\label{eq:case3_level1_fpe}
\end{align}
We introduce the scaled variables
\begin{align}
&\hat{x}=\frac{1}{\epsilon}x\text{, } X = x \text{, }H=\eta\text{, }\nonumber\\
&\theta =\frac{1}{\epsilon^2}t\text{, } s = \frac{1}{\epsilon}t \text{, }T = t\,,
\label{eq:case2_livel1_scaling_b}
\end{align}
Since the active noise varies only on the slow time scale, it enters this first step through $H$, as a fixed parameter of the cell problem.
We use the power series ansatz Eq. \eqref{eq:power_series_ansatz} to derive a system of equations at each order in $\epsilon$ \cite{bensoussan-book-2011,sanchez-book-1980,bender-book-2013},
\begin{widetext}
\begin{align}
\mathcal{O}(\frac{1}{\epsilon^2})\text{ : } \mathcal{L}P^0 &= 0\,,\label{eq:case3_level1_hiere_1}\\
\mathcal{O}(\frac{1}{\epsilon})\text{ : } \mathcal{L}P^1 &= -\frac{\partial}{\partial s}P^0 - \frac{\partial}{\partial X}\left[ v P^0\right] - v_a H\frac{\partial}{\partial X}P^0  + 2D\frac{\partial}{\partial\hat{x}}\frac{\partial}{\partial X}P^0\,,\label{eq:case3_level1_hiere_2}\\
\mathcal{O}(1)\text{ : } \mathcal{L}P^2 &= -\frac{\partial}{\partial s}P^1-\frac{\partial}{\partial T}P^0 - \frac{\partial}{\partial X}\left[ vP^1 \right] - v_a H\frac{\partial}{\partial X}P^1 + 2D\frac{\partial}{\partial\hat{x}}\frac{\partial}{\partial X}P^1+D\frac{\partial^2}{\partial X^2}P^0\nonumber\\
& + \frac{\bar{\tau}}{\tau_a}\frac{\partial}{\partial H}\left[ HP^0\right] + \frac{\bar{\tau}}{2\tau_a}\frac{\partial^2}{\partial H^2}P^0\,,\label{eq:case3_level1_hiere_3}
\end{align}
\end{widetext}
where $\mathcal{L}=\frac{\partial}{\partial \hat{x}}v + v_a H\frac{\partial}{\partial \hat{x}}-D\frac{\partial^2}{\partial \hat{x}^2}$ acts on $\hat{x}$ only, at fixed $H$. We drop the derivative with respect to the fast time $\theta$, which describes only the initial relaxation in the cell. To solve Eqs. \eqref{eq:case3_level1_hiere_1}-\eqref{eq:case3_level1_hiere_3}, we follow Refs.~\cite{pavliotis-book-2008,aurell-epl-2016}. We solve the leading-order Eq. \eqref{eq:case3_level1_hiere_1} with the product ansatz
\begin{equation}
P^0(\hat{x},X,H,s,T)=w(\hat{x};H)\rho^0(X,H,s,T)\,,
\label{eq:case3_level1_1ansatz}
\end{equation} 
Integrating by parts over the fast variable $\hat{x}$, with the periodic boundary conditions, gives the weak formulation of the leading-order equation \cite{auriault-book-2010,Chipot2009}, in which $w$ is the passive stationary density in the cell for the tilt $F+v_aH$.
The leading-order Eq. \eqref{eq:case3_level1_hiere_1} becomes 
\begin{align}
w(\hat{x}) = \frac{\exp\left[ -\Xi_3 \right]}{Z_3}\int\limits_{\hat{x}}^{\hat{x}+L} d\hat{x}'\exp\left[ \Xi_3 \right]\,,
\end{align}
where $\Xi_3 = \frac{V-(F+v_aH)\hat{x}}{D}$, $K_3=\int\limits_{\hat{x}}^{\hat{x}+L}d\hat{x}'\exp\left[\Xi_3 \right]$
and $Z_3=\int\limits_0^L \frac{d\hat{x}}{L}\exp\left[-\Xi_3\right]K_3$.
The solvability condition for the $\mathcal{O}(\frac{1}{\epsilon})$ equation is 
{\footnotesize
\begin{align}
\int\limits_0^L \frac{d\hat{x}}{L} &\left( -w\frac{\partial}{\partial s}\rho^0 - w\frac{\partial}{\partial X}\left[ v\rho^0\right]\right.\nonumber\\ &\left. - v_a H w\frac{\partial}{\partial X}\rho^0 + 2D\frac{\partial}{\partial\hat{x}}w\frac{\partial}{\partial X}\rho^0  \right)\nonumber\\
&= 0\,,
\label{eq:case3_level1_solvability_second}
\end{align}  }
which depends on the leading-order result, $P^0$, from which we find
\begin{equation}
\frac{\partial}{\partial s}\rho^0 = - \left(\langle v \rangle+v_a H \right)\frac{\partial}{\partial X}\rho^0 \,,
\label{eq:case3_level1_solvability_second_step1}
\end{equation}
and the $\mathcal{O}(\frac{1}{\epsilon})$ equation becomes
\begin{equation}
\mathcal{L}P^1 = w\left(\langle v \rangle - v  \right)\frac{\partial}{\partial X}\rho^0 + 2D\frac{\partial}{\partial\hat{x}}w\frac{\partial}{\partial X}\rho^0\,.
\label{eq:case3_level1_solvability_second_step2}
\end{equation}
We assume that
\begin{equation}
P^1=w\chi\frac{\partial}{\partial X}\rho^0 \text{ and }\chi=\hat{\chi}-\hat{x}\,,
\label{eq:case3_level1_2ansatz}
\end{equation}
where $\chi=\hat{\chi}-\hat{x}$ is periodic in $\hat{x}$. As in scenario 1, we find
\begin{equation}
w\hat{\chi} = -wL+\frac{\exp\left[-\Xi_3 \right]}{Z_3}\int\limits_{\hat{x}}^{\hat{x}+L}d\hat{x}'\exp\left[\Xi_3 \right]\int\limits_0^{\hat{x}'}d\hat{x}''w \,.
\label{eq:case3_level1_solution_1auxiliary}
\end{equation}
We substitute $P^1$ into the $\mathcal{O}(1)$ equation and use the solvability condition. We obtain
\begin{align}
\frac{\partial}{\partial T}\rho^0 &= \frac{\bar{\tau}}{\tau_a}\left(\frac{\partial}{\partial H}\left[H\rho^0 \right]+\frac{1}{2}\frac{\partial^2}{\partial H^2}\rho^0 \right)+D_p\frac{\partial^2}{\partial X^2}\rho^0\,.
\label{eq:case3_level1_fpe_dimless}
\end{align}
In the original (unscaled) dimensionless variables, we have
\begin{align}
\frac{\partial}{\partial t}\rho &= -v_p\frac{\partial}{\partial x}\rho+D_p\frac{\partial^2}{\partial x^2}\rho +\frac{1}{\tau_a}\frac{\partial}{\partial\eta}\left[ \eta\rho\right]+\frac{1}{2\tau_a}\frac{\partial^2}{\partial\eta^2}\rho\,,
\label{eq:case3_level1_fpe_b}
\end{align}
with
\begin{equation}
    \langle v \rangle =-v_a\eta + v_p\,,  
\end{equation}
where
\begin{equation}
  v_p =   \frac{D\left( 1-\exp\left[- \dfrac{v_a\eta L+FL}{D}\right]\right)}{Z_3}\,,
\end{equation}
and
\begin{equation}
    D_p = \frac{D}{L Z_3^3}\int\limits_0^L dx G_3\exp[-\Xi_3]K_3^2\,,
\end{equation}
with $G_3=\int\limits_{x-L}^{x}dx' \exp\left[ -\Xi_3 \right]$. Here $v_p=v_p(F+v_a\eta)$ and $D_p=D_p(F+v_a\eta)$ are the passive drift velocity and effective diffusion coefficient for the tilt $F+v_a\eta$, as in Sec.~\ref{subsec:s3} of the main text. This completes the first step, over the smallest scale $\tau_{\lambda}$, which gives the Fokker-Planck equation, Eq. \eqref{eq:case3_level1_fpe_b}. We now average this equation over the next scale, $\tau_{a}$, to obtain the drift velocity and the effective diffusion coefficient.

\subsection{Second step: average over the active noise}
In dimensionless form, the Fokker-Planck equation reads
\begin{align}
\frac{\partial}{\partial t}\rho &= -\frac{1}{\epsilon}v_p\frac{\partial}{\partial x}\rho + D_p\frac{\partial^2}{\partial x^2} \rho +\frac{1}{\epsilon^2}\frac{\partial}{\partial\eta}\left[\eta\rho \right]+\frac{1}{2\epsilon^2}\frac{\partial^2}{\partial\eta^2}\rho\,.
\end{align}
We introduce the scaled variables
\begin{align}
&\hat{x}=\frac{1}{\epsilon}x\text{, } X = x \text{, }\theta =\frac{1}{\epsilon^2}t\text{, } s = \frac{1}{\epsilon}t \text{, }T = t\,,
\label{eq:case2_level2_scaling}
\end{align}
We use the power series ansatz Eq. \eqref{eq:power_series_ansatz} to derive a system of equations at each order in $\epsilon$ \cite{bensoussan-book-2011,sanchez-book-1980,bender-book-2013},
\begin{widetext}
\begin{align}
\mathcal{O}(\frac{1}{\epsilon^2})\text{ : } \mathcal{L}P^0 &= 0\,,\label{eq:case3_level2_hiere_1}\\
\mathcal{O}(\frac{1}{\epsilon})\text{ : } \mathcal{L}P^1 &= -\frac{\partial}{\partial s}P^0 - v_p\frac{\partial}{\partial X}P^0  + 2D_p\frac{\partial}{\partial\hat{x}}\frac{\partial}{\partial X}P^0\,,\label{eq:case3_level2_hiere_2}\\
\mathcal{O}(1)\text{ : } \mathcal{L}P^2 &= -\frac{\partial}{\partial s}P^1 - \frac{\partial}{\partial T}P^0 - v_p \frac{\partial}{\partial X}P^1 + 2D_p\frac{\partial}{\partial\hat{x}}\frac{\partial}{\partial X}P^1 + D_p\frac{\partial^2}{\partial X^2}P^0\,,\label{eq:case3_level2_hiere_3}
\end{align}
\end{widetext}
where $\mathcal{L}=\mathcal{M}-\mathcal{Q}$, with $\mathcal{M}=v_p\frac{\partial}{\partial \hat{x}}-D_p\frac{\partial^2}{\partial \hat{x}^2}$ and $\mathcal{Q}=\frac{\partial}{\partial\eta}\eta+\frac{1}{2}\frac{\partial^2}{\partial \eta^2}$. We drop the derivative with respect to the fast time $\theta$, which describes only the initial relaxation in the cell. To solve Eqs. \eqref{eq:case3_level2_hiere_1}-\eqref{eq:case3_level2_hiere_3}, we follow Refs.~\cite{pavliotis-book-2008,aurell-epl-2016}. We solve the leading-order Eq. \eqref{eq:case3_level2_hiere_1} with the product ansatz
\begin{equation}
P^0(\hat{x},X,\eta,s,T)=w(\hat{x},\eta)\rho^0(X,s,T)\,,
\label{eq:case3_level2_1ansatz}
\end{equation} 
Integrating by parts over the fast variables $\hat{x}$ and $\eta$, with the periodic boundary conditions, gives the weak formulation of the leading-order equation \cite{auriault-book-2010,Chipot2009}, and separation of variables gives $w(\hat{x},\eta)=w(\eta)$.
The leading-order Eq. \eqref{eq:case3_level2_hiere_1} becomes 
\begin{equation}
    w(\eta)=\frac{1}{\sqrt{\pi}}\exp[-\eta^2]\,.
    \label{eq:case3_omega}
\end{equation}
The solvability condition for the $\mathcal{O}(\frac{1}{\epsilon})$ equation is 
\begin{align}
\int\limits_0^L \frac{d\hat{x}}{L}\int\limits_{-\infty}^{+\infty}d\eta &\left(-w\frac{\partial}{\partial s}\rho^0 - wv_p\frac{\partial}{\partial X}\rho^0\right) = 0\,,
\label{eq:case3_level2_solvability_second}
\end{align}  
which depends on the leading-order result, $P^0$, from which we find
\begin{equation}
\frac{\partial}{\partial s}\rho^0 = - \int\limits_0^L \frac{d\hat{x}}{L}\int\limits_{-\infty}^{+\infty}d\eta wv_p\frac{\partial}{\partial X}\rho^0\,,
\label{eq:case3_level2_solvability_second_step1}
\end{equation}
and the $\mathcal{O}(\frac{1}{\epsilon})$ equation becomes
\begin{align}
\mathcal{L}P^1 &= w \left(\int\limits_0^L \frac{d\hat{x}}{L}\int\limits_{-\infty}^{+\infty}d\eta wv_p - v_p  \right)\frac{\partial}{\partial X}\rho^0\nonumber\\
&=w\left(\overline{v} - v_p \right)\frac{\partial}{\partial X}\rho^0\,.
\label{eq:case3_level2_solvability_second_step2}
\end{align}
We assume that
\begin{equation}
P^1=w \kappa\frac{\partial}{\partial X}\rho^0\,,
\label{eq:case3_level2_2ansatz}
\end{equation}
and we find that
\begin{align}
\kappa &= 2\int\limits_{0}^{\eta}d\eta'\exp\left[\eta'^2 \right]\nonumber\\ &\times\left\{\int\limits_{-\infty}^{\eta'}d\eta''\exp\left[-\eta''^2 \right] \left(v_p(\eta'')-\overline{v} \right)\right\}\,.
\label{eq:case3_level2_solution_1auxiliary}
\end{align}
The lower limit of the outer integral is arbitrary, since a constant added to $\kappa$ does not change $D_{\text{eff}}$: the average of $\overline{v}-v_p$ vanishes.
We substitute $P^1$ into the $\mathcal{O}(1)$ equation and use the solvability condition. We obtain
\begin{widetext}
\begin{align}
\frac{\partial}{\partial t}\rho &= -\frac{\overline{v}}{\epsilon} \frac{\partial}{\partial x}\rho+ \int\limits_0^L \frac{d\hat{x}}{L}\int\limits_{-\infty}^{+\infty}d\eta w\left\{ D_p-2\int\limits_{0}^{\eta}d\eta'\exp\left[\eta'^2 \right]\left[\int\limits_{-\infty}^{\eta'}d\eta''\exp\left[-\eta''^2 \right] \left(\overline{v}-v_p(\eta'') \right)\right]\left( \overline{v}-v_p(\eta) \right)\right\}\frac{\partial^2}{\partial x^2}\rho\nonumber\\
&=-\frac{\overline{v}}{\epsilon} \frac{\partial}{\partial x}\rho +\int\limits_0^L \frac{d\hat{x}}{L}\int\limits_{-\infty}^{+\infty}d\eta w D_p\frac{\partial^2}{\partial x^2}\rho\nonumber\\
&- \int\limits_0^L \frac{d\hat{x}}{L}\int\limits_{-\infty}^{+\infty}d\eta w \left\{ 2\int\limits_{0}^{\eta}d\eta'\exp\left[\eta'^2 \right]\left[\int\limits_{-\infty}^{\eta'}d\eta''\exp\left[-\eta''^2 \right] \left(\overline{v}^2-\overline{v}\left( v_p(\eta'')+v_p(\eta) \right)+v_p(\eta'')v_p(\eta) \right)\right]\right\}\frac{\partial^2}{\partial x^2}\rho\nonumber\\
&=-\frac{\overline{v}}{\epsilon} \frac{\partial}{\partial x}\rho +\int\limits_0^L \frac{d\hat{x}}{L}\int\limits_{-\infty}^{+\infty}d\eta w D_p\frac{\partial^2}{\partial x^2}\rho+\int\limits_0^L \frac{d\hat{x}}{L}\int\limits_{-\infty}^{+\infty}d\eta \frac{2}{\sqrt{\pi}}\exp\left[\eta^2\right] \left\{\int\limits_{-\infty}^{\eta}d \eta' \exp\left[-\eta'^2\right]\left(\overline{v}-v_p(\eta') \right) \right\}^2\frac{\partial^2}{\partial x^2}\rho\,,
\label{eq:case3_level2_fpe_dimless}
\end{align}
\end{widetext}
with
\begin{equation}
\overline{v} = \int\limits_0^L \frac{d\hat{x}}{L}\int\limits_{-\infty}^{+\infty}d\eta wv_p\,,
\end{equation}
and
\begin{equation}
v_p = \frac{D\left(1-\exp\left[-\frac{\left(v_a\eta L + FL\right)}{D}\right]\right)}{Z_3}\,,
\end{equation}
and
\begin{equation}
    D_p = \frac{D}{L Z_3^3}\int\limits_0^L d x G_3\exp[-\Xi_3]K_3^2\,,
\end{equation}
where $\Xi_3 = \frac{V-(F+v_a\eta) x}{D}$, $K_3=\int\limits_{x}^{x+L}d x'\exp\left[\Xi_3 \right]$ and $Z_3=\int\limits_0^L \frac{dx}{L}\exp\left[-\Xi_3\right]K_3$.  Here $\overline{v}$ is the drift velocity $\langle v\rangle$ of the main text, Eq.~\eqref{eq:s3v}.

\paragraph*{Next order in $1/\tau_a$.} The result above is exact at order $\tau_a$, but the term $\int w D_p$ of order 1 is not the complete order-1 term. The complete expansion follows from the general expression of the main text, Eqs.~\eqref{eq:cell_w}-\eqref{eq:Dij}, for large $\tau_a$. Let $\rho_p(x;F)$ and $\phi_p(x;F)$ be the stationary density and the backward corrector of the passive particle at tilt $F$, with $\int_0^L\rho_p\phi_p\,dx=0$. Let $\psi(\eta)$ be the solution of Eq.~\eqref{eq:s3_psi} of the main text. Then
\begin{equation}
D_{\mathrm{eff}}=\tau_a\mathsf{S}+\E_\eta\!\left[D_p(F+v_a\eta)\right]+\Delta+\mathcal{O}(\tau_a^{-1})\,,
\end{equation}
\begin{equation}
\Delta=-v_a^2\,\E_\eta\!\left[\psi(\eta)\,I(F+v_a\eta)\right]\,,
\label{eq:case3_Delta}
\end{equation}
with
\begin{equation}
I(F)=\int_0^L\frac{dx}{L}\,\frac{\partial\rho_p}{\partial F}\,\frac{\partial\phi_p}{\partial F}\,.
\end{equation}
$\Delta$ comes from the coupling between the slow corrector $\tau_a\psi(\eta)$ and the dependence of the passive corrector on the active tilt. At $D=0.1$ and $v_a=0.45$, $\Delta=0.0036$, $0.066$, $0.0007$ and $-0.0058$ at $F=0.5$, $1$, $1.3$ and $2$, and the difference between the general expression and the scenario-3 result tends to these values as $\tau_a\to\infty$. In Eq.~\eqref{eq:case3_level2_fpe_dimless}, time is measured in units of $\tau_a$, the time scale of the active noise, since the $\eta$ terms of Eq.~\eqref{eq:case3_level1_fpe_b} carry the factor $1/\tau_a$. Restoring the time unit multiplies the last term of Eq.~\eqref{eq:case3_level2_fpe_dimless} by $\tau_a$, while the drift and the average of the passive effective diffusion coefficient are unchanged. This gives Eqs.~\eqref{eq:s3v}-\eqref{eq:s3} of the main text.

\end{document}